\documentclass[11pt,a4paper]{article}
\usepackage[T1]{fontenc}
\usepackage[utf8]{inputenc}
\usepackage{lmodern}
\usepackage[margin=2.6cm]{geometry}
\usepackage{amsmath,amssymb,amsthm,mathtools}
\usepackage{graphicx}
\usepackage{booktabs}
\usepackage[round,authoryear]{natbib}
\usepackage[colorlinks=true,linkcolor=blue!50!black,citecolor=blue!50!black,urlcolor=blue!50!black]{hyperref}
\usepackage{xcolor}

\newtheorem{theorem}{Theorem}
\newtheorem{proposition}{Proposition}
\newtheorem{lemma}{Lemma}
\newtheorem{conjecture}{Conjecture}

\theoremstyle{definition}
\newtheorem{definition}{Definition}
\newtheorem{assumption}{Assumption}
\theoremstyle{remark}
\newtheorem{remark}{Remark}

\newcommand{\E}{\mathbb{E}}
\renewcommand{\P}{\mathbb{P}}
\newcommand{\R}{\mathbb{R}}
\newcommand{\cA}{\mathcal{A}}
\newcommand{\cL}{\mathcal{L}}
\newcommand{\pp}[1]{[#1]_{+}}
\newcommand{\pn}[1]{[#1]_{-}}
\newcommand{\linf}{\lambda_{\infty}}
\newcommand{\bmax}{\beta_{\max}}
\newcommand{\bmin}{\beta_{\min}}
\newcommand{\nH}{n_{H}}
\newcommand{\nZ}{n_{Z}}
\newcommand{\EK}{E_{\mathrm{K}}}
\newcommand{\Esd}{E_{\mathrm{sd}}}
\newcommand{\Sj}{S_{\mathrm{jump}}}
\newcommand{\up}{\uparrow}
\newcommand{\dn}{\downarrow}
\newcommand{\qeff}{q_{\mathrm{eff}}}
\DeclareMathOperator{\Li}{Li}

\newcommand{\cG}{\mathcal{G}}
\newcommand{\cD}{\mathcal{D}}
\newcommand{\Zc}{Z_c}
\newcommand{\cK}{\mathcal{K}}

\newcommand{\cThreeConv}{4}
\newcommand{\clipRmax}{0.96}
\newcommand{\clipRmed}{0.70}
\newcommand{\clipRmin}{0.47}
\newcommand{\flipK}{10}
\newcommand{\flipMeanZ}{0.45}
\newcommand{\flipP}{0.387}
\newcommand{\flipPall}{0.685}
\newcommand{\flipT}{+4.457}
\newcommand{\gAcFactFour}{24}
\newcommand{\gAcIdxEleven}{11}
\newcommand{\gAcorrGauss}{0.921}
\newcommand{\gAillAvgCoef}{0.65}
\newcommand{\gAillBetaMinus}{1.1}
\newcommand{\gAillBetaPlus}{0.2}
\newcommand{\gAillOneMinusBp}{0.8}
\newcommand{\gBEscReCa}{1.55}
\newcommand{\gBEscReCb}{5.77}
\newcommand{\gBEscReCc}{5.49}
\newcommand{\gBEscReCd}{7.93}
\newcommand{\gBEscReCe}{7.92}
\newcommand{\gBEscReCf}{0.02}
\newcommand{\gBEscReCg}{-0.07}
\newcommand{\gBEscReCh}{+2.45}
\newcommand{\gBEscRfCa}{20}
\newcommand{\gBEscRfCb}{2.45}
\newcommand{\gBEscRfCc}{12.71}
\newcommand{\gBEscRfCd}{11.67}
\newcommand{\gBEscRfCe}{14.26}
\newcommand{\gBEscRfCf}{14.37}
\newcommand{\gBEscRfCg}{0.08}
\newcommand{\gBEscRfCh}{-5.74}
\newcommand{\gBEscRfCi}{+2.60}
\newcommand{\gBEscRgCa}{4.65}
\newcommand{\gBEscRgCb}{4.06}
\newcommand{\gBEscRgCc}{3.96}
\newcommand{\gBEscRgCd}{6.76}
\newcommand{\gBEscRgCe}{6.74}
\newcommand{\gBEscRgCf}{0.02}
\newcommand{\gBEscRgCg}{-1.24}
\newcommand{\gBEscRgCh}{+2.80}
\newcommand{\gBEscRhCa}{20}
\newcommand{\gBEscRhCb}{7.35}
\newcommand{\gBEscRhCc}{8.33}
\newcommand{\gBEscRhCd}{8.02}
\newcommand{\gBEscRhCe}{10.99}
\newcommand{\gBEscRhCf}{10.98}
\newcommand{\gBEscRhCg}{0.02}
\newcommand{\gBEscRhCh}{-9.01}
\newcommand{\gBEscRhCi}{+2.97}
\newcommand{\gBEscRiCa}{50}
\newcommand{\gBEscRiCb}{0.49}
\newcommand{\gBEscRiCc}{7.04}
\newcommand{\gBEscRiCd}{6.98}
\newcommand{\gBEscRiCe}{9.10}
\newcommand{\gBEscRiCf}{9.10}
\newcommand{\gBEscRiCg}{0.02}
\newcommand{\gBEscRiCh}{+1.10}
\newcommand{\gBEscRiCi}{+2.12}
\newcommand{\gBEscRjCa}{50}
\newcommand{\gBEscRjCb}{20}
\newcommand{\gBEscRjCc}{0.77}
\newcommand{\gBEscRjCd}{16.55}
\newcommand{\gBEscRjCe}{16.25}
\newcommand{\gBEscRjCf}{18.43}
\newcommand{\gBEscRjCg}{-1.57}
\newcommand{\gBEscRjCh}{+2.19}
\newcommand{\gBEscRkCa}{50}
\newcommand{\gBEscRkCb}{1.47}
\newcommand{\gBEscRkCc}{5.84}
\newcommand{\gBEscRkCd}{5.81}
\newcommand{\gBEscRkCe}{8.17}
\newcommand{\gBEscRkCf}{8.18}
\newcommand{\gBEscRkCg}{0.02}
\newcommand{\gBEscRkCh}{+0.17}
\newcommand{\gBEscRkCi}{+2.37}
\newcommand{\gBEscRlCa}{50}
\newcommand{\gBEscRlCb}{20}
\newcommand{\gBEscRlCc}{2.32}
\newcommand{\gBEscRlCd}{12.92}
\newcommand{\gBEscRlCe}{12.78}
\newcommand{\gBEscRlCf}{15.27}
\newcommand{\gBEscRlCg}{15.01}
\newcommand{\gBEscRlCh}{0.33}
\newcommand{\gBEscRlCi}{-4.73}
\newcommand{\gBEscRlCj}{+2.49}
\newcommand{\gBEscRmCa}{500}
\newcommand{\gBEscRmCb}{0.15}
\newcommand{\gBEscRmCc}{7.65}
\newcommand{\gBEscRmCd}{7.64}
\newcommand{\gBEscRmCe}{9.63}
\newcommand{\gBEscRmCf}{9.71}
\newcommand{\gBEscRmCg}{0.07}
\newcommand{\gBEscRmCh}{+1.63}
\newcommand{\gBEscRmCi}{+1.98}
\newcommand{\gBEscRnCa}{500}
\newcommand{\gBEscRnCb}{20}
\newcommand{\gBEscRnCc}{0.24}
\newcommand{\gBEscRnCd}{18.68}
\newcommand{\gBEscRnCe}{18.63}
\newcommand{\gBEscRnCf}{20.62}
\newcommand{\gBEscRnCg}{+0.62}
\newcommand{\gBEscRnCh}{+1.99}
\newcommand{\gBEscRoCa}{500}
\newcommand{\gBEscRoCb}{0.46}
\newcommand{\gBEscRoCc}{7.08}
\newcommand{\gBEscRoCd}{7.07}
\newcommand{\gBEscRoCe}{9.17}
\newcommand{\gBEscRoCf}{9.12}
\newcommand{\gBEscRoCg}{0.06}
\newcommand{\gBEscRoCh}{+1.17}
\newcommand{\gBEscRoCi}{+2.10}
\newcommand{\gBEscRpCa}{500}
\newcommand{\gBEscRpCb}{20}
\newcommand{\gBEscRpCc}{0.73}
\newcommand{\gBEscRpCd}{16.68}
\newcommand{\gBEscRpCe}{16.65}
\newcommand{\gBEscRpCf}{18.80}
\newcommand{\gBEscRpCg}{-1.20}
\newcommand{\gBEscRpCh}{+2.15}
\newcommand{\gBFortyEight}{48}
\newcommand{\gBMcPowerRdCa}{10^4}
\newcommand{\gBMcPowerRdCb}{10^5}
\newcommand{\gBMcPowerRfCa}{0.5}
\newcommand{\gBMcPowerRfCb}{0.5}
\newcommand{\gBMcPowerRhCa}{0.05}
\newcommand{\gBMcPowerRhCb}{-0.25}
\newcommand{\gBMcPowerRhCc}{12}
\newcommand{\gBMcPowerRhCd}{10}
\newcommand{\gBMcPowerRhCe}{82}
\newcommand{\gBMcPowerRhCf}{76}
\newcommand{\gBMcPowerRhCg}{42}
\newcommand{\gBMcPowerRiCa}{0.05}
\newcommand{\gBMcPowerRiCb}{-0.5}
\newcommand{\gBMcPowerRiCc}{45}
\newcommand{\gBMcPowerRiCd}{37}
\newcommand{\gBMcPowerRiCe}{17}
\newcommand{\gBMcPowerRiCf}{100}
\newcommand{\gBMcPowerRiCg}{100}
\newcommand{\gBMcPowerRiCh}{94}
\newcommand{\gBMcPowerRjCa}{0.05}
\newcommand{\gBMcPowerRjCb}{91}
\newcommand{\gBMcPowerRjCc}{84}
\newcommand{\gBMcPowerRjCd}{55}
\newcommand{\gBMcPowerRjCe}{100}
\newcommand{\gBMcPowerRjCf}{100}
\newcommand{\gBMcPowerRjCg}{100}
\newcommand{\gBMcPowerRlCa}{0.2}
\newcommand{\gBMcPowerRlCb}{-0.25}
\newcommand{\gBMcPowerRlCc}{95}
\newcommand{\gBMcPowerRlCd}{76}
\newcommand{\gBMcPowerRlCe}{26}
\newcommand{\gBMcPowerRlCf}{100}
\newcommand{\gBMcPowerRlCg}{100}
\newcommand{\gBMcPowerRlCh}{99}
\newcommand{\gBMcPowerRmCa}{0.2}
\newcommand{\gBMcPowerRmCb}{-0.5}
\newcommand{\gBMcPowerRmCc}{100}
\newcommand{\gBMcPowerRmCd}{99}
\newcommand{\gBMcPowerRmCe}{59}
\newcommand{\gBMcPowerRmCf}{100}
\newcommand{\gBMcPowerRmCg}{100}
\newcommand{\gBMcPowerRmCh}{100}
\newcommand{\gBMcPowerRnCa}{0.2}
\newcommand{\gBMcPowerRnCb}{100}
\newcommand{\gBMcPowerRnCc}{99}
\newcommand{\gBMcPowerRnCd}{88}
\newcommand{\gBMcPowerRnCe}{100}
\newcommand{\gBMcPowerRnCf}{100}
\newcommand{\gBMcPowerRnCg}{100}
\newcommand{\gBMcSizeRfCa}{10}
\newcommand{\gBMcSizeRfCb}{0.95}
\newcommand{\gBMcSizeRhCa}{10^4}
\newcommand{\gBMcSizeRhCb}{2000}
\newcommand{\gBMcSizeRhCc}{1.0}
\newcommand{\gBMcSizeRhCd}{0.2}
\newcommand{\gBMcSizeRhCe}{5.1}
\newcommand{\gBMcSizeRhCf}{0.5}
\newcommand{\gBMcSizeRhCg}{11.2}
\newcommand{\gBMcSizeRhCh}{0.7}
\newcommand{\gBMcSizeRhCi}{1.04}
\newcommand{\gBMcSizeRhCj}{2.19}
\newcommand{\gBMcSizeRhCk}{3.85}
\newcommand{\gBMcSizeRhCl}{4.5}
\newcommand{\gBMcSizeRiCa}{10^4}
\newcommand{\gBMcSizeRiCb}{0.5}
\newcommand{\gBMcSizeRiCc}{2000}
\newcommand{\gBMcSizeRiCd}{1.2}
\newcommand{\gBMcSizeRiCe}{0.2}
\newcommand{\gBMcSizeRiCf}{5.6}
\newcommand{\gBMcSizeRiCg}{0.5}
\newcommand{\gBMcSizeRiCh}{11.2}
\newcommand{\gBMcSizeRiCi}{0.7}
\newcommand{\gBMcSizeRiCj}{1.08}
\newcommand{\gBMcSizeRiCk}{2.31}
\newcommand{\gBMcSizeRiCl}{4.07}
\newcommand{\gBMcSizeRiCm}{99.2}
\newcommand{\gBMcSizeRjCa}{10^4}
\newcommand{\gBMcSizeRjCb}{2000}
\newcommand{\gBMcSizeRjCc}{1.1}
\newcommand{\gBMcSizeRjCd}{0.2}
\newcommand{\gBMcSizeRjCe}{6.4}
\newcommand{\gBMcSizeRjCf}{0.5}
\newcommand{\gBMcSizeRjCg}{11.4}
\newcommand{\gBMcSizeRjCh}{0.7}
\newcommand{\gBMcSizeRjCi}{1.09}
\newcommand{\gBMcSizeRjCj}{2.19}
\newcommand{\gBMcSizeRjCk}{4.33}
\newcommand{\gBMcSizeRjCl}{100.0}
\newcommand{\gBMcSizeRlCa}{10^5}
\newcommand{\gBMcSizeRlCb}{800}
\newcommand{\gBMcSizeRlCc}{0.8}
\newcommand{\gBMcSizeRlCd}{0.3}
\newcommand{\gBMcSizeRlCe}{4.0}
\newcommand{\gBMcSizeRlCf}{0.7}
\newcommand{\gBMcSizeRlCg}{9.8}
\newcommand{\gBMcSizeRlCh}{1.0}
\newcommand{\gBMcSizeRlCi}{0.93}
\newcommand{\gBMcSizeRlCj}{1.68}
\newcommand{\gBMcSizeRlCk}{3.60}
\newcommand{\gBMcSizeRlCl}{4.1}
\newcommand{\gBMcSizeRmCa}{10^5}
\newcommand{\gBMcSizeRmCb}{0.5}
\newcommand{\gBMcSizeRmCc}{800}
\newcommand{\gBMcSizeRmCd}{1.4}
\newcommand{\gBMcSizeRmCe}{0.4}
\newcommand{\gBMcSizeRmCf}{5.1}
\newcommand{\gBMcSizeRmCg}{0.8}
\newcommand{\gBMcSizeRmCh}{9.6}
\newcommand{\gBMcSizeRmCi}{1.0}
\newcommand{\gBMcSizeRmCj}{1.03}
\newcommand{\gBMcSizeRmCk}{2.22}
\newcommand{\gBMcSizeRmCl}{3.84}
\newcommand{\gBMcSizeRmCm}{100.0}
\newcommand{\gBMcSizeRnCa}{10^5}
\newcommand{\gBMcSizeRnCb}{800}
\newcommand{\gBMcSizeRnCc}{1.8}
\newcommand{\gBMcSizeRnCd}{0.5}
\newcommand{\gBMcSizeRnCe}{6.5}
\newcommand{\gBMcSizeRnCf}{0.9}
\newcommand{\gBMcSizeRnCg}{11.0}
\newcommand{\gBMcSizeRnCh}{1.1}
\newcommand{\gBMcSizeRnCi}{1.03}
\newcommand{\gBMcSizeRnCj}{2.38}
\newcommand{\gBMcSizeRnCk}{4.50}
\newcommand{\gBMcSizeRnCl}{100.0}
\newcommand{\gBTwelve}{12}
\newcommand{\gBnomLevel}{95}
\newcommand{\gateCPhi}{7.5}
\newcommand{\gateM}{72}
\newcommand{\gateNrej}{1}
\newcommand{\gateRatio}{3.04}
\newcommand{\gateSize}{1.4}
\newcommand{\gateSizeMax}{4.2}
\newcommand{\gateSizeMin}{1.4}
\newcommand{\ipBlockMin}{30}
\newcommand{\ipChiDf}{24}
\newcommand{\ipNullRd}{1.00}
\newcommand{\ipRday}{3.06}
\newcommand{\ipRdayHi}{3.57}
\newcommand{\ipRdayLo}{2.55}
\newcommand{\ipSStored}{62.16}
\newcommand{\ipSStoredPm}{3.1}
\newcommand{\ipTen}{10}
\newcommand{\kapMax}{0.47}
\newcommand{\kapMin}{0.28}
\newcommand{\kapOneMax}{2.27}
\newcommand{\kapOneMulti}{2}
\newcommand{\kapOneN}{7}
\newcommand{\kapOneRatioHi}{1.13}
\newcommand{\kapOneRatioLo}{1.09}
\newcommand{\mcBbarLoA}{6.0}
\newcommand{\mcBbarLoB}{4.5}
\newcommand{\mcBdryMix}{4.4}
\newcommand{\mcBdryZero}{11.0}
\newcommand{\mcBtest}{5.6}
\newcommand{\mcBtestse}{0.5}
\newcommand{\mcChiFive}{3.84}
\newcommand{\mcFlA}{4.2}
\newcommand{\mcFlB}{3.7}
\newcommand{\mcFlC}{6.2}
\newcommand{\mcFlNoLev}{8.8}
\newcommand{\mcFlNoLevSe}{1.3}
\newcommand{\mcFloor}{0.02}
\newcommand{\mcHalf}{0.5}
\newcommand{\mcLevEqA}{4.7}
\newcommand{\mcLevEqB}{6.8}
\newcommand{\mcLevFastA}{5.7}
\newcommand{\mcLevFastB}{10.0}
\newcommand{\mcLevSlowA}{10.9}
\newcommand{\mcLevSlowB}{19.0}
\newcommand{\mcNZhi}{0.2}
\newcommand{\mcNZlo}{0.05}
\newcommand{\mcOmega}{0.05}
\newcommand{\mcQOneA}{4.3}
\newcommand{\mcQOneB}{4.5}
\newcommand{\mcQuarter}{0.25}
\newcommand{\mcSizeA}{5.7}
\newcommand{\mcSizeAse}{0.3}
\newcommand{\mcSizeB}{5.2}
\newcommand{\mcSizeBse}{0.5}
\newcommand{\mcSizeOneA}{6.4}
\newcommand{\mcSizeOneB}{6.5}
\newcommand{\mcTfA}{6.8}
\newcommand{\mcTfAse}{0.9}
\newcommand{\mcTfB}{11.2}
\newcommand{\mcTfBse}{2.0}
\newcommand{\mcUnflA}{23}
\newcommand{\mcUnflC}{64}
\newcommand{\mcWrongGam}{0.5}
\newcommand{\mcWrongHi}{100}
\newcommand{\mcWrongLo}{99}
\newcommand{\pDeadMs}{50}
\newcommand{\pDeadN}{19}
\newcommand{\pDeadTot}{332{,}848}
\newcommand{\pKneeHalf}{0.70}
\newcommand{\pKneeHi}{0.35}
\newcommand{\pKneeLo}{0.30}
\newcommand{\pKneeOne}{0.83}
\newcommand{\pKneeThree}{0.62}
\newcommand{\pPowHalf}{0.14}
\newcommand{\pPowOne}{0.44}
\newcommand{\pPowOneHalf}{0.77}
\newcommand{\pPowSd}{1.56}
\newcommand{\pPowThA}{0.5}
\newcommand{\pPowThB}{1.0}
\newcommand{\pPowThC}{1.5}
\newcommand{\powM}{60}
\newcommand{\powRejFive}{0}
\newcommand{\ratZetaMax}{1.57}
\newcommand{\ratZetaMin}{0.080}
\newcommand{\rejSizeMax}{31.9}
\newcommand{\rejSizeMin}{12.5}
\newcommand{\sxAcfMax}{0.24}
\newcommand{\sxAcfMin}{0.02}
\newcommand{\sxBicCut}{10}
\newcommand{\sxBoundedN}{2}
\newcommand{\sxBoxMoved}{11}
\newcommand{\sxBoxN}{12}
\newcommand{\sxBoxcarN}{8}
\newcommand{\sxCLi}{4}
\newcommand{\sxCLii}{4}
\newcommand{\sxCLrec}{4}
\newcommand{\sxCTneg}{3}
\newcommand{\sxDays}{180}
\newcommand{\sxEdgeA}{0.05}
\newcommand{\sxEdgeAB}{0.10}
\newcommand{\sxEdgeB}{0.20}
\newcommand{\sxEdgeC}{0.30}
\newcommand{\sxEdgeD}{0.35}
\newcommand{\sxEvents}{852{,}309}
\newcommand{\sxGapGbpHi}{0.88}
\newcommand{\sxGapGbpLo}{0.84}
\newcommand{\sxGapGbpMid}{0.70}
\newcommand{\sxGapGbpOne}{0.59}
\newcommand{\sxGapJpyA}{0.83}
\newcommand{\sxGapJpyB}{0.60}
\newcommand{\sxGridHi}{599}
\newcommand{\sxGridLo}{40}
\newcommand{\sxGridMs}{51}
\newcommand{\sxGridShare}{0.81}
\newcommand{\sxJpyFrom}{May~2022}
\newcommand{\sxLMomMax}{404}
\newcommand{\sxLMomMin}{17.8}
\newcommand{\sxLUmin}{63.2}
\newcommand{\sxLbAdm}{6}
\newcommand{\sxLbBandHi}{95}
\newcommand{\sxLbBandLo}{5}
\newcommand{\sxLbCells}{16}
\newcommand{\sxLbDraws}{5}
\newcommand{\sxLbGbpDec}{18}
\newcommand{\sxLbGbpGt}{6}
\newcommand{\sxLbGbpRmax}{0.26}
\newcommand{\sxLbJpyAll}{5}
\newcommand{\sxLbJpyMed}{1.9}
\newcommand{\sxLbJpyN}{5}
\newcommand{\sxLbTauHi}{60}
\newcommand{\sxLbTauLo}{10}
\newcommand{\sxLbTauMid}{30}
\newcommand{\sxLbWeeks}{4}
\newcommand{\sxLikStart}{07:30}
\newcommand{\sxMomLRmax}{3{,}779}
\newcommand{\sxMomLRmin}{892}
\newcommand{\sxMultiGbp}{2.3}
\newcommand{\sxMultiJpy}{4.6}
\newcommand{\sxNcZero}{18}
\newcommand{\sxNsMax}{0.079}
\newcommand{\sxNsMin}{0.021}
\newcommand{\sxOppMed}{54}
\newcommand{\sxPfiveGbpUns}{10}
\newcommand{\sxPfiveSig}{3}
\newcommand{\sxPfiveUns}{12}
\newcommand{\sxPlateauGbp}{11}
\newcommand{\sxPlateauJpy}{4}
\newcommand{\sxPlateauN}{15}
\newcommand{\sxSlowMed}{128}
\newcommand{\sxSlowMin}{14.9}
\newcommand{\sxSlowN}{18}
\newcommand{\sxSlowNu}{13}
\newcommand{\sxSlowOm}{17}
\newcommand{\sxSlowOmCut}{0.5}
\newcommand{\sxTfastBound}{15}
\newcommand{\sxTickMed}{0.15}
\newcommand{\sxTstarMax}{0.42}
\newcommand{\sxTstarMed}{0.33}
\newcommand{\sxTstarMin}{0.25}
\newcommand{\sxWeeksMain}{36}
\newcommand{\tPowClipWins}{4}
\newcommand{\tPowN}{6}
\newcommand{\tSharpN}{14}
\newcommand{\tStarMax}{0.24}
\newcommand{\tStarMin}{0.15}
\newcommand{\thEleven}{11}
\newcommand{\thGridEKc}{12}
\newcommand{\thGridEKd}{20}
\newcommand{\thGridMhi}{500}
\newcommand{\thGridMmid}{50}
\newcommand{\thMixBeta}{1.4}
\newcommand{\thResDhi}{2.71}
\newcommand{\thResDlo}{1.55}
\newcommand{\thResKhi}{2.01}
\newcommand{\thResKlo}{-9.01}
\newcommand{\thResShi}{2.97}
\newcommand{\thResSlo}{1.98}
\newcommand{\thRhoHi}{7.3}
\newcommand{\thRhoLo}{0.08}
\newcommand{\thSixteen}{16}
\newcommand{\thTen}{10}
\newcommand{\thTwelve}{12}
\newcommand{\thTwoTen}{210}
\newcommand{\txBoxZetaDen}{16}
\newcommand{\txClipConvN}{15}
\newcommand{\txDateYear}{2026}
\newcommand{\txDpFacMax}{18.2}
\newcommand{\txDpFacMin}{4.6}
\newcommand{\txGbpFinite}{12}
\newcommand{\txGbpKapMax}{0.29}
\newcommand{\txHalfPip}{0.5}
\newcommand{\txImodMax}{0.219}
\newcommand{\txImodMin}{0.055}
\newcommand{\txKapModMax}{0.307}
\newcommand{\txKapModMin}{0.076}
\newcommand{\txLRmax}{3\mathord,826}
\newcommand{\txLRmin}{906}
\newcommand{\txLiqEnd}{16:00}
\newcommand{\txLiqStart}{07:00}
\newcommand{\txLtCut}{10}
\newcommand{\txLtKapMax}{0.89}
\newcommand{\txModCut}{1.65}
\newcommand{\txMultiCapHi}{50}
\newcommand{\txMultiCapLo}{26}
\newcommand{\txNbusy}{18}
\newcommand{\txNcontr}{24}
\newcommand{\txNfitsAll}{36}
\newcommand{\txNgbp}{12}
\newcommand{\txNmid}{3}
\newcommand{\txNmod}{21}
\newcommand{\txNmulti}{2}
\newcommand{\txNunsat}{10}
\newcommand{\txPowClipCrit}{5}
\newcommand{\txRelPost}{15}
\newcommand{\txThreeConvCrit}{7}
\newcommand{\txThreePip}{0.3}
\newcommand{\txUnsThrHi}{90}
\newcommand{\txUnsThrLo}{6}
\newcommand{\txYearFirst}{2021}
\newcommand{\txYearLast}{2023}
\newcommand{\uvBeffMax}{0.101}
\newcommand{\uvConsMax}{0.81}
\newcommand{\uvConsMin}{0.18}
\newcommand{\uvGapMin}{0.19}
\newcommand{\uvGneg}{18}
\newcommand{\uvKinkGamMax}{0.33}
\newcommand{\uvKinkGamNeg}{6}
\newcommand{\uvKinkGamPos}{12}
\newcommand{\uvKinkLRmax}{10.9}
\newcommand{\uvKinkLRmed}{0.73}
\newcommand{\uvKinkLRmin}{0.00}
\newcommand{\uvKinkPmin}{0.001}
\newcommand{\uvKinkRej}{2}
\newcommand{\uvKinkRejExp}{0.9}
\newcommand{\uvKinkShiftMax}{0.49}
\newcommand{\uvKinkSum}{27.4}
\newcommand{\uvKinkSumP}{0.07}
\newcommand{\uvNHmax}{0.75}
\newcommand{\uvNHmin}{0.09}
\newcommand{\uvNHstarMax}{0.97}
\newcommand{\uvNHstarMin}{0.90}
\newcommand{\uvRatioMax}{129}
\newcommand{\uvRatioMin}{0.018}
\newcommand{\uvSplitCorr}{0.0071}
\newcommand{\uvWeeks}{18}

\newcommand{\doi}[1]{\href{https://doi.org/#1}{\nolinkurl{doi:#1}}}

\title{Asymmetric Zumbach Feedback in Quadratic Hawkes Processes:\\
Stationarity and Crash Barriers}
\author{Jan Novotny\thanks{The views and opinions expressed in this paper are solely those of the author and do not
necessarily reflect those of any affiliated institution.}\\[2pt]
\small Bayes Business School, City St George's, University of London\\
\small\href{mailto:jan@novotny.one}{\nolinkurl{jan@novotny.one}}}
\date{December \txDateYear}

\begin{document}
\maketitle

\begin{abstract}
We study quadratic Hawkes processes in which rising and falling trends feed activity with different coefficients. With
this sign split, an eigenvalue replaces the sum of Hawkes mass and quadratic coefficient. For single-exponential
kernels, unpredictable unit signs and zero shift, a finite-mean stationary version exists if a principal eigenvalue
is negative and only if it is non-positive; necessity uses a shifted, cut-off sub-solution.
For unequal coefficients below one, the critical Hawkes mass is unique, lies strictly between those of the
symmetric models and depends on the decay-rate ratio, so endogeneity depends on time scales too. For one side
of a directional version without linear excitation, the escape-time exponent is the jump-process action; when
feedback dominates the baseline at the threshold, the barrier scales inversely with the feedback, with a dilogarithm
limit. We give a kink test with the
leverage shift free under the null and a week-level test of directional symmetry that stays size-valid under
burst-driven variance inflation. In public Dukascopy FX quotes at a half-pip threshold, short memory is a
third-of-a-second continuation, fitting better than one- and two-exponential kernels, and a slow
quadratic term in recent price activity improves the fit in all \sxSlowN{} GBPUSD and USDJPY weeks compared.

\end{abstract}

\section{Introduction}\label{sec:intro}

Price trends raise subsequent volatility and trading activity. \citet{Zumbach2010} documented the effect on
foreign-exchange data, as an instance of the time-reversal asymmetry of financial series \citep{Zumbach2009}, and
\citet{BlancDonierBouchaud2017} built it into a point process: in their quadratic Hawkes (QHawkes) process the event
intensity contains, besides the linear self-excitation of a Hawkes process \citep{Hawkes1971,BacryMastromatteoMuzy2015},
a quadratic form in past signed price changes. In the rank-one case, the ZHawkes model, the intensity depends on the
square $Z^2$ of an exponentially weighted trend, which is blind to the sign of the trend. This paper studies what
changes when it is not: when an up-trend and a down-trend of the same size feed activity with different strengths.

\paragraph{Model and theory.} We replace $\nZ Z^2$ by the kinked form
$\beta_+\pp{Z-b}^2+\beta_-\pn{Z-b}^2=\bar\beta(Z-b)^2+\gamma(Z-b)|Z-b|$, in which the leverage shift $b$ of a shifted
parabola is kept and the kink sits at its vertex, so that the intensity is positive for all parameter values
(Section~\ref{sec:model}). The model, $M_2$, nests ZHawkes ($M_0$) and the shifted parabola ($M_1$), and the up/down
gap it produces is quadratic in the trend where that of the shift is linear. The theory has two parts.

The first, and the main one, is a stationarity theory for the univariate model with unpredictable signs
(Section~\ref{sec:stability}). Its message is that with a sign split the boundary of stationarity is set by an
eigenvalue rather than by the sum of the Hawkes mass $\nH$ and the quadratic coefficient. With symmetric feedback
$\nZ$ a finite-mean stationary version requires $\nH+\nZ<1$ \citep{BlancDonierBouchaud2017}, and for kernels that are
mixtures of exponentials this condition is also sufficient (Proposition~\ref{prop:sym}), so the sum acts as a
branching ratio, the quantity read as a measure of market endogeneity by \citet{FilimonovSornette2012} and
\citet{HardimanBercotBouchaud2013}. For single-exponential kernels, unit signs independent of the past and zero shift,
we show that the boundary is the sign of the principal eigenvalue $g$ of an explicit one-dimensional operator: a
finite-mean stationary version exists if $g<0$ and only if $g\le0$, and for two positive coefficients exactly when
$g<0$ (Theorem~\ref{thm:sharp}). When the coefficients differ and the
larger, $\bmax$, is below one, the critical Hawkes mass is unique, lies strictly between the values $1-\bmax$ and
$1-\bmin$ of
the two symmetric models, and depends on the ratio of the Hawkes and Zumbach decay rates, with distinct explicit limits
at fast and slow Hawkes decay (Proposition~\ref{prop:bracket}). The same two coefficients and the same Hawkes mass can
therefore lie on either side of the boundary depending on the ratio of time scales, and the endogeneity of a sign-split
model is a property of its time scales as well as its coefficients. Both halves of the boundary are proved for the
point process itself, beyond its scaling limit: for the ``only if'' half the finite-mean hypothesis enters through the
stationarity identity, applied to a sub-solution of the generator that is shifted and cut off
(Appendix~\ref{app:sharp}), which is the technical contribution of the theorem. The condition
$\nH+m_2\max(\beta_+,\beta_-)<1$, with $m_2$ the second moment of the marks, is a sufficient condition for mixtures of
exponential kernels and any shift, conservative when a Hawkes term is present (Proposition~\ref{prop:suff}). When both
coefficients are positive, a shift and marks enter the sharp boundary only through the factor $m_2$
(Proposition~\ref{prop:shiftmarks}). Without a Hawkes term the diffusion limit of the trend has an explicit stationary
density with a different power-law tail on each side, the two-sided extension of the Student law of the symmetric case.
For trend kernels with weights of mixed sign the two sides mix and the boundary depends on the weights as well as the
larger coefficient (Proposition~\ref{prop:mixed}), which is why the fitted weights are constrained to be non-negative.

The second concerns a directional version, with up and down events and sign-split coefficients on one trend, in which
crashes and rallies are escapes over the barrier of a cubic potential (Section~\ref{sec:directional}). For one side,
without linear excitation and with a constant baseline, we prove that the leading exponent of the mean escape time is
the action of the jump process, and that the escape time divided by its mean converges to a unit exponential law
(Theorem~\ref{thm:leading}). The finance statement that follows concerns feedback that dominates the baseline at the
threshold: there the barrier scales as the inverse of the feedback coefficient, rather than its inverse square as in the Kramers picture, with an explicit
dilogarithm limit (Proposition~\ref{prop:Ic}). The Kramers exponent and its refinement with state-dependent noise are
upper bounds on the action that it approaches when the feedback at the threshold is weak relative to the baseline,
with a two-sided inequality (Proposition~\ref{prop:Sj}). For the two-sided model the log-odds of rally against
sell-off are to leading order the difference of the two actions (Theorem~\ref{thm:odds}). For exponential-mixture kernels and constant baselines, the directional model with a saturating quadratic term is
stationary with finite mean intensities exactly when the spectral radius of its linear kernel masses is below one
(Proposition~\ref{prop:dirstat}).

\paragraph{Inference.} The kink is tested by a likelihood ratio of $M_1$ against $M_2$ with the leverage shift free
under the null, its size assessed by simulation (Section~\ref{sec:inference}). The shift belongs in the null: when the
truth is a shift of half a trend standard deviation or more, a kink test that imposes $b=0$ rejects in
$\mcWrongLo$--$\mcWrongHi\%$ of simulated samples. With the shift free the test is close to nominal size from
$\ipTen^4$ events when the quadratic feedback is clearly present and the shift is at most half a trend standard
deviation, and a floored leverage-extended test holds the size
under leverage with a memory of its own in the design simulated (Section~\ref{sec:mc2}). For the saturated directional model the
likelihood is exact (Section~\ref{sec:data}). We also propose a week-level sign-flip test of directional mirror symmetry
that stays size-valid under the variance inflation seen in FX data, whatever the misspecification within a week
(Section~\ref{sec:kinkfx}).%

\paragraph{FX evidence.} Section~\ref{sec:empirical} places models fitted to FX quotes relative to the theory. We fit the directional model to public historical quotes of \citet{Dukascopy}, threshold-sampled
at $\txHalfPip$~pip, for USDJPY, EURUSD and GBPUSD in \txYearFirst--\txYearLast{} (Section~\ref{sec:empirical}). At
this threshold the short memory of the quotes is better described by a same-direction continuation lasting a median
$\sxTstarMed$~s than by exponential momentum with one or two time scales, in each of the \txNbusy{} weeks compared, the
\txNgbp{} GBPUSD weeks, one per quarter, and six USDJPY weeks in which single-kernel fits preferred saturation; in a
model-free check this time scale moves with the threshold. Beyond this short memory, a slow quadratic term in
recent price activity improves the fit in all \sxSlowN{} GBPUSD and USDJPY weeks compared. %
Fitted to the same weeks, the univariate model, with its baseline held constant, meets the sufficient stationarity
condition of Proposition~\ref{prop:suff} in every week, and its critical Hawkes mass, the boundary for every shift
when both coefficients are positive as they are in all fits (Proposition~\ref{prop:shiftmarks}), lies at least
\uvGapMin{} above its fitted Hawkes mass. %
The index and gain of Section~\ref{sec:fxtheory} place each fitted model
relative to the barrier picture. At $\txHalfPip$~pip all single-kernel GBPUSD fits, and all single-kernel fits whose cap lies below
\txLtCut{} jumps, have a globally stable mean field, which contracts to a single equilibrium
(Proposition~S1). At one pip \kapOneMulti{} of the \txNgbp{} GBPUSD clip fits have several equilibria with the cap just
beyond the threshold, a necessary condition for a barrier. %

\paragraph{Related literature.} Sign-dependent trend feedback has several existing forms, to which the kink is
complementary. The general QHawkes intensity of \citet{BlancDonierBouchaud2017} contains, next to the
quadratic kernel, a linear leverage kernel, which they find close to zero on intraday US stock data; it is carried into the multivariate theory by \citet{AubrunBenzaquenBouchaud2023} and estimated
non-parametrically by \citet{AubrunBenzaquenBouchaud2025}, and signed linear kernels are estimated for order-book events by
\citet{FossetBouchaudBenzaquen2022}. \citet{DandapaniJusselinRosenbaum2019} derive super-Heston rough volatility from
symmetric quadratic Hawkes processes, the quadratic rough Heston model of
\citet{GatheralJusselinRosenbaum2020} encodes the asymmetry in the shift of a parabola, and signed-trend effects at the
daily scale appear in the path-dependent volatility model of \citet{GuyonLekeufack2023}. In discrete time the kink
stands to a linear leverage term as a threshold ARCH coefficient \citep{GlostenJagannathanRunkle1993,Zakoian1994}
stands to the linear term of quadratic ARCH \citep{Sentana1995}, and asymmetric linear excitation between up and down moves
underlies the microstructural account of leverage of \citet{ElEuchFukasawaRosenbaum2016} and the two-tailed model of
extreme returns of \citet{TomlinsonGreenwoodMucha2021}. The closest model is the
bivariate up/down QHawkes process of \citet{ChudasamaIyer2025}, whose asymmetry is carried by unequal kernel weights
inside a single square rather than by a kink on the sign of the trend; Section~\ref{sec:directional} states the
differences. The barrier picture of crashes is that of \citet{BouchaudCont1998}, with an Arrhenius--Kramers law
\citep{Kramers1940,HanggiTalknerBorkovec1990}, and \citet{FossetBouchaudBenzaquen2020} find a cubic barrier and a
Kramers-type time to crisis inside a Hawkes process with quadratic feedback, derived in a diffusion approximation. That
the escape exponent of a jump process is the action of its master equation is classical
\citep{HanggiGrabertTalknerThomas1984,DykmanMoriRossHunt1994,DoeringSargsyanSander2005,AssafMeerson2017}; our
contribution there is a self-contained proof for sign-split quadratic trend feedback, the closed form of the diffusion
exponent and the strong-feedback limit, which extend the computation beyond the weak-feedback regime. Branching
ratios as a measure of reflexivity go back to \citet{FilimonovSornette2012}, and \citet{WehrliWheatleySornette2021}
study how they depend on the time scale and on the treatment of the baseline. On estimation,
Section~\ref{sec:inference} describes a latent-source ECME algorithm in self-contained form.\footnote{The ECME approach for a ZHawkes model with a time-varying
baseline was presented by \citet{PolverinoLillo2026} as a poster at the CFM--Imperial Workshop on Quantitative
Finance, hosted by Deutsche Bank, London, November \txDateYear.}

\paragraph{Organisation.} Section~\ref{sec:model} sets out the model and the nested hierarchy,
Section~\ref{sec:stability} the stationarity theory, Section~\ref{sec:inference} the estimation and the kink test, and
Section~\ref{sec:directional} the directional model and its escape analysis. Section~\ref{sec:empirical} reports the
FX evidence, and Section~\ref{sec:discussion} concludes with its consequences and the next steps.
Appendices~\ref{app:proofs}--\ref{app:dirproofs} prove the mean identity, the sufficient and necessary conditions, the
sharp criterion with the eigenvalue theory behind it, and the escape-time theorems. The online supplement, whose
sections, equations, tables and statements carry the prefix~S, holds the other proofs
(Sections~S1--S4), the numerical methods and results
(Section~S5), and details of the FX analysis, the inference and the examples. Each mathematical statement carries its status in its label:
Theorem, Proposition and Lemma are proved; Conjecture and Numerical result mark statements supported by computation. We write AZHawkes for the
univariate model of Section~\ref{sec:model}; the asymmetry meant throughout is the sign split of the quadratic
coefficient, a kink on the sign of the trend.

\section{The model}\label{sec:model}

\subsection{Univariate AZHawkes}

Price changes occur at the event times $t_i$ of a simple point process $N$. Event $i$ carries a price
change $\Delta P_i$ with sign $\epsilon_i\in\{-1,+1\}$ and a standardised \emph{signed} mark
\begin{equation}\label{eq:marks}
x_i=\frac{\Delta P_i}{r(t_i)}=\epsilon_i|x_i|,\qquad
r(t):=\E\bigl[\,|\Delta P|\;\big|\;\text{event at time of day }t\,\bigr],
\end{equation}
so that $r$ is a per-event size pattern (Section~\ref{sec:marks}), $\E|x_i|=1$, and the second moment
$m_2:=\E[x_i^2]\ge1$ equals one exactly when the marks are pure signs. The trend variable is
\begin{equation}\label{eq:trend}
Z(t)=\sum_{t_i<t}\kappa(t-t_i)\,x_i,\qquad
\kappa(u)=\sum_{j=1}^{J}w_j e^{-\omega_j u},\qquad \int_0^\infty\kappa(u)^2\,du=1 .
\end{equation}
For $J=1$, $\kappa(u)=\sqrt{2\omega}\,e^{-\omega u}$. With $J\ge2$ the vector of exponential components is
a Markov state. Write $\pp{x}=\max(x,0)$ and $\pn{x}=\min(x,0)$, so that $\pn{x}^2=x^2$ for $x<0$ and $0$
otherwise. The conditional intensity is
\begin{equation}\label{eq:intensity}
\lambda(t)=\mu(t)+\sum_{t_i<t}\varphi(t-t_i)+\beta_+\pp{Z(t)-b}^2+\beta_-\pn{Z(t)-b}^2,
\qquad \beta_\pm\ge0,\ b\in\R .
\end{equation}
Here $\mu(t)>0$ is a deterministic baseline, for example of log-spline form,
$\mu(t)=n_\mu e^{h_{\boldsymbol\eta}(t)}/\!\int e^{h_{\boldsymbol\eta}}$, in which
$n_\mu>0$ is the baseline level and $h_{\boldsymbol\eta}$ a spline in the time of day with coefficients
$\boldsymbol\eta$ (Section~\ref{sec:data} uses a per-day level); $\varphi\ge0$ is the Hawkes kernel with mass $\nH=\int_0^\infty\varphi$, for which we use
the multi-exponential approximation to a power law of \citet{HardimanBercotBouchaud2013}; and $b$ is a
leverage shift. The kink is placed at the vertex $Z=b$ of the shifted parabola, not at zero trend: the
coefficient is $\beta_+$ when the trend is above $b$ and $\beta_-$ when it is below. The reason is
positivity, discussed below. The alternative $\bar\beta(Z-b)^2+\gamma Z|Z|$, with the kink at zero
trend, is a different model that is not nested in \eqref{eq:intensity} and can take negative values; we
do not study it. When it is the truth our test detects the kink at the points simulated, but the
fitted $\gamma$ does not estimate it (supplement, Section~S7.6).

With $Y=Z-b$, $\bar\beta=(\beta_++\beta_-)/2$ and $\gamma=(\beta_+-\beta_-)/2$,
\begin{equation}\label{eq:gamma}
\beta_+\pp{Y}^2+\beta_-\pn{Y}^2=\bar\beta\,Y^2+\gamma\,Y|Y| ,
\end{equation}
which is checked separately on $Y>0$ and $Y<0$. The model therefore adds to the ZHawkes intensity one
odd term, $\gamma Y|Y|$, of the same degree as the Zumbach term. A crash-type asymmetry, in which falling
prices feed activity more than rising ones, is $\gamma<0$.

\paragraph{Positivity.} Every term in \eqref{eq:intensity} is non-negative, so
$\lambda(t)\ge\mu(t)>0$ for all $b$ and all $\beta_\pm\ge0$. No constraint linking the odd term to
the even one is needed. This differs from an additive linear leverage term $\ell\,Z_L$, with a
coefficient $\ell$ and a trend $Z_L$ built like $Z$ from a leverage kernel of its own, which must
be dominated by the remaining terms for the intensity to stay positive, or floored. The shifted
parabola is the case in which the leverage kernel is proportional to $\kappa$; the floored
extension is in Section~\ref{sec:mc2}.

\subsection{Nested hierarchy}

\begin{center}
\begin{tabular}{lll}
\toprule
level & restriction & description \\
\midrule
$M_0$ & $b=0,\ \gamma=0$ & ZHawkes with time-varying baseline \\
$M_1$ & $\gamma=0$ & ZHawkes with leverage shift (shifted parabola, QARCH type) \\
$M_2$ & none & AZHawkes \\
\bottomrule
\end{tabular}
\end{center}

The two asymmetries have different shapes in the trend. Let $f(Z)$ denote the quadratic part of
\eqref{eq:intensity}. For the shifted parabola ($\gamma=0$) and for the pure kink ($b=0$) respectively,
\begin{equation}\label{eq:shapes}
f(Z)-f(-Z)=-4\bar\beta\,b\,Z,\qquad\qquad f(Z)-f(-Z)=2\gamma Z^2\quad(Z>0).
\end{equation}
The gap between the response to an up-trend and to a down-trend of equal size is linear in the size
under $M_1$ and quadratic under the kink, which is what identifies $\gamma$ separately from $b$. When
both are present the statement is about the vertex: with $Y=Z-b$, the gap $f(b+Y)-f(b-Y)=2\gamma Y^2$
between equal excursions on the two sides of the vertex is purely quadratic for every $b$, while the
location of the vertex is $b$. But the two regressors are close. As an illustration, for a centred
Gaussian $Z$, $\E[Z\cdot Z|Z|]=\E|Z|^3=2\sqrt{2/\pi}\,\sigma^3$ and $\E[(Z|Z|)^2]=3\sigma^4$, so
\begin{equation}\label{eq:corr}
\mathrm{corr}(Z|Z|,Z)=\frac{2\sqrt{2/\pi}}{\sqrt3}\approx\gAcorrGauss .
\end{equation}
The trend of the model is not Gaussian (it has power-law tails, Section~\ref{sec:diffusion}), so the
number is indicative only. What matters for the test is that the two effects are confounded: a test
of $\gamma=0$ that imposes $b=0$ attributes leverage to the kink, and in the simulations of
Section~\ref{sec:mc} it does so in almost every sample. We therefore always test
$\gamma=0$ as $M_1$ against $M_2$ (Section~\ref{sec:test}). ``Against leverage'' here means against
leverage of the shifted-parabola form, on the memory $\kappa$ of the Zumbach term; a leverage kernel
with a memory of its own is outside $M_1$, and under such a null the test rejects too often, the
more so the larger the sample. Extending $M_1$ and $M_2$ by a floored linear leverage term restores
the size under that null at the one configuration simulated, at the cost of a $\chi^2_1$ reference
that is anti-conservative when leverage is absent (Section~\ref{sec:mc2}).

\subsection{Sign convention and prior expectation}

At intraday scale (returns over one to five minutes) the linear leverage term has been found close to
zero on US stocks \citep{BlancDonierBouchaud2017} and not always relevant on futures and stocks
\citep{AubrunBenzaquenBouchaud2025}, so a failure to reject $\gamma=0$ there
would carry little information. The setting in which a sign is predicted in advance is foreign exchange:
for carry pairs the crash side is the appreciation of the funding currency
\citep{BrunnermeierNagelPedersen2008}. On FX data the asymmetry is studied in the directional model, where the
carry prediction concerns the sign of a directional contrast, not of $\gamma$ (Section~\ref{sec:kinkfx}).

\section{Stability and mean intensity}\label{sec:stability}

Throughout this section the baseline is constant, $\mu(t)\equiv\linf>0$. The mean identity and the
sufficient condition are stated for a general shift $b$ and for marks with second moment $m_2$. The
sharp results of Sections~\ref{sec:diffusion}--\ref{sec:sharp} are stated for $b=0$ and unit marks,
$x_i=\epsilon_i$; Section~\ref{sec:ext} says what carries over. Two decay rates appear, $\theta$ for
the Hawkes kernel and $\omega$ for the Zumbach kernel. We call $\theta/\omega$ the \emph{decay-rate
ratio}; ``fast Hawkes decay'' means $\theta/\omega$ large, that is, a Hawkes memory that is short
relative to the memory of the trend.

\begin{assumption}[Signs]\label{ass:signs}
Marks are unit, $x_i=\epsilon_i$, and conditionally on the strict past of the marked process and
on an event at $t_i$, $\epsilon_i=\pm1$ with probability $\tfrac12$ each: the sign is independent
of the past and of the event time $t_i$, so that $P(t)=\sum_{t_i\le t}\epsilon_i$ is a
martingale.
\end{assumption}

\begin{assumption}[Marks]\label{ass:marks}
Conditionally on the strict past of the marked process and on an event at $t_i$, the standardised
mark $x_i$ has a fixed law with $\E[x_i]=0$ and $0<\E[x_i^2]=m_2<\infty$.
\end{assumption}

Assumption~\ref{ass:signs} is the case $m_2=1$ of Assumption~\ref{ass:marks}. Under the normalisation
\eqref{eq:marks}, $\E|x_i|=1$ and hence $m_2\ge1$, with equality only for sign marks. The size pattern
$r(t)$ of \eqref{eq:marks} does not enter the dynamics: the intensity depends on the standardised
marks only, and $m_2$ is their second moment.

\begin{assumption}[Exponential kernels]\label{ass:exp}
$\varphi(u)=\nH\theta e^{-\theta u}$ and $\kappa(u)=\sqrt{2\omega}\,e^{-\omega u}$, with
$\theta,\omega>0$.
\end{assumption}

Under Assumptions~\ref{ass:signs} and~\ref{ass:exp} with $b=0$ the pair $(Z,H)$,
$H(t)=\sum_{t_i<t}\varphi(t-t_i)$, is a piecewise deterministic Markov process \citep{Davis1984}:
between events $\dot Z=-\omega Z$ and $\dot H=-\theta H$; at an event, which occurs at rate
\begin{equation}\label{eq:lam-stab}
\lambda=\linf+H+\beta_+\pp{Z}^2+\beta_-\pn{Z}^2 ,
\end{equation}
$Z$ jumps by $\pm\sqrt{2\omega}$ with probability $\tfrac12$ each and $H$ jumps by $\nH\theta$.
Write $\bmax=\max(\beta_+,\beta_-)$ and $\bmin=\min(\beta_+,\beta_-)$.

\begin{definition}\label{def:fmsv}
A \emph{finite-mean stationary version} is a stationary marked point process on $\R$ whose conditional
intensity with respect to its own history is \eqref{eq:intensity} with $\mu\equiv\linf$ (which is
\eqref{eq:lam-stab} when $b=0$), with $\Lambda:=\E[\lambda(t)]<\infty$.
\end{definition}

The qualifier ``finite-mean'' matters. Quadratic Hawkes processes can admit stationary states with
infinite mean intensity \citep{AubrunBenzaquenBouchaud2021}; every boundary below is the boundary of the
finite-mean regime.

\subsection{Mean identity and bounds}

\begin{proposition}[Mean identity with shift and marks]\label{prop:mean}
Let Assumption~\ref{ass:marks} hold, $\varphi\ge0$ with $\int\varphi=\nH$, $\int\kappa^2=1$ (no
exponential form is required) and $b\in\R$. For every finite-mean stationary version, $\E[Z]=0$,
$\E[Z^2]=m_2\Lambda$, and with $a_+:=\E\pp{Z-b}^2$, $a_-:=\E\pn{Z-b}^2$,
\begin{equation}\label{eq:meanid}
\Lambda\,(1-\nH)=\linf+\beta_+a_++\beta_-a_-,\qquad a_++a_-=m_2\Lambda+b^2 .
\end{equation}
Consequently $\nH+m_2\bmin<1$ is necessary, and
\begin{equation}\label{eq:bounds}
\frac{\linf+\bmin b^2}{1-\nH-m_2\bmin}\;\le\;\Lambda\;\le\;\frac{\linf+\bmax b^2}{1-\nH-m_2\bmax},
\end{equation}
the upper bound holding when $\nH+m_2\bmax<1$. Moreover
$\Lambda=(\linf+\bar\beta b^2)/(1-\nH-m_2\bar\beta)$ if and only if $(\beta_+-\beta_-)(a_+-a_-)=0$.
\end{proposition}

The identity \eqref{eq:meanid} is one equation in two unknowns, $\Lambda$ and the split
$a_+:a_-$. It closes when $\beta_+=\beta_-$. When $\beta_+\ne\beta_-$ it does not: the split is a
property of the law of $Z$ that first moments do not determine, and in general $a_+\ne a_-$
(Section~\ref{sec:diffusion}). The shift enters the mean through $b^2$ and does not enter the
stability conditions; marks multiply the quadratic coefficients by $m_2$.

\begin{proposition}[Two necessary conditions]\label{prop:necessary}
Let Assumptions~\ref{ass:signs} and~\ref{ass:exp} hold, $b=0$ and $\nH\ge0$. If a finite-mean
stationary version exists, then $\nH+\bmin<1$ and $\bmax<1$.
\end{proposition}

The first condition is Proposition~\ref{prop:mean}. The second holds for every $\nH$, $\theta$ and
$\omega$ (Appendix~\ref{app:nh0}). Neither is sufficient when $\nH>0$ and $\beta_+\ne\beta_-$.

\subsection{Symmetric case}

\begin{proposition}[Symmetric case]\label{prop:sym}
Let $\beta_+=\beta_-=\nZ$, let Assumption~\ref{ass:marks} hold and $b\in\R$.
\begin{enumerate}
\item[(i)] (General $\varphi\ge0$ and $\kappa$ with $\int\kappa^2=1$.) If a finite-mean
stationary version exists then $\nH+m_2\nZ<1$ and
\begin{equation}\label{eq:meanshift}
\Lambda=\frac{\linf+\nZ b^2}{1-\nH-m_2\nZ}.
\end{equation}
\item[(ii)] (For $\varphi$ and $\kappa$ finite mixtures of exponentials, as in
Proposition~\ref{prop:suff}, with $\int\kappa^2=1$.) A finite-mean stationary version exists if and only if
$\nH+m_2\nZ<1$.
\end{enumerate}
\end{proposition}

Part (i) is immediate from \eqref{eq:meanid}; for $b=0$ and unit marks the mean formula is that of
\citet{BlancDonierBouchaud2017}. Existence for a general non-exponential $\varphi$ is not proved here; why the usual
monotone construction does not apply, and two simulations of \eqref{eq:meanshift}, are in the supplement
(Section~S8.1).%

\subsection{Sign-split case: a sufficient condition}

\begin{proposition}[Sufficient condition]\label{prop:suff}
Let Assumption~\ref{ass:marks} hold, let $\varphi(u)=\sum_{k}n_k\theta_ke^{-\theta_ku}$ with
$n_k,\theta_k>0$ and $\nH=\sum_kn_k$, and let $\kappa(u)=\sum_{j}w_je^{-\omega_ju}$ with real weights
$w_j$ and $\omega_j>0$. For every $b\in\R$, if
\begin{equation}\label{eq:suff}
\nH+m_2\,\bmax\int_0^\infty\kappa(u)^2\,du<1 ,
\end{equation}
a finite-mean stationary version exists. Under the normalisation $\int\kappa^2=1$ the condition is
$\nH+m_2\bmax<1$, the mean satisfies \eqref{eq:bounds}, and for sign marks the condition is
$\nH+\bmax<1$. Under Assumptions~\ref{ass:signs} and~\ref{ass:exp} with $b=0$ the law of the state
$(Z,H)$ of a finite-mean stationary version is, in addition, the unique invariant law of the Markov
process $(Z,H)$.
\end{proposition}

The proof (Appendix~\ref{app:lyap}) uses a Lyapunov function built from the Hawkes components and from a quadratic
form in the exponential components of the trend; uniqueness of the invariant law follows from Harris' theorem and is
proved for single-exponential kernels only.%

\begin{proposition}[No Hawkes term]\label{prop:nh0}
Let $\nH=0$, $b=0$, and let Assumptions~\ref{ass:signs} and~\ref{ass:exp} hold. A finite-mean
stationary version exists if and only if $\bmax<1$, for every $\omega>0$.
\end{proposition}

The ``if'' part is Proposition~\ref{prop:suff} and the ``only if'' part is Proposition~\ref{prop:necessary}, proved
in Appendix~\ref{app:nh0} with no restriction on $\omega$. The mean identity alone does not give the ``only if'' part,
and the proposition is specific to a single-exponential $\kappa$: for a trend kernel with weights of mixed sign it
fails (Proposition~\ref{prop:mixed}).%

\subsection{Diffusion limit without Hawkes term}\label{sec:diffusion}

Set $\nH=0$, keep $\linf,\beta_\pm$ fixed and let $\omega\to0$. Jumps of $Z$ are then small and $Z$
is approximated by the diffusion
\begin{equation}\label{eq:diffusion}
dZ=-\omega Z\,dt+\sqrt{2\omega\,\lambda(Z)}\,dB_t,\qquad
\lambda(z)=\linf+\beta_+\pp{z}^2+\beta_-\pn{z}^2 ,
\end{equation}
with $B$ a Brownian motion.

\begin{proposition}[Stationary law of the diffusion]\label{prop:diff}
Let $\beta_\pm\ge0$.
\begin{enumerate}
\item[(i)] The diffusion \eqref{eq:diffusion} is positive recurrent for all $\beta_\pm$, with unique
stationary density
\begin{equation}\label{eq:density}
p(z)=C\Bigl(1+\frac{\beta_\pm z^2}{\linf}\Bigr)^{-1-\frac{1}{2\beta_\pm}},\qquad z\gtrless0,
\end{equation}
with one constant $C$ for both sides, so that $p$ is continuous at $0$. It does not depend on
$\omega$. For a side with $\beta=0$ the factor is $\exp(-z^2/(2\linf))$.
\item[(ii)] The tails are side-specific: on a side with $\beta_\pm>0$, $p(z)\sim c_\pm|z|^{-2-1/\beta_\pm}$ as $z\to\pm\infty$.
\item[(iii)] With $h(\beta):=B\bigl(\tfrac12,\tfrac12+\tfrac1{2\beta}\bigr)/\sqrt\beta$,
$h(0):=\sqrt{2\pi}$, where $B$ is the Beta function,
\begin{equation}\label{eq:Pplus}
P_+:=\P(Z>0)=\frac{h(\beta_+)}{h(\beta_+)+h(\beta_-)},\qquad P_-=1-P_+ .
\end{equation}
\item[(iv)] $\E[\lambda]<\infty$ if and only if $\bmax<1$, and then
\begin{equation}\label{eq:e}
\frac{\E[\lambda]}{\linf}=\xi(\beta_+,\beta_-):=\frac{P_+}{1-\beta_+}+\frac{P_-}{1-\beta_-}.
\end{equation}
\end{enumerate}
\end{proposition}

For $\beta_+=\beta_-=\nZ$ the density \eqref{eq:density} is the Student law with $1+1/\nZ$ degrees of
freedom obtained by \citet{BlancDonierBouchaud2017} for the ZHawkes model without Hawkes term, a
Pearson diffusion \citep{FormanSorensen2008}; the proposition is its two-sided extension.

The function $h$ is strictly decreasing (Lemma~S5), so $P_+\ne\tfrac12$ whenever $\beta_+\ne\beta_-$:
although signs are symmetric, the trend spends more time on the side with the \emph{smaller} coefficient, which has
the lighter tail and the smaller mean excursion, and the extra time spent there is what keeps $\E[Z]=0$. Then
$a_+\ne a_-$ (Lemma~S6) and, by Proposition~\ref{prop:mean}, the mean is not $\linf/(1-\bar\beta)$; a worked example, with its density, is in the supplement
(Section~S8.1).%

\begin{proposition}[Convergence to the diffusion limit]\label{prop:difflimit}
Let $\nH=0$, $b=0$, let Assumptions~\ref{ass:signs} and~\ref{ass:exp} hold and $\bmax<1$. For
$\omega\in(0,1]$ let $\pi_\omega$ be the law of the trend under a finite-mean stationary version,
with mean intensity $\Lambda_\omega$. Then $\sup_{\omega\le1}\E_{\pi_\omega}|Z|^p<\infty$ for every
$p<\min\{3,1+1/\bmax\}$, and as $\omega\to0$: $\pi_\omega$ converges weakly to the law with density
\eqref{eq:density}, $\Lambda_\omega\to\linf\,\xi(\beta_+,\beta_-)$, $\P_{\pi_\omega}(Z>0)\to P_+$,
$\E_{\pi_\omega}\pp{Z}^2\to a_+$ and $\E_{\pi_\omega}\pn{Z}^2\to a_-$.
\end{proposition}

The rate of convergence is not known; exact simulations of the point process at finite $\omega$ are compared with
the limit in Numerical result~S1 of the supplement.%

\subsection{Beyond the max criterion}\label{sec:notnecessary}

With a Hawkes term, $\nH+\bmax<1$ is sufficient but not necessary (Theorem~\ref{thm:sharp} and
Proposition~\ref{prop:bracket} below). The reason is visible in
\eqref{eq:meanid}: writing $r=a_-/\Lambda$, the effective branching ratio is
$\nH+\beta_+(1-r)+\beta_-r$, a weighted average of the two coefficients. The maximum governs only if
the weight concentrates on the heavier side at criticality. For $\nH=0$ it does, because divergence
occurs through the heavy tail of $Z$ on that side. With a slow Hawkes term the divergence has to
come through $H$, and over the long memory of $H$ the trend visits both sides in fixed proportions.

Two limiting regimes show the mechanism; Proposition~\ref{prop:bracket}(ii),(iii) is their rigorous
form.
\begin{itemize}
\item \emph{Fast Hawkes decay}, $\theta/\omega\to\infty$: $H$ is slaved, $H\approx\nH\lambda$, so
$\lambda\approx(\linf+\beta_\pm Z^2)/(1-\nH)$, the $\nH=0$ model with coefficients
$\beta_\pm/(1-\nH)$. By Proposition~\ref{prop:nh0}, its mean is finite iff $\nH+\bmax<1$.
\item \emph{Slow Hawkes decay}, $\theta/\omega\to0$: $H$ is a slowly varying baseline. Given the
baseline, the quadratic channel multiplies it by $\xi(\beta_+,\beta_-)$ of \eqref{eq:e}, so
$\Lambda=\xi\,(\linf+\nH\Lambda)$: the mean is finite iff $\nH\,\xi(\beta_+,\beta_-)<1$, and then
$\Lambda=\linf\xi/(1-\nH\xi)$ when also $\omega/\linf\to0$; the value of the mean is a heuristic.
\end{itemize}
Since $\xi<1/(1-\bmax)$ strictly when $\beta_+\ne\beta_-$, the slow-decay condition is strictly weaker.
In the symmetric case $\xi=1/(1-\nZ)$ and both conditions reduce to $\nH+\nZ<1$. Also in the symmetric
case, the two regimes are those in which \citet{BlancDonierBouchaud2017} compute the tail exponent of
the ZHawkes process with a Hawkes term; the slaving argument reproduces their fast-Hawkes exponent
$1+(1-\nH)/\nZ$. The sign-split versions are ours.

\paragraph{A counterexample to necessity.} With $\nH+\bmax>1$ but $\nH\,\xi(\beta_+,\beta_-)<1$,
Proposition~\ref{prop:bracket}(iii) gives a finite-mean stationary version for all sufficiently small $\theta/\omega$,
without any eigenvalue computation. The supplement (Section~S8.1) works through one such pair, locates
the critical Hawkes mass with the eigenvalue $g$ defined below, and compares it with exact simulation.%

\subsection{The sharp criterion}\label{sec:sharp}

The large-scale diffusion of $(Z,H)$ used here is, for symmetric coefficients, the two-dimensional
limit process analysed by \citet{BlancDonierBouchaud2017}; what follows is its sign-split version, with
the question of stability in place of the tail exponent. At large scale, where $\linf$ and the jump
sizes are negligible, $(Z,H)$ follows the degree-one homogeneous diffusion
\[
dZ=-\omega Z\,dt+\sqrt{2\omega\lambda}\,dB_t,\qquad dH=\theta(\nH\lambda-H)\,dt,\qquad
\lambda=H+\beta(Z)Z^2 ,
\]
with $\beta(u)=\beta_+$ for $u>0$ and $\beta_-$ for $u<0$. For test functions $H\,f(u)$, $u=Z/\sqrt H$,
one finds $\tfrac{d}{dt}\E[H f(u)]=\E[H\,(\cA f)(u)]$ with
\begin{equation}\label{eq:A}
\cA f=\omega\bigl(1+\beta(u)u^2\bigr)f''-\bigl(\omega+\tfrac12V(u)\bigr)u f'+V(u)f,\qquad
V(u)=\theta\bigl(\nH(1+\beta(u)u^2)-1\bigr).
\end{equation}
Write $\vartheta=\theta/\omega$ and $c_H=1-\tfrac12\vartheta(1-\nH)$. The operator has the
Sturm--Liouville form
\begin{equation}\label{eq:SL}
\cA f=\frac{\omega}{w}(p f')'+Vf,\ \ w=\frac{p}{1+\beta(u)u^2},\ \
p(u)=\begin{cases}
\bigl(1+\beta u^2\bigr)^{-\frac{1-\vartheta/2}{2\beta}}\,e^{-\vartheta\nH u^2/4}, & \beta(u)=\beta>0,\\[3pt]
e^{-c_H u^2/2}, & \beta(u)=0,
\end{cases}
\end{equation}
and is symmetric in $L^2(w)=L^2(\R,w\,du)$. On a side with $\beta=0$ the weight decays if $c_H>0$ and
does not if $c_H\le0$, that is, if the Hawkes memory is fast, $\theta(1-\nH)\ge2\omega$.

\begin{proposition}[Principal eigenvalue]\label{prop:g}
Let $\nH\in(0,1)$, $\beta_\pm\ge0$ and $\bmax>0$.
\begin{enumerate}
\item[(i)] There are a number $g$ and a function $f>0$ in $L^2(w)$, unique up to a constant factor,
with $\cA f=gf$. Moreover $f(u)=O(1+u^2)$, and
\begin{equation}\label{eq:rayleigh}
g=\max_{\phi}\frac{-\omega\int p\,\phi'^2\,du+\int V\phi^2\,w\,du}{\int\phi^2\,w\,du},
\end{equation}
the maximum being over locally absolutely continuous $\phi\in L^2(w)$, $\phi\not\equiv0$, with
$\int p\,\phi'^2<\infty$; it is attained at $f$.
\item[(ii)] $g$ is the largest eigenvalue of $\cA$ in $L^2(w)$ and the only one with a positive
eigenfunction. If $h>0$ solves $\cA h=\mu h$ on $\R$, with no growth condition, then $\mu\ge g$.
\item[(iii)] $\max\{-\theta(1-\nH),\,-2\omega(1-\bmax)\}<g\le g_{\mathrm{sym}}(\bmax)$ and
$g\ge g_{\mathrm{sym}}(\bmin)$, where $g_{\mathrm{sym}}(\beta)$ is the top eigenvalue of the matrix of
Proposition~\ref{prop:symg}; the last two inequalities are strict when $\beta_+\ne\beta_-$.
\item[(iv)] $g/\omega$ is a function of $(\nH,\beta_+,\beta_-,\theta/\omega)$ alone. It is strictly
increasing in $\nH$, in $\beta_+$ and in $\beta_-$, and jointly continuous, including at $\bmin=0$.
\end{enumerate}
\end{proposition}

\begin{definition}\label{def:g}
$g=g(\nH,\beta_+,\beta_-,\theta,\omega)$ is the number of Proposition~\ref{prop:g}: the largest
eigenvalue of $\cA$ in $L^2(w)$. For $\bmax<1$ the critical Hawkes mass
$\nH^*(\beta_+,\beta_-,\theta/\omega)$ is the unique $\nH\in(0,1)$ at which $g=0$
(Proposition~\ref{prop:bracket}).
\end{definition}

The definition is made in $L^2(w)$ and not in the class of functions of quadratic growth; the two classes select the
same $g$ and the same eigenfunction (Remark~\ref{rem:class}), and the shape of the positive eigenfunction is
described in Appendix~\ref{app:g} (Lemma~\ref{lem:A}).%

\begin{proposition}[Symmetric case]\label{prop:symg}
Let $\nH\in(0,1)$ and $\beta_+=\beta_-=\beta>0$. Then $\mathrm{span}\{1,u^2\}$ is invariant under $\cA$ and $g$ is
the top eigenvalue $g_{\mathrm{sym}}(\beta)$ of
\[
\begin{pmatrix}\theta(\nH-1)&2\omega\\ \theta\nH\beta&2\omega(\beta-1)\end{pmatrix},
\]
whose determinant is $2\omega\theta(1-\nH-\beta)$; hence
$\operatorname{sign}g=\operatorname{sign}(\nH+\beta-1)$ for every $\theta/\omega$.
\end{proposition}

\begin{theorem}[Sharp criterion]\label{thm:sharp}
Let Assumptions~\ref{ass:signs} and~\ref{ass:exp} hold, $b=0$, $0<\nH<1$ and $\bmax>0$.
\begin{enumerate}
\item[(a)] If $g<0$, a finite-mean stationary version exists, and the law of its state is the unique
invariant law of $(Z,H)$.
\item[(b)] If $g>0$, no finite-mean stationary version exists. This holds for $\beta_\pm>0$ and for
$\bmin=0$, whatever the ratio $\theta/\omega$.
\item[(c)] If $g=0$ and $\beta_+,\beta_->0$, no finite-mean stationary version exists.
\end{enumerate}
For $g=0$ with $\bmin=0$ the question is open. For $\nH\ge1$ there is none, by
Proposition~\ref{prop:mean}.
\end{theorem}

The proof is in Appendix~\ref{app:sharp}. For (a) the large-scale eigenfunction yields a Lyapunov function for the
full point process. For (b) and (c) instability of the large-scale limit is not by itself enough; the finite-mean
hypothesis enters through the stationarity identity, applied to a sub-solution of the generator that is shifted and
cut off. %
Section~\ref{sec:directional} extends the model to persistent signs and sign-dependent intensities, and
Section~\ref{sec:fxtheory} applies that version to the fitted FX models.%

\begin{proposition}[Critical Hawkes mass: uniqueness, bracket and limits]\label{prop:bracket}
Let $0<\bmax<1$.
\begin{enumerate}
\item[(i)] For every $(\beta_+,\beta_-,\theta/\omega)$ the map $\nH\mapsto g$ is continuous and
strictly increasing on $(0,1)$ and has exactly one zero $\nH^*$; $g<0$ for $\nH<\nH^*$ and $g>0$ for
$\nH>\nH^*$. If $\beta_+\ne\beta_-$ then $1-\bmax<\nH^*<1-\bmin$ for every $\theta/\omega$; if
$\beta_+=\beta_-=\beta$ then $\nH^*=1-\beta$. $\nH^*$ is continuous in
$(\beta_+,\beta_-,\theta/\omega)$ and strictly decreasing in $\beta_+$ and in $\beta_-$.
\item[(ii)] (Fast Hawkes decay; Assumptions~\ref{ass:signs} and~\ref{ass:exp}, $b=0$.) For every
$\nH\in(1-\bmax,1)$ there is $r_1<\infty$ such that no finite-mean stationary version exists when
$\theta/\omega\ge r_1$. Consequently $\nH^*\to1-\bmax$ as $\theta/\omega\to\infty$, and
$g/\omega\to2\bigl(\bmax/(1-\nH)-1\bigr)$ for every $\nH\in(0,1)$.
\item[(iii)] (Slow Hawkes decay; same assumptions.) With $\xi$ the function of \eqref{eq:e}: if
$\nH\,\xi<1$ there is $r_0>0$ such that a finite-mean stationary version exists when
$\theta/\omega\le r_0$; if $1/\xi<\nH<1$ there is $r_0>0$ such that none exists when
$\theta/\omega\le r_0$. Consequently $\nH^*\to1/\xi(\beta_+,\beta_-)$ as $\theta/\omega\to0$, and
$g/\theta\to\nH\xi-1$ for every $\nH\in(0,1)$.
\end{enumerate}
Outside the standing hypothesis: if $\bmax\ge1$ then $g>0$ for every $\nH\in(0,1)$.
\end{proposition}

By (i) and Theorem~\ref{thm:sharp}, under Assumptions~\ref{ass:signs} and~\ref{ass:exp} with $b=0$
and $\beta_\pm>0$ a finite-mean stationary version exists if and only if $\nH<\nH^*$; when $\bmin=0$
it exists for $\nH<\nH^*$, does not for $\nH>\nH^*$, and the point $\nH=\nH^*$ is open. The existence
and non-existence statements in (ii) and (iii) are proved at the level of the process, with explicit
super- and sub-solutions and without the eigenvalue (supplement, Section~S2.1); the thresholds
$r_0$, $r_1$ produced by the proof are explicit and far from sharp.

\begin{proposition}[Upper end of the bracket]\label{prop:upperone}
Let $0<\bmax<1$ and $\beta_+\ne\beta_-$.
\begin{enumerate}
\item[(i)] If $\bmin=0$, then $\nH^*<1/\xi(\beta_+,\beta_-)$ for every $\theta/\omega\in(0,\infty)$.
\item[(ii)] For every pair there are $0<\vartheta_0\le\vartheta_1<\infty$ such that
$\nH^*<1/\xi(\beta_+,\beta_-)$ when $\theta/\omega<\vartheta_0$ or $\theta/\omega>\vartheta_1$.
\end{enumerate}
\end{proposition}

The proofs are in Section~S2.1 of the supplement: (i) pairs the generator with the adjoint eigenfunction at $g=0$, and
(ii) uses a trial function in \eqref{eq:rayleigh} at small ratios.%

\paragraph{Relation to scaling limits.} Rough and super-Heston volatility arise as scaling limits of quadratic Hawkes
processes near instability: in the symmetric case of \citet{DandapaniJusselinRosenbaum2019} the nearly unstable regime
is the one in which the linear mass and the quadratic norm add up to one, so that the distance to instability is
$1-\nH-\nZ$, and \citet{ChudasamaIyer2025} carry the construction to unequal up and down weights, with the average of
the two quadratic weights in the corresponding sum. Proposition~\ref{prop:bracket} says that for a kink this sum is not
the distance to instability. Under its hypotheses the boundary is $\nH=\nH^*(\beta_+,\beta_-,\theta/\omega)$, which for
$\beta_+\ne\beta_-$ moves with the ratio of decay rates and tends to $1-\bmax$ at fast Hawkes decay; there are therefore
parameter points with $\nH+\bar\beta<1$ and no finite-mean stationary version. A nearly unstable limit of the kinked
model has to approach the surface $g=0$ rather than the plane $\nH+\bar\beta=1$. Our results are for single-exponential
kernels, whereas those limits use heavy-tailed linear kernels; how the kink enters a rough limit is not treated here.

\begin{conjecture}[Upper end of the bracket]\label{conj:slow}
Let $0<\bmin<\bmax<1$. For every $\theta/\omega\in(0,\infty)$, $\nH^*\le1/\xi(\beta_+,\beta_-)$.
\end{conjecture}

By Proposition~\ref{prop:upperone}(ii) the conjecture concerns intermediate ratios only. There the evidence is
numerical: three independent computations find the eigenvalue at $\nH=1/\xi$ positive, up to solver error, wherever it can be resolved
(supplement, Section~S5.2).%

\begin{figure}[t]
\centering
\includegraphics[width=0.72\linewidth]{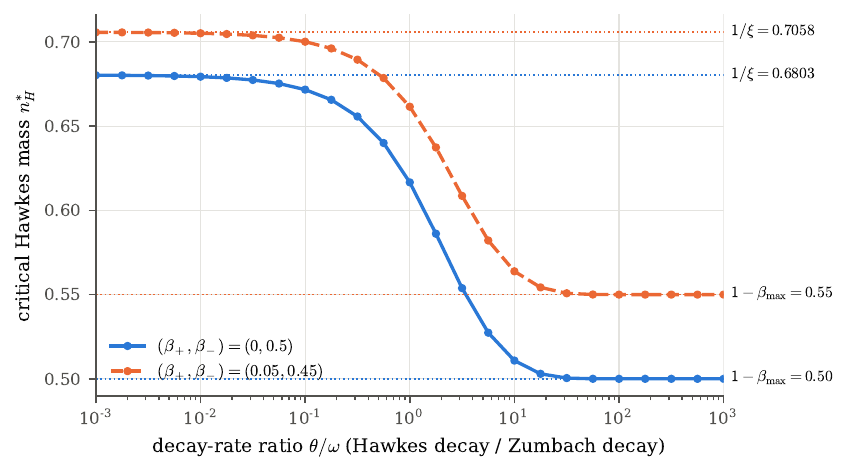}
\caption{Critical Hawkes mass $\nH^*$ against $\theta/\omega$ for two sign-split coefficient pairs.
Dotted lines: the fast-decay limit $1-\bmax$ (a proved strict lower bound,
Proposition~\ref{prop:bracket}) and the slow-decay limit $1/\xi(\beta_+,\beta_-)$ (a proved limit;
that it is an upper bound is proved when one coefficient is zero and at small and large ratios,
Proposition~\ref{prop:upperone}, and is Conjecture~\ref{conj:slow} otherwise).}
\label{fig:crit}
\end{figure}

Figure~\ref{fig:crit} shows $\nH^*$ against $\theta/\omega$ for two sign-split pairs: it falls from the slow-decay
limit $1/\xi$ towards the fast-decay limit $1-\bmax$, which it approaches fast at large ratios. The tabulated values,
the solver and two scans over coefficient pairs are in Numerical result~S2; monotonicity of $\nH^*$ in
$\theta/\omega$ is not proved. Replacing the test functions $Hf(u)$ by $H^\alpha f(u)$ suggests that the stationary
intensity has a power-law tail whose index exceeds one exactly when $g<0$; this heuristic is compared with exact
simulation in Numerical result~S3.%

\paragraph{Dependence of the mean on the time scales.} The process is invariant under a change of time unit, so
$\Lambda/\linf$ is a function of $(\nH,\beta_\pm,\theta/\omega,\omega/\linf)$: the stability boundary depends on
$\theta/\omega$ alone, while for $\beta_+\ne\beta_-$ the mean depends on both ratios, so no formula for it in
$(\nH,\beta_+,\beta_-)$ alone can be exact (simulations in the supplement, Section~S8.1).%

\subsection{Shift, marks and multi-exponential kernels}\label{sec:ext}

The fitted model has a shift, may have marks with $m_2>1$, and has
$\varphi(u)=\sum_{k=1}^{K}n_k\theta_ke^{-\theta_ku}$ and $\kappa(u)=\sum_{j=1}^{J}w_je^{-\omega_ju}$ with
$\int\kappa^2=1$. Its Markov state is $(H_1,\dots,H_K,Z_1,\dots,Z_J)$, with $Z_j$ the $j$-th
exponential component of the trend, which jumps by $w_j$ per unit mark. On functions $F$ that are
homogeneous of degree one under $(H,Z)\mapsto(r^2H,rZ)$ the large-scale generator is
\begin{equation}\label{eq:G}
\cG F=\sum_k\theta_k(n_k\lambda_0-H_k)\,\partial_{H_k}F-\sum_j\omega_jZ_j\,\partial_{Z_j}F
+\tfrac12m_2\lambda_0\sum_{j,l}w_jw_l\,\partial^2_{Z_jZ_l}F ,
\end{equation}
with $\lambda_0=\sum_kH_k+\beta(Z)Z^2$.
Neither $b$, $\linf$ nor the mark law beyond $m_2$ enters $\cG$.

\begin{proposition}[Shift and marks, $\beta_\pm>0$]\label{prop:shiftmarks}
Let Assumptions~\ref{ass:marks} and~\ref{ass:exp} hold, $\nH\in(0,1)$, $\beta_\pm>0$, and let $g$ be
the eigenvalue of Definition~\ref{def:g} evaluated at the coefficients
$(m_2\beta_+,m_2\beta_-)$. For every $b\in\R$ and $\linf>0$: (a) if $g<0$ a finite-mean stationary
version exists; (b) if $g>0$ none exists. The boundary is thus
$\nH^*(m_2\beta_+,m_2\beta_-,\theta/\omega)$, whatever the shift and whatever the mark law beyond its
second moment.
\end{proposition}

The proof compares generators (supplement, Lemma~S2 and Section~S2.2): for a homogeneous test
function of degree one, the generator of the point process equals $\cG F$ plus terms of lower order, and marks
rescale the trend by $\sqrt{m_2}$, which turns $\beta_\pm$ into $m_2\beta_\pm$. The proposition is not proved when
one coefficient is zero, nor at $g=0$: the eigenfunction then decays on one side and is not comparable to the
state.%

\begin{proposition}[Multi-exponential kernels]\label{prop:multi}
Let Assumption~\ref{ass:marks} hold, $b\in\R$, and let $\varphi$, $\kappa$ be as above.
\begin{enumerate}
\item[(i)] (Bracket for the process.) If $\nH+m_2\bmax<1$ a finite-mean stationary version exists; if
$\nH+m_2\bmin\ge1$ none exists. Hence every boundary point $\nH^{\mathrm{crit}}$ of the set of Hawkes
masses for which one exists satisfies $1-m_2\bmax\le\nH^{\mathrm{crit}}\le1-m_2\bmin$.
\item[(ii)] If $\beta_+=\beta_-=\nZ$, a finite-mean stationary version exists if and only if
$\nH+m_2\nZ<1$.
\item[(iii)] Let $\rho=\sum_kH_k+\sum_jZ_j^2$. If there is a regular homogeneous function $F\ge c_0\rho$
with $\cG F\le-\gamma F$ for some $\gamma>0$, a finite-mean stationary version exists; if there is one
with $\cG F\ge\gamma F$, none exists. (Regular is defined in Section~S2.2 of the supplement.)
\end{enumerate}
\end{proposition}

Part (iii) is the multi-dimensional form of Theorem~\ref{thm:sharp}(a),(b). It gives the boundary as
the sign of a principal eigenvalue of $\cG$ only if a regular positive eigenfunction comparable to
$\rho$ exists. We have not proved that it does for $K+J>2$: the operator is degenerate, the noise
having rank one, and irreducibility can fail; when one coefficient is zero the non-existence half
cannot apply at all. The limit $1/\xi$ of Proposition~\ref{prop:bracket} has no closed-form analogue
for $J\ge2$, since the trend is then not Markov on its own.

\begin{proposition}[Trend weights of mixed sign]\label{prop:mixed}
Let $\nH=0$, $J=2$, $b=0$, sign marks, and write $\varsigma=w_2\sqrt{\omega_1}/(w_1\sqrt{\omega_2})$ for
the ratio of the normalised weights. At $\omega_2/\omega_1=3$, $\varsigma=-1$ and
$(\beta_+,\beta_-)=(0,\thMixBeta)$ a finite-mean stationary version exists, although $\bmax>1$. So for $J\ge2$
(further components may carry zero weight) the condition $m_2\bmax<1$, which is necessary for $J=1$
(Proposition~\ref{prop:nh0}), is not necessary.
\end{proposition}

The proof (supplement, Section~S2.3) is computer-assisted: an explicit Lyapunov function that depends on the polar
angle of $(Z_1,Z_2)$ is checked by interval arithmetic. Critical values at other weight ratios are computed in
Numerical result~S4 of the supplement.%

With trend weights of mixed sign the trend changes sign at large scale even without a Hawkes term, so
the two sides mix and the larger coefficient alone does not govern. Proposition~\ref{prop:mixed} proves
this at one point; the critical values are numerical. The principal eigenfunction on the circle vanishes
on an arc, so it does not give a Lyapunov function itself, and the proof uses a different, strictly
positive function. Its practical consequence is a constraint: \emph{the fitted trend weights are required to be
non-negative}, $w_j\ge0$ (Section~\ref{sec:inference}). Without it, $\nH+m_2\bmax<1$ remains sufficient
(Proposition~\ref{prop:multi}(i)), but the boundary can no longer be read off the fitted $\bmax$.

\paragraph{Reporting rule.} For a fitted model we report $\nH=\sum_kn_k$, the second moment $m_2$ of
the standardised marks, the decay rates, and the effective coefficients $m_2\beta_\pm$ (multiplied by
$\int\kappa^2$ if the kernel is not normalised), together with two numbers: the conservative
parameter $\nH+m_2\bmax$, below one of which the fitted model has a finite-mean stationary version for
every shift (Proposition~\ref{prop:suff}); and the necessary parameter $\nH+m_2\bmin$, at or above one
of which it has none (Proposition~\ref{prop:mean}). Only when $\nH+m_2\bmin<1\le\nH+m_2\bmax$ does the
exact boundary matter. We then report the sign of $g$ from the eigenvalue solver at
$(\nH,m_2\beta_+,m_2\beta_-,\theta/\omega)$ for single-exponential kernels, or the simulated tail index
of the fitted model otherwise, and we state the sign pattern of the trend weights. A single
``branching ratio'' is not reported for the asymmetric model. Table~S2 of the supplement
gives the size of the correction, and of the error made by using $\beta_\pm$ where $m_2\beta_\pm$ belongs, at
coefficients of the order that fits return.%

\section{Inference}\label{sec:inference}

This section describes estimation of the univariate model \eqref{eq:intensity} with unpredictable signs, and a
likelihood-ratio test of the kink in which the leverage shift $b$ is free under the null. The $\chi^2_1$ limit of the
statistic is not proved for this model. In simulation the test is close to nominal size when the quadratic feedback is
clearly present, mildly liberal at a large shift, and its power is governed by the strength of that feedback and by
the size of the shift. Two departures from the model inflate its size, both found below: leverage with a memory other
than that of the Zumbach kernel, for which a floored leverage-extended test restores the size at the one point
simulated but is anti-conservative when leverage is absent, and trend-following excitation of the total intensity
combined with a shift. The
directional model of Section~\ref{sec:directional} is fitted by its own exact saturated likelihood
(Section~\ref{sec:data}), and the size-valid week-level test \eqref{eq:flip} of directional mirror symmetry that
replaces model-based tests on the data is defined and applied in Section~\ref{sec:kinkfx}.

\subsection{Estimator}

The intensity \eqref{eq:intensity} is a sum of four non-negative sources: the baseline, the Hawkes
term, and the quadratic terms on the two sides of the kink. Attaching to each event a latent label
for the source that produced it gives a complete-data likelihood that factorises over sources, and the
E-step computes the responsibilities
\begin{equation}\label{eq:resp}
r_i^{k}=\frac{\lambda^{k}(t_i)}{\lambda(t_i)},\qquad
k\in\{\mu,\ H,\ Z_+,\ Z_-\},
\end{equation}
where $\lambda^k$ is the contribution of source $k$. This latent-source decomposition is valid for any
intensity that is a sum of non-negative terms; it does not require a branching (cluster)
representation, which the quadratic channel does not have. It supports an ECME scheme
(``expectation/conditional maximisation either'', \citealp{LiuRubin1994}, an extension of the ECM
algorithm of \citealp{MengRubin1993}), here extended by the sign split, which is available as an alternative
estimator. Conditional maximisation steps would update in turn the baseline spline, given the
responsibilities $r_i^\mu$; the Hawkes mass and kernel shape, given $r_i^H$; and
$(\beta_+,\beta_-,b)$ with the weights and rates of $\kappa$. The first two groups maximise the expected
complete-data log-likelihood; the last maximises the observed-data likelihood directly, which is the
``either'' of ECME, and by the ECME argument no step decreases the likelihood. The fits reported in this paper do not
use it: they maximise the exact observed-data likelihood directly, by L-BFGS-B with the analytic gradient in the
simulations of this section and by maximum likelihood from several starting points on the FX data.

\paragraph{Marks.}\label{sec:marks} The size pattern $r(t)$ in \eqref{eq:marks} is the expected absolute
price change \emph{per event} at time of day $t$, not a volatility per unit of time. A per-unit-time
volatility contains the event rate, so dividing by it can move part of the activity feedback, which
the quadratic term is meant to capture, into the marks. $r(t)$ would be estimated in a first stage, pooled
across days, with its uncertainty propagated by a bootstrap over days; every fit reported here has unit marks, so this
step is not exercised.

\paragraph{Kernel, starting values and likelihood.} The Zumbach kernel is a sum of $J\in\{1,2,3\}$ exponentials,
with $J$ chosen by likelihood ratio and BIC, and its weights are constrained to be non-negative, $w_j\ge0$. The reason
is stability, not fit: with weights of mixed sign the larger quadratic coefficient no longer governs the boundary of
the finite-mean regime (Proposition~\ref{prop:mixed}). The likelihood has a degenerate mode in which the quadratic
coefficients vanish and the baseline and Hawkes term absorb the activity, so every fit is run from several starting
points and the nested models are chained, $M_2$ being started among others at the $M_1$ optimum. For exponential
kernels and a constant baseline the likelihood is available in closed form, because $Z-b$ changes sign at most once
between events. The supplement (Section~S7.1) gives the closed form, the choice of kernel and the
standard errors.

\subsection{The asymmetry test}\label{sec:test}

The null hypothesis $\gamma=0$ is tested by the likelihood ratio of $M_1$ against $M_2$, one degree of
freedom. The shift $b$ is estimated under both hypotheses. When $\beta_+,\beta_->0$ and $\nH>0$ the null is interior
to the parameter space, and under the usual regularity conditions for maximum likelihood in stationary point processes
\citep{Ogata1978} the reference distribution would be $\chi^2_1$. \emph{The $\chi^2_1$ limit is not proved here:} we
do not verify those conditions for this model; Lemma~S1 gives a centred score and a partial-likelihood
property only. The test is therefore a likelihood-ratio heuristic whose size is assessed by the Monte Carlo study
below. Three features of the problem call for it. The first is the
confounding of the kink and leverage regressors illustrated by \eqref{eq:corr}, which leaves
identification intact but may make the finite-sample distribution of the statistic depart from its
limit. The second is the boundary: under one-sided alternatives of the form $\beta_+=0$ the parameter
of interest sits on the edge of the parameter space and the limit is a mixture
\citep{Chernoff1954,SelfLiang1987}, and when the quadratic term is absent altogether $b$ and $\omega$
are not identified under the null \citep{Davies1987}. The third concerns nuisance parameters: when the
truth is $\nH=0$, as in half of the cells below, $\nH$ is on the boundary and $\theta$ is not
identified. A nuisance parameter on the boundary leaves the $\chi^2_1$ limit for an interior parameter
of interest intact \citep{SelfLiang1987}, but that argument does not cover an unidentified one.

\subsection{Monte Carlo design for size and power}\label{sec:mc}

\paragraph{Design.} The simulated and fitted model is \eqref{eq:intensity} with constant baseline, single-exponential
$\varphi$ and $\kappa$, independent symmetric signs and unit marks, $\theta=\mcHalf$ and $\omega=\mcOmega$. Each path
starts from an empty history, so that the likelihood is exact, and is observed until its $N$-th event, $N=\ipTen^4$ or
$\ipTen^5$. Under the null the baseline is set so that the mean intensity and the variance of $Z$ equal one. The cells cross $\nH\in\{0,\mcHalf\}$, a common null coefficient $\nZ\in\{\mcNZlo,\mcNZhi\}$ and
$b\in\{0,\mcHalf\sigma_Z,\sigma_Z\}$, with $\sigma_Z$ the standard deviation of the trend under the null; the
alternatives add $\gamma/\bar\beta\in\{-\mcQuarter,-\mcHalf,-1\}$, the last being the one-sided kink $\beta_+=0$. All
cells satisfy the sufficient stability condition of Proposition~\ref{prop:suff}. Besides $M_0$, $M_1$ and $M_2$ we fit
$M_{2z}$, the asymmetric model with $b=0$ imposed. The full design, the replication counts and the checks of the
likelihood, the simulator and the optimiser are in the supplement (Sections~S7.2 and~S7.3).

\paragraph{Size.} Table~\ref{tab:mcsize} gives the size. Pooled over the null cells the rejection rate at nominal
$5\%$ is $\mcSizeA\%$ (s.e.\ $\mcSizeAse$) at $N=\ipTen^4$ and $\mcSizeB\%$ ($\mcSizeBse$) at $N=\ipTen^5$, so the
$\chi^2_1$ reference is close to adequate from $\ipTen^4$ events for shifts of up to half a trend standard deviation.
At the largest shift, $b=\sigma_Z$, the rate is $\mcSizeOneA\%$ and $\mcSizeOneB\%$ at the two sample sizes, an excess
that does not shrink with $N$, with a simulated $5\%$ critical value of about
$\mcQOneA$--$\mcQOneB$ in place of $\mcChiFive$. The size shows no systematic dependence on the Hawkes mass, and the
unidentified $\theta$ in the cells with $\nH=0$ shows no sign of distorting it (supplement, Table~S11).

\begin{table}[t]
\centering\footnotesize\setlength{\tabcolsep}{4pt}
\begin{tabular}{rrrrrrrrrr}
\toprule
& & & \multicolumn{3}{c}{$M_1$ vs $M_2$, rejection \% (s.e.)} & & & & $M_0$ vs $M_{2z}$ \\
\cmidrule(lr){4-6}
$N$ & $b/\sigma_Z$ & reps & $1\%$ & $5\%$ & $\gBMcSizeRfCa\%$ & mean & var & $q_{\gBMcSizeRfCb}$ & $5\%$ \\
\midrule
$\gBMcSizeRhCa$ & 0 & \gBMcSizeRhCb{} & \gBMcSizeRhCc{} (\gBMcSizeRhCd) & \gBMcSizeRhCe{} (\gBMcSizeRhCf) & \gBMcSizeRhCg{} (\gBMcSizeRhCh) & \gBMcSizeRhCi{} & \gBMcSizeRhCj{} & \gBMcSizeRhCk{} & \gBMcSizeRhCl{} \\
$\gBMcSizeRiCa$ & \gBMcSizeRiCb{} & \gBMcSizeRiCc{} & \gBMcSizeRiCd{} (\gBMcSizeRiCe) & \gBMcSizeRiCf{} (\gBMcSizeRiCg) & \gBMcSizeRiCh{} (\gBMcSizeRiCi) & \gBMcSizeRiCj{} & \gBMcSizeRiCk{} & \gBMcSizeRiCl{} & \gBMcSizeRiCm{} \\
$\gBMcSizeRjCa$ & 1 & \gBMcSizeRjCb{} & \gBMcSizeRjCc{} (\gBMcSizeRjCd) & \gBMcSizeRjCe{} (\gBMcSizeRjCf) & \gBMcSizeRjCg{} (\gBMcSizeRjCh) & \gBMcSizeRjCi{} & \gBMcSizeRjCj{} & \gBMcSizeRjCk{} & \gBMcSizeRjCl{} \\
\addlinespace
$\gBMcSizeRlCa$ & 0 & \gBMcSizeRlCb{} & \gBMcSizeRlCc{} (\gBMcSizeRlCd) & \gBMcSizeRlCe{} (\gBMcSizeRlCf) & \gBMcSizeRlCg{} (\gBMcSizeRlCh) & \gBMcSizeRlCi{} & \gBMcSizeRlCj{} & \gBMcSizeRlCk{} & \gBMcSizeRlCl{} \\
$\gBMcSizeRmCa$ & \gBMcSizeRmCb{} & \gBMcSizeRmCc{} & \gBMcSizeRmCd{} (\gBMcSizeRmCe) & \gBMcSizeRmCf{} (\gBMcSizeRmCg) & \gBMcSizeRmCh{} (\gBMcSizeRmCi) & \gBMcSizeRmCj{} & \gBMcSizeRmCk{} & \gBMcSizeRmCl{} & \gBMcSizeRmCm{} \\
$\gBMcSizeRnCa$ & 1 & \gBMcSizeRnCb{} & \gBMcSizeRnCc{} (\gBMcSizeRnCd) & \gBMcSizeRnCe{} (\gBMcSizeRnCf) & \gBMcSizeRnCg{} (\gBMcSizeRnCh) & \gBMcSizeRnCi{} & \gBMcSizeRnCj{} & \gBMcSizeRnCk{} & \gBMcSizeRnCl{} \\
\bottomrule
\end{tabular}
\caption{Size of the likelihood-ratio test of $\gamma=0$ ($M_1$ against $M_2$, $\chi^2_1$ critical
values), pooled over $\nH\in\{0,\mcHalf\}$ and $\nZ\in\{\mcNZlo,\mcNZhi\}$. Mean and variance of the statistic
($\chi^2_1$: $1$ and $2$) and, in the column before last, its empirical upper $5\%$ quantile ($\chi^2_1$:
$\mcChiFive$). The last column is the
rejection rate of ``$\gamma=0$'' by the test that imposes $b=0$ on both sides, on the same data, in
which $\gamma=0$ is true.}
\label{tab:mcsize}
\end{table}

\paragraph{Why the shift belongs in the null.} When the truth is a pure shift of half a standard deviation of the
trend or more, the test that imposes $b=0$, $M_0$ against $M_{2z}$, rejects $\gamma=0$ in $\mcWrongLo$--$\mcWrongHi\%$
of samples (last column of Table~\ref{tab:mcsize}), and the fitted asymmetry $\hat\gamma/\bar\beta$ at $b=\mcHalf\sigma_Z$ is
about $-\mcWrongGam$, with the sign one would predict for a crash asymmetry. Within $M_2$ the two effects are separated: the
kink test approximately keeps its size when $b\neq0$, and the test of $b=0$, $M_{2z}$ against $M_2$, keeps its size when $\gamma\neq0$,
rejecting $\mcBtest\%$ ($\mcBtestse$) at nominal $5\%$ in the power cells with $b=0$. The price of freeing $b$ is
precision, since $\hat\gamma$ and $\hat b$ are positively correlated (supplement, Section~S7.2).

\paragraph{Power.} Table~\ref{tab:mcpower} shows that power is governed by the strength of the quadratic feedback and
by the shift. With $\nZ=\mcNZhi$, $N=\ipTen^4$ events suffice for $\gamma/\bar\beta\le-\mcHalf$ unless $b$ is near
$\sigma_Z$; with $\nZ=\mcNZlo$, $N=\ipTen^4$ events detect reliably only a one-sided kink with $b$ away from $\sigma_Z$, and
$N=\ipTen^5$ events are needed for $\gamma/\bar\beta=-\mcQuarter$. The split by Hawkes
mass, a fixed-horizon comparison and size-adjusted power are in the supplement (Sections~S7.2
and~S7.6).

\begin{table}[t]
\centering\footnotesize\setlength{\tabcolsep}{5pt}
\begin{tabular}{rrrrrrrr}
\toprule
& & \multicolumn{3}{c}{$N=\gBMcPowerRdCa$} & \multicolumn{3}{c}{$N=\gBMcPowerRdCb$} \\
\cmidrule(lr){3-5}\cmidrule(lr){6-8}
$\nZ$ & $\gamma/\bar\beta$ & $b=0$ & $\gBMcPowerRfCa\sigma_Z$ & $\sigma_Z$ & $b=0$ & $\gBMcPowerRfCb\sigma_Z$ & $\sigma_Z$ \\
\midrule
\gBMcPowerRhCa{} & $\gBMcPowerRhCb$ & \gBMcPowerRhCc{} & \gBMcPowerRhCd{} & 7 & \gBMcPowerRhCe{} & \gBMcPowerRhCf{} & \gBMcPowerRhCg{} \\
\gBMcPowerRiCa{} & $\gBMcPowerRiCb$ & \gBMcPowerRiCc{} & \gBMcPowerRiCd{} & \gBMcPowerRiCe{} & \gBMcPowerRiCf{} & \gBMcPowerRiCg{} & \gBMcPowerRiCh{} \\
\gBMcPowerRjCa{} & $-1$ & \gBMcPowerRjCb{} & \gBMcPowerRjCc{} & \gBMcPowerRjCd{} & \gBMcPowerRjCe{} & \gBMcPowerRjCf{} & \gBMcPowerRjCg{} \\
\addlinespace
\gBMcPowerRlCa{} & $\gBMcPowerRlCb$ & \gBMcPowerRlCc{} & \gBMcPowerRlCd{} & \gBMcPowerRlCe{} & \gBMcPowerRlCf{} & \gBMcPowerRlCg{} & \gBMcPowerRlCh{} \\
\gBMcPowerRmCa{} & $\gBMcPowerRmCb$ & \gBMcPowerRmCc{} & \gBMcPowerRmCd{} & \gBMcPowerRmCe{} & \gBMcPowerRmCf{} & \gBMcPowerRmCg{} & \gBMcPowerRmCh{} \\
\gBMcPowerRnCa{} & $-1$ & \gBMcPowerRnCb{} & \gBMcPowerRnCc{} & \gBMcPowerRnCd{} & \gBMcPowerRnCe{} & \gBMcPowerRnCf{} & \gBMcPowerRnCg{} \\
\bottomrule
\end{tabular}
\caption{Power (\%) of the test of $\gamma=0$ at nominal $5\%$ with $\chi^2_1$ critical values, pooled over
$\nH\in\{0,\mcHalf\}$. $\gamma/\bar\beta=-1$ is the one-sided kink $\beta_+=0$. Shift labels are nominal (units of
$\sigma_Z$ under the null) and power is not size-adjusted. Replication counts are in the supplement
(Table~S10).}
\label{tab:mcpower}
\end{table}

\paragraph{Boundaries.} In two boundary cells the reference distribution changes. When the truth is $\beta_+=0$, the
statistic of the one-sided null is consistent with the mixture $\tfrac12\chi^2_0+\tfrac12\chi^2_1$
\citep{Chernoff1954,SelfLiang1987}, and with mixture critical values it rejects $\mcBdryMix\%$ at nominal $5\%$. When
the quadratic term is absent, $b$ and $\omega$ are not identified under the null \citep{Davies1987}; the kink test
then rejects $\mcBdryZero\%$, while at $\bar\beta=\mcNZlo$ the size is already $\mcBbarLoA\%$ and $\mcBbarLoB\%$ at the
two sample sizes. The kink test is therefore applied to series with a detectable quadratic effect (supplement,
Section~S7.2).

\subsection[Misspecification: size under persistent signs, leverage memory and trend-following excitation]{Misspecification: size under persistent signs,\\ leverage memory and trend-following excitation}\label{sec:mc2}

A second set of simulations changes one feature of the design at a time (supplement,
Sections~S7.4--S7.6 and Table~S12). At the points
examined the size of the kink test holds under sign persistence that leaves the total intensity of the form
\eqref{eq:intensity}, such as Markov signs or a linear momentum term tilting the direction of each move:
Lemma~S1 explains why, since the univariate log-likelihood remains a partial likelihood of the event
times whatever the law of the signs. These mechanisms are calibrated to a pilot week of USDJPY quotes, five trading
days with about $3\times\ipTen^4$ events (supplement, Section~S6.2); persistence up to $+\sxAcfMax$, as on
some days of the main sample of Section~\ref{sec:data}, lies beyond the simulated range. The size also holds under
changes of the decay-rate ratio, at the points run, and a fixed calendar horizon; under daily restarts of the state the
test is mildly conservative. A parametric bootstrap under the fitted $M_1$ has a similar size.

Two departures move the size, both through a fitted model whose pseudo-true kink is not zero. The first is trend-following excitation of the total intensity, a term $n_m|m|$ in a fast exponentially
weighted trend $m$ of past signs, combined with a shift: with $\nZ=\mcNZhi$ and $b=\mcHalf\sigma_Z$ the kink test
rejects $\mcTfA\%$ ($\mcTfAse$) at $N=\ipTen^4$ and $\mcTfB\%$ ($\mcTfBse$) at $3\times\ipTen^4$, consistent with a bias
that grows with $N$, while with $b=0$ the size is close to nominal. The second is leverage with a memory of its own,
\begin{equation}\label{eq:levdgp}
\lambda=\mu'+H+\bar\beta Z^2-\ell Z_L,\qquad
Z_L(t)=\sum_{t_i<t}\sqrt{2\omega_L}\,e^{-\omega_L(t-t_i)}\epsilon_i,\qquad \ell=2\bar\beta c,
\end{equation}
with a floor of $\mcFloor$ on the intensity and $\mu'=1-\nH-\bar\beta$; for $\omega_L=\omega$ this is $M_1$ with shift
$b=c$ and no kink, and at $\bar\beta=\nZ=\mcNZhi$, $c=\mcHalf$ the test has its size, $\mcLevEqA\%$ and $\mcLevEqB\%$
at $N=\ipTen^4$ and $3\times\ipTen^4$. With $\omega_L=\omega/5$ it rejects $\mcLevSlowA\%$ and $\mcLevSlowB\%$, and with
$\omega_L=5\omega$ $\mcLevFastA\%$ and $\mcLevFastB\%$, at the same two sample sizes; several of these rates pool the
original runs with independent verification runs. For the longer memory the excess grows with the sample; for the
shorter memory two sample sizes do not give a rate of growth. The excess appears whenever the leverage memory differs
from that of $\kappa$, with a sign that depends on which is longer, so the kink test is a test against leverage on the
memory of $\kappa$ and against no other (supplement, Sections~S7.4 and~S7.5).

\paragraph{A leverage-extended test.} For the second departure the null is given a leverage kernel of its own. The
extended intensity needs the floor that keeps it positive (Section~\ref{sec:model}), and we fit
\begin{equation}\label{eq:levfloor}
\lambda=\max\bigl\{\mu+H+\beta_+\pp{Z-b}^2+\beta_-\pn{Z-b}^2-\ell Z_L,\ \lambda_{\mathrm{fl}}\bigr\},
\end{equation}
with $\ell$, $\omega_L$ and the floor $\lambda_{\mathrm{fl}}$ free, testing $\gamma=0$ within it against $\chi^2_1$.
Under \eqref{eq:levdgp} with $\omega_L=\omega/5$ the floored test rejects $\mcFlA\%$, $\mcFlB\%$ and $\mcFlC\%$ at
$N=\ipTen^4$, $3\times\ipTen^4$ and $\ipTen^5$, with no significant trend in $N$, in the configuration simulated
($\nZ=\mcNZhi$, $c=\mcHalf$, floor $\mcFloor$). The floor is required: the same extension without it rejects in
$\mcUnflA$--$\mcUnflC\%$ of samples. When the truth has no leverage, the location of the kink is a parameter that
exists only under the alternative \citep{Davies1987}; in the one cell simulated ($M_1$, $\nZ=\mcNZhi$,
$b=\mcHalf\sigma_Z$) the floored test rejects at least $\mcFlNoLev\%$ ($\mcFlNoLevSe$) at $N=\ipTen^4$ against $\chi^2_1$,
the rate depending on the starting values given to the optimiser. The compensator of \eqref{eq:levfloor} and the batches behind these rates are in the
supplement (Section~S7.5).

\paragraph{Scope.} We use $\chi^2_1$ for the kink test when the fitted average coefficient $\hat{\bar\beta}$ is clearly
positive and the fitted shift is moderate, under the maintained assumption that leverage acts on the memory of the
trend. For borderline statistics with a large fitted shift, or with $\hat{\bar\beta}$ near zero, a parametric bootstrap
under the fitted $M_1$ can be reported alongside, as a second reference distribution of similar size. The level of
the pretest ``clearly positive'' is not fixed, so the size of the two-step procedure is not calibrated. The test of
$b=0$ is more sensitive to misspecification than the kink test, since the shift absorbs asymmetries that the model
lacks. Each design changes one feature, most at a single $(\nH,\nZ)$, and the form of $\kappa$ and $\varphi$, an
intraday seasonal baseline, exogenous bursts and joint departures are not varied; the Monte Carlo tables of this
section and the supplement calibrate the test, and are not the size and power of tests on the FX data of
Section~\ref{sec:empirical}.

\section{Directional model: crashes and rallies}\label{sec:directional}

\subsection{Model}

This section leaves the univariate model. The stability theory, the estimator and the test of
Sections~\ref{sec:stability} and~\ref{sec:inference} do not apply to the model introduced here, and
some notation changes: the trend kernel is normalised differently from Section~\ref{sec:model}, as
stated below.

The univariate model describes activity. To describe direction we split events into two types
$d\in\{\up,\dn\}$, up and down price moves. Event $i$ has direction sign $\epsilon_i=+1$ if it is of
type $\up$ and $-1$ if it is of type $\dn$, and an unsigned size $|x_i|\ge0$, so that the signed mark is
$x_i=\epsilon_i|x_i|$ as in \eqref{eq:marks}. We keep a single trend
$Z(t)=\sum_{t_i<t}\epsilon_i|x_i|\,\kappa(t-t_i)$, which is \eqref{eq:trend}. The intensities are
\begin{equation}\label{eq:dir}
\lambda^{d}(t)=\mu^{d}(t)+\sum_{d'}\sum_{\substack{t_i<t\\ \text{type }d'}}\varphi^{dd'}(t-t_i)
+\beta^{d}_{+}\pp{Z(t)-b}^2+\beta^{d}_{-}\pn{Z(t)-b}^2 .
\end{equation}
The sign split acts on the coefficients only; there is one trend with one memory. (Separate memories
for the two sides are a possible extension that we do not pursue.) We decompose the linear kernels into
a part symmetric and a part antisymmetric under exchange of the up and down labels,
\begin{equation}\label{eq:momentum}
\varphi^{\up\up}=\varphi^{\dn\dn}=\varphi_s,\qquad \varphi^{\up\dn}=\varphi^{\dn\up}=\varphi_c,\qquad
\varphi_m:=\varphi_s-\varphi_c,\qquad n_m:=\int_0^\infty\varphi_m ,
\end{equation}
and call $\varphi_m$ the momentum kernel: $n_m>0$ means that an up move raises the rate of up moves
more than that of down moves. Asymmetric linear kernels of this up/down type are the setting of
\citet{ElEuchFukasawaRosenbaum2016}. The closest existing model is the bivariate QHawkes process of
\citet{ChudasamaIyer2025}, in which the two quadratic kernels enter the up and down intensities with
unequal weights and for which a sufficient stability condition is available. Two differences matter
here. Their trend is built from compensated increments, so that it is a martingale integral and the
mean equation closes; ours is built from the raw signed moves. And their asymmetry is a pair of unequal
weights inside one square, while ours is a kink on the sign of the trend. The two differences show in the
stability conditions. %
In their model the expected square of the trend is a linear functional of the mean intensity, and their sufficient
condition is that the linear mass plus the average of the two quadratic weights, times the squared norm of the trend
kernel, is below one, a condition of the symmetric form $\nH+\nZ<1$ with an averaged coefficient. With a kink the
average does not govern even in the univariate model with unpredictable signs: the boundary lies strictly between the
two symmetric boundaries and depends on the ratio of decay rates (Proposition~\ref{prop:bracket},
Section~\ref{sec:stability}). Their scaling limits, which lead to asymmetric super-Heston rough volatility, have no
counterpart here; the escape analysis below has none in theirs. In this section signs are
predictable from the trend, so
Assumption~\ref{ass:signs} fails and the results of Section~\ref{sec:stability}, like those of the
multivariate QHawkes framework of \citet{AubrunBenzaquenBouchaud2023}, do not apply; with
$\lambda^\up\ne\lambda^\dn$ the mean equations are quadratic and no spectral-radius condition on the
quadratic coefficients is available. Whether \eqref{eq:dir} has a stationary version depends on
whether the quadratic term saturates.

\begin{proposition}[Stationarity of the directional model]\label{prop:dirstat}
\begin{enumerate}
\item[(i)] (Saturated.) In \eqref{eq:dir} with constant baselines $\mu^d>0$, let the quadratic terms
be replaced by bounded continuous functions $0\le q^d(Z)\le\bar q$, for instance $Z^2$ by
$Z^2/(1+Z^2/Z_c^2)$, let the kernels $\varphi^{dd'}\ge0$ and $\kappa$ be finite mixtures of
exponentials, with mass matrix $N=(\int\varphi^{dd'})$, and let the mark sizes be independent and
identically distributed with finite mean. A stationary version with finite mean intensities exists if
and only if the spectral radius of $N$ is below one, and then
$\Lambda=(I-N)^{-1}(\mu+\E q(Z))\le(I-N)^{-1}(\mu+\bar q\mathbf 1)$.
\item[(ii)] (Unsaturated.) In \eqref{eq:dir} without linear kernels, with constant baselines, unit
sizes, $b=0$ and a single-exponential $\kappa$, so that an up-move raises $Z$ by a fixed amount: if
$D_+>0$ or $D_->0$, with $D_\pm$ as in \eqref{eq:mf}, the process has infinitely many events in
finite time with positive probability from every initial state, and no stationary version exists; if
$D_+<0$ and $D_-<0$, a stationary version with finite mean intensities exists.
\end{enumerate}
\end{proposition}

For the kernels \eqref{eq:momentum} the spectral radius of $N$ is the sum of the masses of
$\varphi_s$ and $\varphi_c$. Part (i) holds whatever the thresholds: with a saturation the model is
stationary above as well as below them, and the thresholds govern how long the trend stays in the
low-activity state, not whether a stationary regime exists. Part (ii) says that without saturation
the state studied in Section~\ref{sec:escape} is metastable only: the escape is not to another
stationary state but to explosion. The cases $D_+=0$ or $D_-=0$ with the other non-positive, and the
unsaturated model with linear kernels, are not covered. The proof is in Section~S3.1 of the supplement.

\subsection{Mean field and thresholds}

For the mean field we use unit sizes, $|x_i|=1$, and the unit-jump convention $\kappa(u)=e^{-qu}$, so
that $Z$ jumps by $\pm1$ and decays at rate $q$. This differs from the normalisation
$\int\kappa^2=1$ of \eqref{eq:trend}: with $q=\omega$ the trend of this section is the trend of
Section~\ref{sec:model} divided by $\sqrt{2\omega}$, and a quadratic coefficient $\beta$ in this
section corresponds to $\beta/(2\omega)$ there. We take the momentum kernel on the same memory,
$\varphi_m(u)=n_m q\,e^{-qu}$. Then $\sum_i\epsilon_i\varphi_m(t-t_i)=n_m q\,Z(t)$ exactly, the linear
excitation enters the drift of $Z$, and with $b=0$
\begin{equation}\label{eq:mf}
\dot Z=-\qeff Z+(\mu^\up-\mu^\dn)+D_+\pp{Z}^2-D_-\pn{Z}^2,\qquad \qeff:=q(1-n_m),
\end{equation}
\[
D_+:=\beta^{\up}_{+}-\beta^{\dn}_{+},\qquad D_-:=\beta^{\dn}_{-}-\beta^{\up}_{-}.
\]
Folding the linear term into an effective decay rate in this way follows the single-memory structure of
\citet{FossetBouchaudBenzaquen2020}. For $\mu^\up=\mu^\dn$ and $D_\pm>0$ the origin is stable and there
are two unstable fixed points,
\begin{equation}\label{eq:thresholds}
Z^*_+=\frac{\qeff}{D_+}\quad\text{(rally)},\qquad Z^*_-=\frac{\qeff}{D_-}\quad\text{(sell-off, for }-Z).
\end{equation}
Beyond a threshold the mean field reaches infinity in finite time, $Z\sim1/(D(t_c-t))$. On each side the
drift derives from the cubic potential $U(Z)=\qeff Z^2/2-DZ^3/3$ with barrier
$U(Z^*)-U(0)=\qeff^3/(6D^2)$; this is the structure of \citet{BouchaudCont1998} and of
\citet{FossetBouchaudBenzaquen2020}, here obtained on both sides from sign-split coefficients.
Positive momentum $n_m>0$ lowers $\qeff$, both thresholds and both potential barriers, and $n_m\ge1$
removes the stable state. This reduction to $\qeff$ is exact for the mean field and the thresholds,
for every non-directional kernel $\varphi_s+\varphi_c$, because $\lambda^\up-\lambda^\dn$ does not
involve it; it is not exact for the escape exponent (Proposition~\ref{prop:momentum}).
A drift $\mu^\up\ne\mu^\dn$ shifts both thresholds; we keep $\mu^\up=\mu^\dn$. If the momentum kernel has
a rate different from $q$ the mean field is two-dimensional and the threshold becomes a saddle; we do not
treat the escape problem in that case (a contraction criterion for it is Proposition~S1).

\subsection{Escape: the jump action}\label{sec:escape}

We now consider one unstable side in isolation, in the setting in which our numerical evidence was
obtained: no linear excitation ($n_m=0$), constant baseline, and feedback from positive trends only,
\begin{equation}\label{eq:oneside}
\lambda^\up(z)=\mu+\beta^\up\pp{z}^2,\qquad\lambda^\dn(z)=\mu+\beta^\dn\pp{z}^2,\qquad
\beta^\up>\beta^\dn\ge0 .
\end{equation}
In the notation of \eqref{eq:dir}, $\beta^\up=\beta^\up_+$ and $\beta^\dn=\beta^\dn_+$, with $b=0$.
Define
\[
D:=\beta^\up-\beta^\dn,\qquad c:=\frac{\beta^\up+\beta^\dn}{D}\ge1,\qquad Z^*:=\frac qD,\qquad
M:=\frac\mu q,\qquad \rho:=\frac{c\,q^2}{2\mu D},
\]
so that $\rho$ is the ratio of feedback-generated to baseline event rate at the threshold, and $M$
(not to be confused with the model labels $M_0,M_1,M_2$) measures how small the jumps are. Let $\tau$
be the first time $Z\ge z_{\mathrm{esc}}$ starting from $Z=0$, with $z_{\mathrm{esc}}=x_eZ^*$ a fixed multiple
of $Z^*$, $x_e\ge1$. Three candidate exponents for $\ln\E[\tau]$ are
\begin{align}
\EK&:=\frac{q^3}{6\mu D^2}=\frac{U(Z^*)-U(0)}{\mu},\label{eq:EK}\\
\Esd&:=\int_0^{Z^*}\frac{2(qz-Dz^2)}{2\mu+cDz^2}\,dz,\label{eq:Esd}\\
\Sj&:=\int_0^{Z^*}p^*(z)\,dz,\label{eq:Sj}
\end{align}
where $p^*(z)>0$ is the non-zero root in $p$ of the jump Hamiltonian
\begin{equation}\label{eq:Ham}
\mathcal H(z,p)=-qzp+\lambda^\up(z)\,(e^{p}-1)+\lambda^\dn(z)\,(e^{-p}-1).
\end{equation}
$\EK$ is the Kramers exponent \citep{Kramers1940,HanggiTalknerBorkovec1990} with constant noise
intensity $\lambda^\up+\lambda^\dn\approx2\mu$; it is the exact leading exponent for a Langevin
equation with that potential and noise, as in the model of \citet{BouchaudCont1998}.
$\Esd$ is the quasi-potential of the diffusion approximation with the state-dependent noise intensity
$\lambda^\up+\lambda^\dn=2\mu+cDz^2$, the form of exponent that \citet{FossetBouchaudBenzaquen2020}
derive for their model in a diffusion approximation. $\Sj$ is the WKB (large-deviation) action of the
jump process itself \citep{FreidlinWentzell2012,AssafMeerson2017}. That the action of the master
equation and the quasi-potential of its Fokker--Planck approximation differ at leading order unless
the optimal momentum $p^*$ is small along the path is a classical observation
\citep{HanggiGrabertTalknerThomas1984,DykmanMoriRossHunt1994,DoeringSargsyanSander2005}. Here jumps of size one
are small relative to the threshold $Z^*$ in the limit of Theorem~\ref{thm:leading}, and $p^*$ is small when the
feedback at the threshold is weak relative to the baseline, $\varepsilon=q^2/(2\mu D)\to0$ in
Proposition~\ref{prop:Sj}. We call this the weak-feedback (diffusion) regime; the comparison below applies the
observation to quadratic trend feedback.

\begin{proposition}[Closed form of $\Esd$]\label{prop:Esd}
For every $\rho>0$,
\begin{equation}\label{eq:chi}
\Esd=\EK\,\chi(\rho),\qquad
\chi(\rho)=\frac{3}{\rho}\Bigl[\ln(1+\rho)-2+\frac{2\arctan\sqrt\rho}{\sqrt\rho}\Bigr]
=6\int_0^1\frac{x(1-x)}{1+\rho x^2}\,dx .
\end{equation}
$\chi$, extended to $\rho=0$ by the integral, is strictly decreasing on $[0,\infty)$ with $\chi(0)=1$, $\chi(\rho)=1-\tfrac{3}{\thTen}\rho+\tfrac17\rho^2-\dots$ for
small $\rho$, and for $\rho\to\infty$
$\Esd=\frac{q}{cD}\bigl[\ln\rho-2+\pi/\sqrt\rho-1/\rho+O(\rho^{-2})\bigr]$.
\end{proposition}

\begin{proposition}[Structure of the jump action]\label{prop:Sj}
Let $K:=Z^*=q/D$ and $x=z/K$. Then $X_K:=Z/K$ jumps by $\pm1/K$ at rates $K r_{\up,\dn}(x)$, with
$r_{\up,\dn}(x)=q\bigl[\tfrac{c}{2\rho}+\tfrac{c\pm1}{2}\pp{x}^2\bigr]$, and decays at rate $q$; the
rates depend on the parameters through $(q,\rho,c)$ only, and $M=cK/(2\rho)$. For $z\in(0,Z^*)$,
$\mathcal H(z,\cdot)$ is strictly convex with $\mathcal H(z,0)=0$ and $\partial_p\mathcal H(z,0)<0$,
so $p^*(z)$ exists and is unique, and $\Sj=K\,s(\rho,c)$ with $s(\rho,c)=\int_0^1p^*\,dx$. With
$p_0:=2(qz-Dz^2)/(2\mu+cDz^2)$, so that $\int_0^{Z^*}p_0\,dz=\Esd$, and
$\varepsilon:=\rho/c=q^2/(2\mu D)$,
\begin{equation}\label{eq:order}
\bigl(1-\tfrac{3}{\thSixteen}\cosh(\varepsilon/2)\,\varepsilon^2\bigr)\,p_0\le p^*<p_0,\qquad
\bigl(1-\tfrac{3}{\thSixteen}\cosh(\varepsilon/2)\,\varepsilon^2\bigr)\Esd\le\Sj<\Esd\le\EK ,
\end{equation}
for all parameter values, and $(\Esd-\Sj)/\Esd=\tfrac{\thEleven}{\thTwoTen}\varepsilon^2(1+O(\rho))$ as $\rho\to0$
at fixed $c$.
\end{proposition}

The central result of this section is the following. For a closely related model,
\citet{FossetBouchaudBenzaquen2020} derive the exponent in a diffusion approximation, accurate in the weak-feedback
regime; the jump action computes it beyond that regime.%

\begin{theorem}[Leading exponent of the escape time]\label{thm:leading}
Consider the one-sided model \eqref{eq:oneside}, run as the minimal process and stopped at $\tau$. Fix $q$, $\rho$,
$c$ and an escape level $z_{\mathrm{esc}}=x_eZ^*$ with $x_e\ge1$, and let $K=Z^*=q/D\to\infty$ (equivalently
$M=cK/(2\rho)\to\infty$). At fixed $(q,\rho,c)$ this sends $\mu/q\to\infty$ and $D\to0$ jointly: many baseline events
per trend memory, and a threshold many jumps away. Then, for $Z(0)=0$,
\[
\lim_{K\to\infty}\frac1K\ln\E[\tau]=s(\rho,c),\qquad\text{that is}\qquad \ln\E[\tau]=\Sj\,(1+o(1)),
\]
and $K^{-1}\ln\tau\to s(\rho,c)$ in probability. Moreover $\tau/\E[\tau]$ converges in distribution to
a standard exponential variable and $\E[\tau^k]/\E[\tau]^k\to k!$ for every $k$; in particular the
coefficient of variation of $\tau$ tends to one. Since $\Sj<\Esd$ strictly at fixed $(\rho,c)$,
$\ln\E[\tau]-\Esd$ and $\ln\E[\tau]-\EK$ diverge linearly in $K$.
\end{theorem}

\noindent Beyond the threshold the unstopped process explodes. The same limits hold from any fixed starting point below $Z^*$, not uniformly as
that point approaches $Z^*$. The proof (Appendix~\ref{app:escape}) uses exponential test functions and optional
stopping, and relies on no theorem from large-deviation theory. Numerically the remainder $\ln\E[\tau]-\Sj$ is bounded
and converges to a constant (supplement, Numerical result~S5).%

\begin{figure}[t]
\centering
\includegraphics[width=0.95\linewidth]{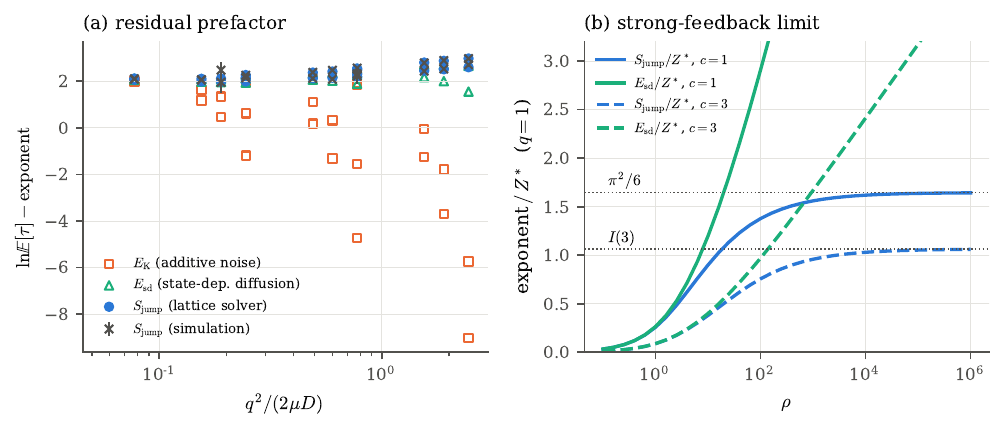}
\caption{(a) $\ln\E[\tau]$ minus each candidate exponent on the full grid, against $q^2/(2\mu D)$;
crosses are exact simulations with standard errors (where escapes were observed), other symbols use the
lattice solver. The residual to $\EK$ is not bounded; on this grid the residuals to $\Esd$ and to $\Sj$
both stay within about one unit, and they separate only as $M$ grows at fixed $\rho$
(Numerical result~S5). (b) $\Sj/Z^*$ and $\Esd/Z^*$
against $\rho$: the jump action saturates at $I(c)$ of \eqref{eq:Ic}, the diffusion exponent grows
logarithmically.}
\label{fig:escape}
\end{figure}

Table~\ref{tab:escape} and Figure~\ref{fig:escape}(a) compare the three exponents on a grid
$M\in\{5,\thGridMmid,\thGridMhi\}$, $c\in\{1,3\}$, $\EK\in\{2,8,\thGridEKc,\thGridEKd\}$ at $q=1$, on which
$\rho=c\sqrt{3\EK/(2M)}$ ranges from $\thRhoLo$ to $\thRhoHi$. \emph{Prefactor convention:} $\tau$ is the first passage
from $Z(0)=0$ with no past events to $Z\ge3Z^*$, $\E[\tau]$ is its mean in units of $1/q$, logarithms are natural, and
no constant is subtracted. With this convention $\ln\E[\tau]-\Sj$ lies in $[\thResSlo,\,\thResShi]$ over the whole
grid and is smooth, $\ln\E[\tau]-\Esd$ lies in $[\thResDlo,\,\thResDhi]$, and $\ln\E[\tau]-\EK$ ranges from
$\thResKlo$ to $+\thResKhi$. On this grid, then, the residuals to $\Esd$ and to $\Sj$ are both confined to a band about
one unit wide, while the residual to $\EK$ is not bounded; the jump action and the diffusion exponent separate only as
$M$ grows at fixed $(\rho,c)$ (Numerical result~S5). A comparison of a formula with a mean escape time
depends on the prefactor convention, so we compare exponents only; the grid extends beyond the small-$\rho$ regime for
which $\EK$ is derived. The ratio $\Sj/\Esd$ as a function of $(\rho,c)$, and the comparison of the remainder with the diffusion constant, are in
Section~S5.2 of the supplement.%

\begin{table}[t]
\centering\scriptsize\setlength{\tabcolsep}{4pt}
\begin{tabular}{rrrrrrrlrr}
\toprule
$M$ & $c$ & $E_{\mathrm K}$ & $\rho$ & $E_{\mathrm{sd}}$ & $S_{\mathrm{jump}}$ & $\ln\mathbb{E}[\tau]$ (lattice) & $\ln\mathbb{E}[\tau]$ (simulation) & $\ln\mathbb{E}[\tau]-E_{\mathrm K}$ & $\ln\mathbb{E}[\tau]-S_{\mathrm{jump}}$ \\
\midrule
5 & 1 & 8 & \gBEscReCa{} & \gBEscReCb{} & \gBEscReCc{} & \gBEscReCd{} & \gBEscReCe{} (\gBEscReCf) & $\gBEscReCg$ & $\gBEscReCh$ \\
5 & 1 & \gBEscRfCa{} & \gBEscRfCb{} & \gBEscRfCc{} & \gBEscRfCd{} & \gBEscRfCe{} & \gBEscRfCf{} (\gBEscRfCg)$^{\dagger}$ & $\gBEscRfCh$ & $\gBEscRfCi$ \\
5 & 3 & 8 & \gBEscRgCa{} & \gBEscRgCb{} & \gBEscRgCc{} & \gBEscRgCd{} & \gBEscRgCe{} (\gBEscRgCf) & $\gBEscRgCg$ & $\gBEscRgCh$ \\
5 & 3 & \gBEscRhCa{} & \gBEscRhCb{} & \gBEscRhCc{} & \gBEscRhCd{} & \gBEscRhCe{} & \gBEscRhCf{} (\gBEscRhCg) & $\gBEscRhCh$ & $\gBEscRhCi$ \\
\gBEscRiCa{} & 1 & 8 & \gBEscRiCb{} & \gBEscRiCc{} & \gBEscRiCd{} & \gBEscRiCe{} & \gBEscRiCf{} (\gBEscRiCg)$^{\dagger}$ & $\gBEscRiCh$ & $\gBEscRiCi$ \\
\gBEscRjCa{} & 1 & \gBEscRjCb{} & \gBEscRjCc{} & \gBEscRjCd{} & \gBEscRjCe{} & \gBEscRjCf{} & no escape & $\gBEscRjCg$ & $\gBEscRjCh$ \\
\gBEscRkCa{} & 3 & 8 & \gBEscRkCb{} & \gBEscRkCc{} & \gBEscRkCd{} & \gBEscRkCe{} & \gBEscRkCf{} (\gBEscRkCg) & $\gBEscRkCh$ & $\gBEscRkCi$ \\
\gBEscRlCa{} & 3 & \gBEscRlCb{} & \gBEscRlCc{} & \gBEscRlCd{} & \gBEscRlCe{} & \gBEscRlCf{} & \gBEscRlCg{} (\gBEscRlCh)$^{\dagger}$ & $\gBEscRlCi$ & $\gBEscRlCj$ \\
\gBEscRmCa{} & 1 & 8 & \gBEscRmCb{} & \gBEscRmCc{} & \gBEscRmCd{} & \gBEscRmCe{} & \gBEscRmCf{} (\gBEscRmCg)$^{\dagger}$ & $\gBEscRmCh$ & $\gBEscRmCi$ \\
\gBEscRnCa{} & 1 & \gBEscRnCb{} & \gBEscRnCc{} & \gBEscRnCd{} & \gBEscRnCe{} & \gBEscRnCf{} & no escape & $\gBEscRnCg$ & $\gBEscRnCh$ \\
\gBEscRoCa{} & 3 & 8 & \gBEscRoCb{} & \gBEscRoCc{} & \gBEscRoCd{} & \gBEscRoCe{} & \gBEscRoCf{} (\gBEscRoCg)$^{\dagger}$ & $\gBEscRoCh$ & $\gBEscRoCi$ \\
\gBEscRpCa{} & 3 & \gBEscRpCb{} & \gBEscRpCc{} & \gBEscRpCd{} & \gBEscRpCe{} & \gBEscRpCf{} & no escape & $\gBEscRpCg$ & $\gBEscRpCh$ \\
\bottomrule
\end{tabular}

\caption{Escape exponents and mean escape times, $q=1$, escape level $3Z^*$. Lattice: deterministic
solver; simulation: exact thinning, standard error in parentheses, $\dagger$ marks right-censored
estimates (censored-exponential maximum likelihood), ``no escape'' means none occurred within the
simulation budget. Exponents are recomputed from \eqref{eq:EK}--\eqref{eq:Sj}.}
\label{tab:escape}
\end{table}

\subsection{Strong feedback}

\begin{proposition}[Strong-feedback limit]\label{prop:Ic}
Let $g_c(p):=\sinh p+c(\cosh p-1)$. For all $\rho>0$ and $c\ge1$,
\begin{equation}\label{eq:layer}
\frac{\Sj}{Z^*}=s(\rho,c)=\int_0^{\bar p}\frac{\sqrt{p^2-(4c/\rho)\,g_c(p)(\cosh p-1)}}{g_c(p)}\,dp ,
\end{equation}
with $\bar p$ the positive zero of the radicand; it exists and is unique, since the radicand is
$p^2\bigl(1-(4c/\rho)\,g_c(p)(\cosh p-1)/p^2\bigr)$ and $g_c(p)(\cosh p-1)/p^2$ increases strictly
from $0$ to $\infty$. $s(\rho,c)$ is strictly increasing in $\rho$, and as
$\rho\to\infty$
\begin{equation}\label{eq:Ic}
s(\rho,c)\uparrow I(c):=\int_0^\infty\frac{p\,dp}{g_c(p)}=\frac{\pi^2}{6}-\Li_2\!\Bigl(\frac{c-1}{c+1}\Bigr),
\qquad I(1)=\frac{\pi^2}{6},\quad I(3)=\frac{\pi^2}{\thTwelve}+\frac{(\ln2)^2}{2} ,
\end{equation}
with $\Li_2$ the dilogarithm. Hence $\Sj<I(c)\,q/D$ for all parameter values, and for
$\rho\ge16c(c+1)$,
$0<I(c)-s(\rho,c)\le\sqrt{c/((c+1)\rho)}\,\bigl(5+2\ln\frac{\rho}{c(c+1)}\bigr)$.
\end{proposition}

The case $c=1$ is $\beta^\dn=0$. The two limits are iterated: Theorem~\ref{thm:leading} lets $K\to\infty$ at fixed
$\rho$, and \eqref{eq:Ic} then lets $\rho\to\infty$; the $o(K)$ term of the theorem is not shown to be uniform in
$\rho$.%

The barrier scales as $1/D$, not as $1/D^2$, and without the
logarithm of $\Esd$: at strong feedback the jump action stays below $I(c)\,q/D$ while the diffusion exponent keeps
growing (Figure~\ref{fig:escape}(b); values in the supplement, Section~S8.2).%

\subsection{Crash against rally}

For two one-sided systems $A$ and $B$ with the same $q$, $\mu$ and $c$ and different $D$,
Theorem~\ref{thm:leading} gives, as $M\to\infty$ at fixed $\rho_A$, $\rho_B$,
\begin{equation}\label{eq:ratio}
\ln\frac{\E[\tau_A]}{\E[\tau_B]}=\Sj(A)-\Sj(B)+o(M).
\end{equation}
For the two-sided model \eqref{eq:dir} without linear excitation the same argument gives the odds of
the first escape directly.

\begin{theorem}[Rally against sell-off]\label{thm:odds}
In \eqref{eq:dir} let there be no linear kernels, constant equal baselines, unit sizes, $b=0$, all
four coefficients $\beta^{d}_{\pm}\ge0$ and $D_\pm>0$. Let $\tau_+$ and $\tau_-$ be the first times at
which $Z\ge x_eZ^*_+$ and $Z\le-x_eZ^*_-$, starting from $Z(0)=0$, with $x_e\ge1$ ($\tau_\mp=\infty$ if the path explodes after
$\tau_\pm$), and let $S_+$ and $S_-$ be the jump actions of the two sides, each computed from
\eqref{eq:Ham} with the intensities of that side. As $K=q/D_+\to\infty$ with $\rho$ and $c$ of each
side fixed (which fixes $D_+/D_-$),
\[
\ln\E[\tau_+\wedge\tau_-]=\min(S_+,S_-)+o(K),\qquad
\ln\frac{\P(\tau_+<\tau_-)}{\P(\tau_-<\tau_+)}=S_--S_++o(K).
\]
\end{theorem}

The remainders are $o(K)$; numerically they are of order one. On the grid of Table~\ref{tab:escape} the difference of
jump actions reproduces the log-ratio of lattice mean escape times to within a fraction of a unit, at least as closely
as the difference of $\Esd$ and much more closely than that of $\EK$ (supplement, Section~S8.2).%

\paragraph{Linear excitation changes the exponent.} With
$n_m\ne0$, replacing $q$ by $\qeff$ in the drift term of \eqref{eq:Ham} and leaving the linear
excitation out of the intensities is exact for the mean field and the thresholds, but in our model it gives
the wrong exponent. The one-dimensional case shows this exactly.

\begin{proposition}[Momentum in one dimension]\label{prop:momentum}
Let $\varphi_c=-\varphi_s$, $\varphi_m(u)=n_mq\,e^{-qu}$ with $n_m\in(-1,1)$, $n_m\ne0$, so that $Z$ is
Markov with intensities $\lambda^{\up,\dn}=\mu\pm\tfrac12n_mqz+\beta^{\up,\dn}\pp{z}^2$, clipped at
zero, and $Z^*=\qeff/D$. Let $\mathcal H_m$ be the Hamiltonian \eqref{eq:Ham} with these intensities
and the drift term $-qzp$, and $\mathcal H_P$ the one with drift term $-\qeff zp$ and intensities
without the linear part. Then, where neither rate is clipped,
\[
\mathcal H_m(z,p)-\mathcal H_P(z,p)=n_m\,q\,z\,(\sinh p-p).
\]
If both intensities are positive on $[0,z_{\mathrm{esc}}]$, with $z_{\mathrm{esc}}=x_eZ^*$ the escape
level, Theorem~\ref{thm:leading} holds with the action of
$\mathcal H_m$, which is strictly smaller than that of $\mathcal H_P$ for $n_m>0$ and strictly larger
for $n_m<0$. For $n_m>0$ the condition is $\lambda^\dn>0$ on $[0,z_{\mathrm{esc}}]$; for $n_m<0$ it is
$\lambda^\up>0$ on $[0,z_{\mathrm{esc}}]$, which holds if
\[
\frac{\mu}{qZ^*}>\frac{n_m^2}{8(c+1)(1-n_m)} .
\]
If for $n_m<0$ the intensity $\lambda^\up$ vanishes on an interval inside $(0,Z^*)$, escape is
impossible for large $Z^*$: $\tau=\infty$ almost surely.
\end{proposition}

The two Hamiltonians share the mean field and the total rate, so they have the same diffusion
exponent and differ at third order in $p$; a numerical example, and one of the failure for $n_m<0$, are in the
supplement (Section~S8.2).%

When the linear kernels are self-exciting the case is two-dimensional, and what we have is
numerical. The non-directional intensity is then a second state variable that relaxes at the same
rate $\qeff$ as $Z$; there is no separation of time scales, and the exponent is expected to be a
two-dimensional action, which we have not proved. In the example of the supplement (Section~S8.2) the
two-dimensional action computed by shooting agrees with the slope of exact simulation, whereas the one-dimensional
formula with $\qeff$ in the drift is close to it only when feedback is weak at the threshold and the baseline is taken
as $\mu/(1-n_m)$. All theorems of this section are for
$n_m=0$ or for the one-dimensional momentum model, with a constant baseline; the use of the actions
for fitted two-sided intensities with self-excitation is a proposal.%

\subsection{Early warning as a hazard covariate}

The local growth rate of the mean field, $\varrho(t)=-\qeff+2D|Z(t)|$, is positive iff $|Z|>Z^*/2$: it
signals the inflection of the potential, not the threshold. Used as a binary alarm it is followed by escape in a small
fraction of cases, which falls with the barrier (supplement, Section~S8.2): escape over a barrier has no
sharp precursor. We therefore propose the scaled trend $Z(t)/Z^*$ and
$\varrho(t)$ as covariates in a hazard model for drawdown events, to be judged by out-of-sample likelihood, and not as
an alarm.%

\subsection{Saturation and rebound}

Two nested refinements act mainly beyond the threshold. A saturation caps intensities after an escape; it is the
refinement fitted in Section~\ref{sec:empirical}. In the unit-jump convention of this section, a cap $\Zc$ in the fit normalisation of
Section~\ref{sec:empirical} is a cap at $\zeta=\Zc/\sqrt{2\omega}$ jumps, and the threshold is $Z^*_\pm=\qeff/D_\pm$
with $D_\pm=2\omega D^{\mathrm{fit}}_\pm$ (the conversion of Section~\ref{sec:data}), so that both are counts of
jumps. With $\zeta\gg Z^*$ we expect the action to be essentially unchanged. The single-kernel fits of
Section~\ref{sec:satfit} put $\zeta$ at about one jump in the busy weeks, and Section~\ref{sec:fxtheory} sorts the
fitted models by their mean field: those with a cap below \txLtCut{} jumps are contractions
(Proposition~S1), and the barrier picture can apply to the others. %
By Proposition~\ref{prop:dirstat}(i) the saturated model has a
stationary version whenever the spectral radius of the matrix of kernel masses is below one. Allowing
$\varphi^{\up\dn}$ to have negative mass, bounded so that intensities stay above the baseline, produces V-shaped
rebounds.%

\section{FX evidence}\label{sec:empirical}

This section fits the directional model of Section~\ref{sec:directional} to threshold-sampled quotes of three
currency pairs: three findings on the form of the feedback, a test of directional mirror symmetry, what threshold
sampling identifies, and where the fitted models lie relative to the mean field of Section~\ref{sec:directional}. The
weeks were first examined in fits with a single exponential momentum kernel (supplement,
Sections~S6.1--S6.4); each comparison below was specified in writing before it was
fitted, but on the same weeks, so none is confirmatory (Section~S6.11).

\subsection{Data, sampling and baseline}\label{sec:data}

\paragraph{Quotes and events.} We use the public historical tick data of \citet{Dukascopy}: best bid and ask quotes of
one electronic venue, not trades and not a consolidated record of the market, in the liquid hours
\txLiqStart--\txLiqEnd~UTC. Quote updates arrive on a grid of about \sxGridMs~ms: a share \sxGridShare{} of
inter-arrivals between \sxGridLo{} and \sxGridHi~ms lies within $3$~ms of a multiple of \sxGridMs~ms, and the median
GBPUSD inter-arrival is \sxTickMed~s. An event is recorded when the mid quote has moved by at least $\delta$ from its
value at the previous event, the directional-change construction of \citet{GuillaumeEtAl1997}; the mark is the sign
of the move. The main threshold is $\delta=\txHalfPip$~pip, with refits at \txThreePip{} and $1$~pip where stated.
Event signs are persistent, with lag-one autocorrelation between $+\sxAcfMin$ and $+\sxAcfMax$ on each of the
\sxDays{} trading days, so the univariate model, whose theory assumes unpredictable signs, is replaced by the
directional model \eqref{eq:dir}.

\paragraph{Sample.} The main sample has USDJPY, EURUSD and GBPUSD in \txYearFirst--\txYearLast, one week per pair and
quarter, chosen on data coverage only: \sxWeeksMain{} weekly fits and \sxEvents{} events. Kernels are compared on
\txNbusy{} busy weeks, the \txNgbp{} GBPUSD weeks and $6$ of the USDJPY weeks from \sxJpyFrom{} on, with no EURUSD week.
The USDJPY weeks were chosen because the single-kernel fits preferred saturation there, so the \txNbusy{} weeks are
not an independent sample.

\paragraph{Baseline and estimator.} The baseline of direction $d$ on day $j$ is
$\mu^d_j(t)=\tfrac12 m_j\,e^{h_{\boldsymbol\eta}(t)}$, with one log-spline intraday shape per week and a free level
$m_j$ per day; each scheduled release carries one dummy per direction from $2$ minutes before to \txRelPost{} minutes
after it. Each day starts empty at \txLiqStart{} and the likelihood covers \sxLikStart--\txLiqEnd. The trend is
\eqref{eq:trend} with $\kappa(u)=\sqrt{2\omega}\,e^{-\omega u}$, and each quadratic term of \eqref{eq:dir} is applied to
$s(\pp{Y})$ or $s(\pn{Y})$, $Y=Z-b$, with the rational cap $s(y)=y^2/(1+y^2/\Zc^2)$. Its compensator along a decaying
trend is in closed form, so the likelihood is exact and is maximised from several starting points. The cap in jumps
is $\zeta:=\Zc/\sqrt{2\omega}$, and $\zeta=\infty$ is the unsaturated model. Coefficients called trend-following
($\beta^\up_+$, $\beta^\dn_-$) and contrarian ($\beta^\dn_+$, $\beta^\up_-$) are named by the direction they feed. In
the unit-jump convention of Section~\ref{sec:directional},
\[
Z^{\mathrm{theory}}=\frac{Z}{\sqrt{2\omega}},\qquad D_\pm^{\mathrm{theory}}=2\omega\,D_\pm^{\mathrm{fit}},
\]
with $D_\pm$ as in \eqref{eq:mf}, and a cap of $\zeta$ jumps is a cap at $Z^{\mathrm{theory}}=\zeta$.

\subsection{A non-exponential short-memory kernel}\label{sec:shortmem}

\paragraph{Models.} MOM1 and MOM2 have no quadratic term, and their linear kernels $\varphi_s$, $\varphi_c$ of
\eqref{eq:momentum} are mixtures of one and two exponentials. L adds to MOM2 a linear plateau kernel,
\begin{equation}\label{eq:plateau}
\varphi_s\mathrel{+}=n^{\mathrm p}_s\,\varphi_{\mathrm p},\qquad \varphi_c\mathrel{+}=n^{\mathrm p}_c\,\varphi_{\mathrm p},\qquad
\varphi_{\mathrm p}(u)=\frac{2\omega_{\mathrm p}}{\ln(1+\chi_{\mathrm p})}\,\frac{\chi_{\mathrm p}}{\chi_{\mathrm p}+e^{2\omega_{\mathrm p}u}},\qquad
t^*=\frac{\ln\chi_{\mathrm p}}{2\omega_{\mathrm p}},
\end{equation}
of unit integral, flat for $u\lesssim t^*$ and then decaying at rate $2\omega_{\mathrm p}$; as $\chi_{\mathrm p}\to\infty$
at fixed $t^*$ it tends to the boxcar $\mathbf 1\{u\le t^*\}/t^*$. T adds to MOM2 the saturated quadratic term,
T$_{\mathrm{fast}}$ restricts T to $\omega\ge1$/s, a sub-second bounded response, and LT adds the quadratic term to L.
Models are compared by $\Delta\mathrm{BIC}=2\Delta\log L-\Delta k\ln N$ ($\Delta k$ added parameters, $N$ events in
the week), counted for a model when $\Delta\mathrm{BIC}>\sxBicCut$; the shape of $\varphi_{\mathrm p}$ is profiled on a
grid of $(t^*,\chi_{\mathrm p})$.

\paragraph{Results.} Two exponentials improve on one in every week (likelihood ratios \sxMomLRmin{} to \sxMomLRmax),
and the plateau kernel improves on two exponentials in all \txNbusy{} weeks ($\Delta\mathrm{BIC}$ \sxLMomMin{} to
\sxLMomMax). At $\delta=\txHalfPip$~pip the plateau lasts $t^*=\sxTstarMed$~s at the median (\sxTstarMin{} to
\sxTstarMax~s), with same-direction weight $n^{\mathrm p}_s$ between \sxNsMin{} and \sxNsMax{} and opposite-direction
weight $n^{\mathrm p}_c=0$ in all \sxNcZero{} weeks; the profiled shape is at the boxcar end of its grid in
\sxBoxcarN{} weeks. At this threshold the short memory is thus better described by a same-direction continuation of
about a third of a second than by exponential momentum with one or two time scales; three exponentials were not
fitted. Against T$_{\mathrm{fast}}$ the plateau kernel is counted in \sxPlateauN{} weeks (GBPUSD \sxPlateauGbp{} of
\txNgbp, USDJPY \sxPlateauJpy{} of $6$) and the bounded term in \sxBoundedN, but the bounded comparator sits on the
lower bound of its cap in \sxTfastBound{} weeks: the linear plateau form is favoured in GBPUSD without being established, and
the two forms are not separated in USDJPY. In controls on $4$ weeks simulated from fitted truths and refitted as on the data, the correct
form is preferred in \sxCLrec{} of $4$ plateau and \sxCTneg{} of $4$ bounded truths, while from plateau truths a trend
term also beats two exponentials in \sxCLi{} of $4$: evidence against exponential momentum is not by itself evidence of
a nonlinear response. Conversely, from bounded-trend truths without a plateau the plateau kernel beats two exponentials
in all four weeks, so the comparison with two exponentials does not separate the two forms; the comparison with
T$_{\mathrm{fast}}$ does.%
Proposition~\ref{prop:dirstat}(i), Proposition~S1 and the multi-exponential results of
Section~\ref{sec:ext}.%

\paragraph{A model-free view.} Among events followed by another after a gap in a given range, the share in the same
direction is \sxGapGbpLo--\sxGapGbpHi{} for GBPUSD gaps of \sxEdgeA--\sxEdgeB~s, \sxGapGbpMid{} at
\sxEdgeC--\sxEdgeD~s and about \sxGapGbpOne{} at $1$~s; for USDJPY it is \sxGapJpyA{} at \sxEdgeA--\sxEdgeAB~s and
\sxGapJpyB{} at \sxEdgeC--\sxEdgeD~s. The GBPUSD profile is flat to about \sxEdgeB~s and then falls; the USDJPY profile
falls from the \sxEdgeA--\sxEdgeAB~s bin on. Below \pDeadMs~ms the feed has almost no consecutive events (\pDeadN{} of
\pDeadTot{} GBPUSD gaps). In an exploratory check the profile moves with the threshold: at gaps of
\pKneeLo--\pKneeHi~s the GBPUSD share is \pKneeThree, \pKneeHalf{} and \pKneeOne{} at $\delta=\txThreePip$,
$\txHalfPip$ and $1$~pip, and the three profiles largely agree when plotted against the speed of the preceding step,
$\delta$ divided by the gap. The time scale of a third of a second belongs to the $\txHalfPip$-pip threshold; the
plateau kernel was not refitted at the others.

\paragraph{Candidate accounts.} Ticks crossing several thresholds at once do not produce the continuation: only
\sxMultiGbp\% (GBPUSD) and \sxMultiJpy\% (USDJPY) of crossings come from one tick moving by at least $2\delta$. A
quoting rhythm of the venue would put the drop at a fixed lag, which the threshold dependence does not show; a move
in progress whose continuation depends on its speed is consistent with it. Neither account is tested here. The update grid and the
dead zone may also penalise completely monotone kernels, and the controls, which run in continuous time, do not pass
an exponential truth through this clock.

\subsection{A slow quadratic term}\label{sec:slow}

Beyond the short memory a quadratic term improves the fit: $\Delta\mathrm{BIC}$ of LT against L exceeds \sxBicCut{} in
\sxSlowN{} of \txNbusy{} weeks (minimum \sxSlowMin, median \sxSlowMed). The term is slow and mostly unsaturated, with
decay rate at most \sxSlowOmCut/s in \sxSlowOm{} weeks and $\zeta=\infty$ in \sxSlowNu, and it raises both directions:
the contrarian coefficients carry a median \sxOppMed\% of the quadratic weight. In \sxCLii{} of $4$ weeks simulated
from plateau truths, which have no quadratic term, it is not selected, so the short-memory kernel alone does not
produce it.
In exploratory checks it is not absorbed by a third exponential and not carried by the release windows, although in a
few GBPUSD weeks one window carries most of it.

The term of LT acts on the signed trend. In a comparison fixed before it was run, an activity-based variant, the same
term on a trend built from unsigned events, fits better by $2\Delta\log L>\sxBicCut$ in \sxPfiveUns{} of \txNbusy{}
weeks, among them all \sxPfiveGbpUns{} decided GBPUSD weeks, and the signed form in \sxPfiveSig, all USDJPY; the remaining three are undecided. In an
exploratory split, a median of about a quarter of the activity variant's gain over L lies in release windows that hold
about a twelfth of the events. Against L the activity variant improves the fit in every week
($\Delta\mathrm{BIC}$ at least \sxLUmin; in one USDJPY week its fit did not converge, so its gain there is a lower
bound). We therefore describe the term as a slow quadratic term in recent price activity; a
dependence on the sign of the trend is not established. In its direction-neutral limit, $D_\pm=0$, the signed term is
the activity feedback of the univariate kinked model; a test of that kink on the slow term presupposes the signed form
and has not been fitted.

In a control fixed before it was run, we simulated the fitted L with its baseline multiplied by an event-independent
log-normal Ornstein--Uhlenbeck factor common to both directions, with correlation time from \sxLbTauLo{} to \sxLbTauHi~s and amplitude
calibrated to each week's one-minute count dispersion. A null was used only if the data's count dispersion at the slow
term's time scale and at ten minutes lay inside its \sxLbBandLo--\sxLbBandHi\% band. This left \sxLbAdm{} of \sxLbCells{} cells in
\sxLbWeeks{} weeks (three GBPUSD, one USDJPY), each refitted on \sxLbDraws{} simulated weeks. In the three GBPUSD weeks only factors of \sxLbTauHi~s (and of \sxLbTauMid~s in one week) are
admitted, and the largest null gain is \sxLbGbpRmax{} of the real one, although the null term still passes
$\Delta\mathrm{BIC}>\sxBicCut$ in \sxLbGbpGt{} of \sxLbGbpDec{} decided simulated weeks. In the USDJPY week such a baseline reproduces the
gain of the activity variant over L: with a \sxLbTauMid-s factor all \sxLbJpyN{} of \sxLbJpyAll{} simulated weeks give a larger
$\Delta\mathrm{BIC}$ than the data (median \sxLbJpyMed{} times), so in that week the slow term is not distinguished
from latent variation in the event rate. Faster factors at the
calibrated amplitude are more dispersed than the data at the slow term's time scale and were not refitted; weaker
ones were not tested. The control therefore does not exclude latent slow variation in the event rate as a
contributor, and ``feedback'' names the model's term, not a mechanism established by the fit.

\subsection{Saturation in single-kernel fits, and what threshold sampling identifies}\label{sec:satfit}

The test of the next subsection uses fits with a single exponential momentum kernel. There the saturated term improves
on momentum alone by likelihood ratios of $\txLRmin$ to $\txLRmax$ in the busy weeks, and the cap lies within about one
jump: \clipRmin{} to \clipRmax{} jumps for a hard clip $\min(y^2,\Zc^2)$ (median \clipRmed, \txClipConvN{} converged
fits) and \ratZetaMin{} to \ratZetaMax{} jumps for the rational cap (converged fits with the bound relaxed to
$\zeta\ge1/\txBoxZetaDen$). In the main fits, with $\zeta\ge\tfrac14$, the rational cap over all \txNfitsAll{} weeks is
at most \txModCut{} jumps in \txNmod{} and infinite in \txNunsat{} (Section~\ref{sec:fxtheory}).%
clip response stays at its ceiling for $\ln(1/\zeta)/\omega$, \tStarMin{} to \tStarMax~s in the converged GBPUSD fits,
so a single-kernel model reaches the short-memory continuation through the saturated term.

In single-kernel fits, threshold sampling at one resolution places the cap within about one jump; three further
properties call for another design. Its shape: the clip fits better than the rational and tanh caps in \tSharpN{}
weeks, but a power control recovers it from fitted clip truths in \tPowClipWins{} of \tPowN, short of the
\txPowClipCrit{} required. Its dependence on $\delta$: in a GBPUSD refit at three thresholds \cThreeConv{} of
\txNgbp{} clip fits converge at \txThreePip~pip, fewer than the \txThreeConvCrit{} the pre-specified reading needs.
Its level under a richer kernel: with two exponentials in the momentum kernel the cap sits on the lower bound of the
parameter box in \sxBoxN{} weeks and moves to a relaxed bound $\zeta\ge1/\txBoxZetaDen$ in \sxBoxMoved{} of them, so a
cap within one jump is a property of single-kernel fits (supplement, Section~S6.10). %

\subsection{A test of directional mirror symmetry}\label{sec:kinkfx}

\paragraph{Hypothesis.} The asymmetry tested on these data is directional. The null is mirror symmetry, a law of the
week unchanged when up and down moves are exchanged; in the saturated single-kernel model it is D1s,
$\beta^\up_+=\beta^\dn_-$ and $\beta^\dn_+=\beta^\up_-$ with $b=0$, since the exchange also reverses the shift. Both
fits, D1s and D2s (which frees both pairs), leave the shift free, as in Section~\ref{sec:inference}; the exactness
stated below concerns a mirror-symmetric law, and for a week with a non-zero shift the stress test bears on the size.
the direction-neutral mapping of Section~\ref{sec:slow} corresponds to $(\beta^\up_++\beta^\dn_+)-(\beta^\dn_-+\beta^\up_-)$.
The contrast is $\beta^\up_+-\beta^\dn_-$, the difference of the trend-following coefficients; its efficient score is
the score after projecting out the nuisance scores, and its effective information the matching information.

\paragraph{Model-based tests.} Pooled over the \txNgbp{} GBPUSD weeks, the likelihood ratio of D1s against D2s is
$S=\ipSStored$ against $\chi^2_{\ipChiDf}$ ($p=\ipSStoredPm\times10^{-5}$). But the information-matrix equality fails:
the variance of the efficient score, summed within days, is \ipRdayLo{} to \ipRdayHi{} times the effective information
(\ipRday{} over the weeks where it is positive), against \ipNullRd{} in data simulated from the fitted symmetric
model, and $S/\ipChiDf$ lies in that range. The rejection is of the parametric model, not evidence of an asymmetry
(diagnostics in the supplement, Section~S6.9). %
 In a stress test with fitted D1s truths and bursts
at scheduled releases, in the cell matching the data's day-level variance ratio (\gateRatio{} against \ipRday), the
robust variants that reject on the data reject a true null in \rejSizeMin\% to \rejSizeMax\% of \gateM{} samples at
nominal $5\%$, and the model-based tests are grossly oversized. The cell matches the day-level ratio, not the
block-level structure, so under another mechanism the size of the block-clustered variants is unknown.

\paragraph{The size-valid test.} The test of record is a sign-flip randomisation test over the set $\mathcal W$ of
weeks whose two fits converge with positive effective information. For week $w$, $\hat\Delta_w$ is the estimated
contrast (a common positive multiple, in optimiser coordinates), and $\psi_{wj}$ its influence on trading day $j$, the
day sum of $l^\top A^{-1}s_{wk}$ over the \ipBlockMin-minute blocks $k$ of the day, with $s_{wk}$ the score of block $k$, $A$ the negative Hessian and $l$ the
vector picking the contrast. Then
\begin{equation}\label{eq:flip}
\begin{gathered}
z_w=\frac{\hat\Delta_w}{\Bigl(\frac{5}{4}\sum_{j=1}^{5}\psi_{wj}^2\Bigr)^{1/2}},\qquad
T=\sum_{w\in\mathcal W}z_w,\\
p=2^{-|\mathcal W|}\,\#\Bigl\{e\in\{-1,+1\}^{\mathcal W}:\ \Bigl|\sum_{w\in\mathcal W}e_wz_w\Bigr|\ge|T|\Bigr\},
\end{gathered}
\end{equation}
and the factor $\tfrac54$ does not affect $p$. If the law of each week is mirror-symmetric, baseline, release effects
and drift included, each $z_w$ is symmetric about zero whatever the misspecification within a week; with weeks
taken as independent, $p$ is then exact up to one start of the multi-start search for D2s that is not
mirror-symmetric; a drift without a kink breaks
this. In the stress-test cell the test rejects in \gateNrej{} of \gateM{} samples (\gateSize\%, upper end of
the $\gBnomLevel\%$ Clopper--Pearson interval \gateCPhi\%); that cell was added after no stored cell matched the data, and over all
seven burst cells the rate is \gateSizeMin--\gateSizeMax\%. On the data $T=\flipT$, $|\mathcal W|=\flipK$ and
$p=\flipP$; over all \txNgbp{} weeks $p=\flipPall$. The test was not chosen blind to the sign pattern of the weekly
statistics. Its power at the data's scale is low: for weekly $z_w$ with the observed root-mean-square (\pPowSd) and common
mean \pPowThA, \pPowThB{} or \pPowThC, it rejects with probability \pPowHalf, \pPowOne{} or \pPowOneHalf{} in an
exploratory Gaussian calculation, while the data's mean $z_w$ is \flipMeanZ; against the fitted asymmetries, whose
sign changes from week to week, it rejects in \powRejFive{} of \powM{} samples. A directional asymmetry on GBPUSD is
therefore neither established nor excluded. For USDJPY and EURUSD no size-valid test was run and no claim is made
(supplement, Sections~S6.4 and~S6.8).

\subsection{The fitted models and the theory}\label{sec:fxtheory}

\paragraph{The univariate fits and the criterion of Section~\ref{sec:stability}.} The reporting rule of
Section~\ref{sec:ext} applies to the univariate model. Fitted by the likelihood of Section~\ref{sec:inference} to each of
the \uvWeeks{} busy weeks, with single-exponential kernels, a baseline with the calendar of Section~\ref{sec:data} and
sign marks ($m_2=1$), $M_2$ has a Hawkes mass between \uvNHmin{} and \uvNHmax, effective coefficients of at most
\uvBeffMax{} and decay-rate ratios $\theta/\omega$ between \uvRatioMin{} and \uvRatioMax. The conservative parameter $\nH+m_2\bmax$ lies between \uvConsMin{} and \uvConsMax, so with its baseline held
constant every fitted model has a finite-mean stationary version for every shift (Proposition~\ref{prop:suff}), and the
exact boundary is not needed. The eigenvalue solver gives $g<0$ in all \uvGneg{} weeks, with a critical Hawkes mass
between \uvNHstarMin{} and \uvNHstarMax, at least \uvGapMin{} above the fitted one; the sign split moves the critical
mass by at most \uvSplitCorr{} from $1-\bar\beta$, its value for the symmetric model with the same mean coefficient
(Proposition~\ref{prop:sym}). The univariate model assumes
unpredictable signs, so these are statements about the fitted univariate model.

\paragraph{The kink test on the univariate fits.} The likelihood ratio of $M_1$ against $M_2$, with the shift free
under the null (Section~\ref{sec:inference}), lies between \uvKinkLRmin{} and \uvKinkLRmax{} in the \uvWeeks{} weeks,
with median \uvKinkLRmed{} (per-week fits in the supplement, Table~S4). Against $\chi^2_1$ it
rejects at $5\%$ in \uvKinkRej{} weeks, against \uvKinkRejExp{} expected under the null, with smallest $p$-value
\uvKinkPmin{} (USDJPY), and the sum over weeks is \uvKinkSum{} against $\chi^2_{\uvWeeks}$ ($p=\uvKinkSumP$). The fitted
kinks take both signs (\uvKinkGamPos{} positive, \uvKinkGamNeg{} negative), with $|\gamma|/\bar\beta$ at most
\uvKinkGamMax, and the fitted shifts are at most \uvKinkShiftMax{} trend standard deviations, within the range where
the $\chi^2_1$ reference is close to adequate in the simulations of Section~\ref{sec:mc}; the average coefficients of
three weeks lie below the smallest simulated value, $\nZ=\mcNZlo$, and the reference does not include the variance
inflation of Section~\ref{sec:kinkfx}. At the fitted coefficients the sign split of the univariate model is small, in line with the
shift of the critical Hawkes mass by at most \uvSplitCorr.%

Because event signs are persistent (Section~\ref{sec:data}), the fitted processes belong to the directional family of
Section~\ref{sec:directional}, in which the intensity depends on the sign of the trend; the stability statement for this
family is the mean-field one below, which takes the place of the criterion of Section~\ref{sec:stability}. %
The barrier picture of Section~\ref{sec:escape} with a saturated intensity needs a mean field with a quiet and an
active state separated by a threshold. The mean field used here has two states, the trend in jumps $u=Z^{\mathrm{theory}}$ and a signed momentum
state $A$, built like $u$ with the decay rate $\theta$ of a single-exponential momentum kernel ($\theta\ne\omega$ is
allowed); both jump by the sign of each event and are driven by the signed intensity difference. With equal
baselines, $b=0$ and the rational cap, a non-zero equilibrium with $u>0$ exists if and only if the index
\[
\mathcal I:=\frac{D^{\mathrm{fit}}_+\,\zeta}{1-n_m}
\]
is at least one, and likewise for $u<0$ with $D^{\mathrm{fit}}_-$ (Lemma~S4). Since the threshold
\eqref{eq:thresholds} of the unsaturated mean field is $Z^*_+=(1-n_m)/(2D^{\mathrm{fit}}_+)$ jumps,
$\mathcal I=\zeta/(2Z^*_+)$: a threshold survives saturation if and only if the cap lies at least twice as far out as
the unsaturated threshold (for the clip cap $\min(u^2,\zeta^2)$ the same argument gives $\zeta\ge Z^*_+$), and the actions of Section~\ref{sec:escape} are expected to apply when $\zeta\gg Z^*_+$. For every cap form,
with
\begin{equation}\label{eq:gain}
\begin{gathered}
\cK=\frac{L}{\omega\,m},\qquad L=2\omega\,c_\sigma\,\zeta\,\max\bigl(|D^{\mathrm{fit}}_+|,|D^{\mathrm{fit}}_-|\bigr),\\
m=\begin{cases}(1+|n_m|)/(1+2|n_m|),& n_m<0,\\ 1-n_m,& 0\le n_m<1,\end{cases}\\
c_\sigma=\frac{9}{8\sqrt3}\ \text{(rational)},\qquad c_\sigma=2\ \text{(clip)},\qquad
c_\sigma=2\max_{w>0}\sqrt w\,\operatorname{sech}^2 w\approx1.1131\ \text{(tanh)},
\end{gathered}
\end{equation}
and $c_\sigma\zeta$ the Lipschitz constant of the cap in jump units (a supremum of its slope), the differences of two
solutions obey a linear comparison system whose matrix is Metzler, and Hurwitz if and only if $\cK<1$. So $\cK<1$ is
sufficient for a mean-field contraction: all solutions converge to one another exponentially, and with constant inputs
there is exactly one equilibrium, globally exponentially stable, with no threshold and no barrier
(Proposition~S1). It is not necessary, and $\cK\ge1$ does not imply a threshold.

At $\delta=\txHalfPip$~pip the \txNfitsAll{} single-kernel rational-cap fits of each set, symmetric and asymmetric, fall into four
groups. In \txNmod{} the cap is at most \txModCut{} jumps, with $\cK$ between \txKapModMin{} and \txKapModMax{} and
$\mathcal I$ between \txImodMin{} and \txImodMax{} over both sets: reaching $\mathcal I=1$ would need $D_\pm$ larger by
a factor of \txDpFacMin{} to \txDpFacMax, and since $\mathcal I<\tfrac14$ the cap lies at less than half the unsaturated
threshold. These include all \txGbpFinite{} GBPUSD fits ($\cK\le\txGbpKapMax$). In \txNmid{} the cap lies between
\txModCut{} and \txLtCut{} jumps, again with $\cK<1$ ($\cK\le\txLtKapMax$). In \txNmulti{} the cap lies between
\txMultiCapLo{} and \txMultiCapHi{} jumps and the mean field has several equilibria. In \txNunsat, all EURUSD or USDJPY,
the fit is unsaturated and the mean field has the threshold $Z^*_+$ at \txUnsThrLo{} to \txUnsThrHi{} jumps. Thus
\txNcontr{} of the \txNfitsAll{} fits per set are contractions, with one globally stable equilibrium; they include all
GBPUSD fits and every fit with a cap below \txLtCut{} jumps. The remaining fits, with several equilibria or an
unsaturated threshold, are those to which the barrier picture of Section~\ref{sec:escape} can apply. %
All \txClipConvN{} converged clip fits are contractions ($\cK$ from \kapMin{} to \kapMax). At $\delta=1$~pip, where clip
caps lie at several jumps, $\cK\ge1$ in \kapOneN{} of \txNgbp{} GBPUSD clip fits (up to \kapOneMax), and \kapOneMulti{}
of them have several equilibria, with the cap at \kapOneRatioLo{} and \kapOneRatioHi{} times the unsaturated threshold:
a necessary condition for the escape regime is met, not its asymptotic form $\zeta\gg Z^*_+$. The mean field has two limits as a description of the point process. It
tracks the signed difference of the intensities only, so the even part of the feedback, which generates
activity in quadratic Hawkes models, does not enter it; and at a cap of about one jump there is no large parameter, so
the mean field is not an asymptotic approximation of the point process.

\section{Conclusion}\label{sec:discussion}

With a sign split, the Hawkes mass and the quadratic coefficient of a quadratic Hawkes process no longer add. The
boundary of the finite-mean regime becomes the sign of a principal eigenvalue (Theorem~\ref{thm:sharp}), established
for the point process and not only for its scaling limit, and the critical Hawkes mass lies strictly between the
values of the two symmetric models, at a point set by the ratio of the Hawkes and Zumbach decay rates
(Proposition~\ref{prop:bracket}). Endogeneity is then a property of the coefficients and their time scales together.
For applied work this means that a fitted asymmetric model is reported by its pieces, the Hawkes mass, the two
coefficients, the decay-rate ratio and the conservative parameter of Proposition~\ref{prop:suff}, as in the reporting
rule of Section~\ref{sec:ext}, rather than by a single branching ratio.

The directional version carries the same asymmetry over to crashes and rallies. In the one-sided model of
Theorem~\ref{thm:leading} the exponent of the mean escape time is the action of the jump process, and in the two-sided
model the odds of a rally against a sell-off follow from the difference of the two actions (Theorem~\ref{thm:odds}).
For the one-sided model, the Kramers-type exponents of its diffusion approximations, of the form used by
\citet{BouchaudCont1998} and \citet{FossetBouchaudBenzaquen2020}, are upper bounds on this action, which it approaches
when the feedback at the threshold is weak relative to the baseline (Proposition~\ref{prop:Sj}). When the feedback
dominates the baseline, the barrier scales as the inverse of the feedback coefficient rather than its inverse square
(Proposition~\ref{prop:Ic}). The jump action is thus the quantity to compute when the feedback dominates the baseline at
the threshold.

For inference, the leverage shift belongs in the null of a kink test, since a test that imposes $b=0$ mistakes a
sizeable shift for a kink (Section~\ref{sec:mc}), and a week-level sign-flip reference keeps a test of directional
mirror symmetry size-valid when the score variance of the data exceeds the model information
(Section~\ref{sec:kinkfx}). The same reference applies to other weekly statistics that are symmetric about zero under
the null when weeks are independent.

In public Dukascopy FX quotes the theory places each fitted model that it covers. Once its baseline is held
constant, the univariate model fitted to the \txNbusy{} busy GBPUSD and USDJPY weeks meets the sufficient condition of
Proposition~\ref{prop:suff} in every week, with a critical Hawkes mass at least \uvGapMin{} above the fitted one. At
$\txHalfPip$~pip the single-kernel GBPUSD fits of the directional model are mean-field contractions
(Proposition~S1); at one pip \kapOneMulti{} of the \txNgbp{} GBPUSD clip fits have several
equilibria with the cap just beyond the threshold, a necessary condition for a barrier (Section~\ref{sec:fxtheory}).
The data in turn shape the model: at the $\txHalfPip$-pip threshold the short memory of the quotes is better described
by a same-direction continuation lasting a median $\sxTstarMed$~s than by exponential momentum with one or two
time scales, and a slow quadratic term in recent price activity improves the fit in all \sxSlowN{} weeks compared
(Section~\ref{sec:empirical}).

Two empirical questions follow. In an exploratory model-free check the time scale of the continuation moves with the
sampling threshold (Section~\ref{sec:shortmem}), and refits at other thresholds and on a second source of quotes would
show whether it belongs to the venue's quoting or to the price process. A specification that nests the signed and the
activity-based slow terms, fitted on fresh weeks, would decide between them, and a signed form would carry the kink
test to the slow term (Section~\ref{sec:slow}). The sign-flip test can be carried to the other pairs once its size is
checked under the variance inflation of each, and the carry conjecture, which assigns the crash side of a pair by the
sign of its interest differential, can be tested with a drift-neutral statistic (supplement,
Section~S6.7) on the pairs held out from all analyses so far.

On the theory side, the plateau kernel that the data prefer to exponential momentum is not a finite mixture of exponentials; extending the
Lyapunov, eigenvalue and contraction arguments to such kernels, for instance through approximation by exponential
mixtures with controlled masses, would bring the preferred specification within the theory. Next in line
are the boundary $g=0$ with a one-sided coefficient, Conjecture~\ref{conj:slow} at intermediate ratios of the time
scales, the sharp criterion for several exponentials and for trend weights of mixed sign, the stationarity or explosion of the
unsaturated directional model with linear kernels, and the two-dimensional escape problem that self-exciting linear
kernels create. A variant in which the coefficient on each side is multiplied by a depletable inventory of crowded
positions, as in finite-population Hawkes models \citep{RizoiuEtAl2018}, would tie the sign of the asymmetry to
observable positioning, in line with the unwinding of carry trades \citep{BrunnermeierNagelPedersen2008}.

Taken together, the results show that asymmetric trend feedback is a question of stability as much as of intensity: it
moves the end of the finite-mean regime with the ratio of time scales, and in the one-sided directional model it
changes how the barrier to a crash scales with the feedback.

\bibliographystyle{plainnat}
\bibliography{references}

\appendix
\section{Proofs: mean identity, sufficiency and necessity}\label{app:proofs}

Appendices~\ref{app:proofs}--\ref{app:dirproofs} and Sections~S1--S4 of the
supplement contain the proofs of all statements labelled
Theorem, Proposition or Lemma; what is not proved is labelled Conjecture or Numerical result in the
text. Three standard tools are used without proof: the
description of piecewise deterministic Markov processes and their generators \citep{Davis1984},
Dynkin's formula for bounded functions, and the form of Harris' theorem given by
\citet[Theorem~1.2]{HairerMattingly2011}: if a Markov kernel $P$ satisfies $PV\le\gamma V+K$ for some
$V\ge0$, $\gamma\in(0,1)$, $K\ge0$, and $\inf_{x:V(x)\le R}P(x,\cdot)\ge\alpha\,\nu(\cdot)$ for some
$R>2K/(1-\gamma)$, $\alpha>0$ and a probability measure $\nu$, then $P$ has exactly one invariant
probability measure, to which it converges geometrically in a weighted supremum norm. Drift
conditions of Foster--Lyapunov type are classical \citep{MeynTweedie1993}; the versions needed here
are proved below.

\subsection{Setting}\label{app:setting}

Let $\varphi(u)=\sum_{k=1}^{K}n_k\theta_ke^{-\theta_ku}$ and $\kappa(u)=\sum_{j=1}^{J}w_je^{-\omega_ju}$
with $K\ge0$ (for $K=0$ there is no Hawkes term and no $H$ in the state), $n_k,\theta_k,\omega_j>0$ and
real $w_j$. Put
\[
H_k(t)=\sum_{t_i<t}n_k\theta_ke^{-\theta_k(t-t_i)},\qquad Z_j(t)=\sum_{t_i<t}w_je^{-\omega_j(t-t_i)}x_i,
\]
$H=\sum_kH_k$ and $Z=\sum_jZ_j$. The state
$X=(H_1,\dots,H_K,Z_1,\dots,Z_J)$ is a piecewise deterministic Markov process: between events
$\dot H_k=-\theta_kH_k$ and $\dot Z_j=-\omega_jZ_j$, and at rate
$\lambda(X)=\linf+H+\beta_+\pp{Z-b}^2+\beta_-\pn{Z-b}^2$ an event adds $n_k\theta_k$ to each $H_k$ and
$w_jx$ to each $Z_j$, with $x$ a mark drawn as in Assumption~\ref{ass:marks}. The intensity is
non-increasing along the flow when $b=0$. For a function $F$ of the state that is locally Lipschitz
along the flow,
\[
\cL F(X)=\mathfrak XF(X)+\lambda(X)\,\E_x\bigl[F(X+\Delta_x)-F(X)\bigr],\qquad
\mathfrak XF(X)=\frac{d}{dt}F(\phi_tX)\Big|_{t=0},
\]
with $\phi_t$ the flow and $\Delta_x$ the jump caused by a mark $x$; $\mathfrak XF$ is needed only for
almost every $t$ along each flow line. Under Assumptions~\ref{ass:signs} and~\ref{ass:exp} the state
is $(Z,H)$, the jumps are $(\pm a_Z,h)$ with $a_Z:=\sqrt{2\omega}$ and $h:=\nH\theta$, and we write
$\tilde H=H+\linf$, $u=Z/\sqrt{\tilde H}$ and $s(u)=1+\beta(u)u^2$, so that for $b=0$
$\lambda=\tilde H\,s(u)$ exactly.

\subsection{Mean identity (Proposition~\ref{prop:mean})}\label{app:mean}

Let a finite-mean stationary version be given.

\emph{Hawkes term.} $H(t)=\int_{(-\infty,t)}\varphi(t-v)\,dN_v$ with $\varphi\ge0$, so by the
definition of the compensator and Tonelli's theorem
$\E H(t)=\int_0^\infty\varphi(v)\,\E\lambda(t-v)\,dv=\nH\Lambda$.

\emph{Trend.} By Assumption~\ref{ass:marks}, $M_v=\sum_{t_i\le v}x_i$ is a purely discontinuous local
martingale whose predictable quadratic variation is $m_2\int\lambda$. For $T>0$,
$Z_T(t)=\int_{[t-T,t)}\kappa(t-v)\,dM_v$ has a deterministic integrand, so $\E Z_T(t)=0$ and
$\E Z_T(t)^2=m_2\Lambda\int_0^T\kappa^2$. Increments over disjoint windows are orthogonal, so $Z_T(t)$
is Cauchy in $L^2$ as $T\to\infty$, and $Z(t)=\lim Z_T(t)$ has $\E Z=0$ and
$\E Z^2=m_2\Lambda\int\kappa^2=m_2\Lambda$. When $\kappa$ is integrable, as for mixtures of
exponentials, $\E\sum_{t_i<t}|\kappa(t-t_i)||x_i|<\infty$ and the sum defining $Z$ converges absolutely;
for a square-integrable kernel that is not integrable, $Z$ is defined as this $L^2$ limit.

\emph{Identity and bounds.} Since $\E(Z-b)^2=m_2\Lambda+b^2$, taking expectations in
\eqref{eq:intensity} with $\mu\equiv\linf$ gives \eqref{eq:meanid}. From
$\bmin(m_2\Lambda+b^2)\le\beta_+a_++\beta_-a_-\le\bmax(m_2\Lambda+b^2)$ follow
$\Lambda(1-\nH-m_2\bmin)\ge\linf+\bmin b^2>0$ and
$\Lambda(1-\nH-m_2\bmax)\le\linf+\bmax b^2$, which is \eqref{eq:bounds}. Finally
$\beta_+a_++\beta_-a_-=\bar\beta(m_2\Lambda+b^2)+\tfrac12(\beta_+-\beta_-)(a_+-a_-)$ gives the last
claim. \qed

\subsection{Sufficiency (Propositions~\ref{prop:sym}(ii) and~\ref{prop:suff})}\label{app:lyap}

The proof uses a Lyapunov function built from the Hawkes components, from
the integral $\int_0^\infty Z(t+v)^2\,dv$ of the squared trend along the event-free flow, which is a
quadratic form in the exponential components of the trend, and from a small multiple of the sum of
their squares. Note that $\int\kappa^2=\sum_{j,l}w_jw_l/(\omega_j+\omega_l)$, which is not the sum of
the squared norms of the components. Uniqueness follows from a minorisation on compact sets and
Harris' theorem in the form of \citet{HairerMattingly2011}; it is proved for single-exponential
kernels only.

\begin{lemma}[Stationary version from a drift condition]\label{lem:drift}
In the setting of Section~\ref{app:setting}, let $V\ge0$ be continuously differentiable with compact
sublevel sets, $\lambda\le C(1+V)$, $\E_xV(X+\Delta_x)\le C(1+V(X))$, and $\cL V\le C-\eta V$ with
$\eta>0$. Then the process has finitely many events in bounded time,
$\E_XV(X_t)\le e^{-\eta t}V(X)+C/\eta$, there is an invariant law, every invariant law $\pi$ has
$\pi(V)\le C/\eta$, and the stationary process run from an invariant law is a finite-mean stationary
version.
\end{lemma}

\begin{proof}
\emph{Non-explosion and moments.} Let $T_k$ be the $k$-th event time, $\sigma_m$ the first time
$V(X_t)>m$, and $\tau=T_k\wedge\sigma_m\wedge t$. Before $\tau$ the state lies in a compact set, on
which the rate is bounded, and one jump from it has integrable $V$; so Dynkin's formula holds for
$e^{\eta v}V(X_v)$ up to $\tau$ and gives
$\E_Xe^{\eta\tau}V(X_\tau)\le V(X)+C(e^{\eta t}-1)/\eta$. Hence
$m\,\P_X(\sigma_m\le t\wedge T_k)\le V(X)+C(e^{\eta t}-1)/\eta$ for every $k$. On
$\{\sigma_m>t\wedge T_\infty\}$ the rate is bounded on $[0,t\wedge T_\infty)$, which forces
$T_\infty>t$; so $\P_X(T_\infty\le t)\le\P_X(\sigma_m\le t\wedge T_\infty)\to0$ as $m\to\infty$. Letting
$k\to\infty$ and then $m\to\infty$ with Fatou's lemma gives the moment bound.

\emph{Invariant law.} Drive two copies started at $X$ and $X'$ by the same Poisson random measure
through thinning, with the same marks. Until an event is accepted by one copy only, their difference
follows the flow and decays, and while both stay in $\{V\le m\}$ the probability of such an event
before time $t$ is at most $t\sup|\lambda(y)-\lambda(y')|$ over $|y-y'|\le|X-X'|$, $V(y)\le m$, which
tends to zero with $|X-X'|$. So the semigroup maps bounded continuous functions to continuous
functions. The Ces\`aro averages of the laws from a fixed starting point are tight, because $V$ has
compact sublevel sets and bounded mean, and every weak limit is invariant. For any invariant $\pi$
and $m<\infty$, by invariance and Jensen's inequality,
$\pi(V\wedge m)\le\int\pi(dX)\min\{m,e^{-\eta t}V(X)+C/\eta\}\to\min\{m,C/\eta\}$ as $t\to\infty$; hence
$\pi(V)\le C/\eta$ and $\E_\pi\lambda<\infty$.

\emph{Stationary version.} Run the stationary Markov process on $\R$ together with the marked point
process of its jumps. For $v<t$ the state at $t$ equals the flow applied to the state at $v$ plus the
contributions of the events in $[v,t)$. The first part tends to zero in probability as
$v\to-\infty$ by stationarity, and the sums converge absolutely because $\E_\pi\lambda<\infty$. So the
state is the vector of sums over the infinite past, it is a function of the past of the marked point
process, and the intensity of the latter with respect to its own history is $\lambda(X_{t-})$, with
marks as in Assumption~\ref{ass:marks}.
\end{proof}

\begin{proof}[Proof of Proposition~\ref{prop:suff}, existence]
Let $S=\sum_kH_k/\theta_k$, $U=\sum_jZ_j^2/(2\omega_j)$ and
\[
Q_\kappa=\sum_{j,l}\frac{Z_jZ_l}{\omega_j+\omega_l}=\int_0^\infty\Bigl(\sum_je^{-\omega_jv}Z_j\Bigr)^2dv\ \ge0 ,
\]
the integral of the squared trend along the event-free flow. Its derivative along the flow is
$-Z^2$, and a jump raises its expectation by
$m_2\sum_{j,l}w_jw_l/(\omega_j+\omega_l)=m_2\int\kappa^2=:\sigma^2$, the first-order term vanishing
because marks have mean zero. Hence, for $W=AS+BQ_\kappa+\epsilon U$ with $A,B,\epsilon>0$,
\[
\cL W=-AH-BZ^2-\epsilon\sum_jZ_j^2+\lambda\,\Bigl(A\nH+B\sigma^2+\epsilon\,m_2\sum_j\frac{w_j^2}{2\omega_j}\Bigr).
\]
Using $\lambda\le\linf+H+\bmax(Z-b)^2$ and $(Z-b)^2\le(1+\epsilon')Z^2+(1+1/\epsilon')b^2$, the
coefficients of $-H$ and of $-Z^2$ are positive for small $\epsilon,\epsilon'$ if and only if
$\bmax\nH/(1-\sigma^2\bmax)<B/A<(1-\nH)/\sigma^2$, an interval that is non-empty if and only if
$\nH+\sigma^2\bmax<1$. Since $Z^2\le J\sum_jZ_j^2$ and $W$ is bounded above and below by multiples of
$H+\sum_jZ_j^2$ up to constants, $\cL W\le C-\eta W$, $\lambda\le C(1+W)$, and
Lemma~\ref{lem:drift} applies. Proposition~\ref{prop:sym}(ii) is the case $\beta_+=\beta_-$, the
converse being Proposition~\ref{prop:mean}.
\end{proof}

\emph{Uniqueness under Assumptions~\ref{ass:signs} and~\ref{ass:exp}, $b=0$.} Let $\hat F\ge c_0(\tilde H+Z^2)$
be continuously differentiable with $\cL\hat F\le-\gamma'\hat F+C'$; for Proposition~\ref{prop:suff}
take $\hat F=A\tilde H+BZ^2$ with $(A,B)$ the Perron vector of the matrix of
Proposition~\ref{prop:symg} at $\bmax$, for which the remainder in \eqref{eq:star} vanishes. By
Lemma~\ref{lem:drift}, $P_T\hat F\le e^{-\gamma'T}\hat F+C'/\gamma'$ for the transition kernel $P_T$.

\emph{Minorisation.} Let $\nH>0$ and start at $y=(z,h_0)$. On the event of exactly two events in
$[0,1]$, at times $t_1<t_2$ with signs $(+,-)$, the state at time $1$ is
$\Phi_0(t_1,t_2)+(ze^{-\omega},h_0e^{-\theta})$ with
$\Phi_0=(a_Ze^{-\omega v_1}-a_Ze^{-\omega v_2},\,he^{-\theta v_1}+he^{-\theta v_2})$, $v_i=1-t_i$, whose
Jacobian determinant $a_Z\omega h\theta\,[e^{-\omega v_1-\theta v_2}+e^{-\omega v_2-\theta v_1}]$ is
positive; opposite signs are used because with equal signs it vanishes when $\theta=\omega$. By the
inverse function theorem $\Phi_0$ maps a neighbourhood of $(\tfrac13,\tfrac23)$ diffeomorphically onto
a set containing a ball $B(p_0,2\rho')$, so for $|y|\le\rho'$ the image contains $B=B(p_0,\rho')$. The
density of $(t_1,t_2)$ and the two signs on this event is at least $\tfrac14\linf^2e^{-\bar\lambda}$,
with $\bar\lambda$ a bound for the rate on the states reachable from $\{|y|\le\rho'\}$ with two events.
Hence $P_1(y,\cdot)\ge c\,\mathrm{Leb}(\cdot\cap B)$ for $|y|\le\rho'$. From a compact set $\mathcal C$
the flow reaches $\{|y|\le\rho'\}$ by time $T-1$ for all $T\ge T_{\mathcal C}$, with no event with
probability at least $e^{-(T-1)\sup_{\mathcal C}\lambda}$, the rate being non-increasing along the flow.
So every compact set is small for $P_T$, with one minorising measure $\mathrm{Leb}(\cdot\cap B)$ for
all of them. For $\nH=0$ the state space is the line $\{H=0\}$ and one event suffices, with
one-dimensional Lebesgue measure: $Z_1=ze^{-\omega}+a_Ze^{-\omega(1-t_1)}$ has non-zero derivative in
$t_1$.

\emph{Invariant law.} Take $T\ge T_{\mathcal C}$ for $\mathcal C=\{\hat F\le5C'/\gamma'\}$, which is
compact, and so large that $e^{-\gamma'T}\le\tfrac12$. The two hypotheses of Harris' theorem then hold
for $P_T$ with $V=\hat F$, so $P_T$ has a unique invariant probability $\pi$. For $v\ge0$, $\pi P_v$ is
again $P_T$-invariant, hence equal to $\pi$; so $\pi$ is invariant for the semigroup, and unique,
since every law invariant for the semigroup is invariant for $P_T$. By Lemma~\ref{lem:stat}(i) below,
the law of the state under any finite-mean stationary version is invariant, hence equal to $\pi$.
\qed

\subsection{Two lemmas on stationary versions}

\begin{lemma}[Stationarity identity]\label{lem:stat}
Let a finite-mean stationary version be given, with $\pi$ the law of its state.
\begin{enumerate}
\item[(i)] Conditionally on the history at time $0$, the state process on $[0,\infty)$ is the piecewise
deterministic Markov process started at $X_0$; in particular $\pi$ is invariant.
\item[(ii)] For every bounded measurable $G$ that is locally Lipschitz along the flow with
$\pi(|\mathfrak XG|)<\infty$, $\pi(\cL G)=0$.
\end{enumerate}
\end{lemma}

\begin{proof}
(i) Let $\tau_1$ be the first event after $0$. On $\{\tau_1>v\}$ the intensity at $v$ is
$\ell(v):=\lambda(\phi_vX_0)$, which is measurable with respect to the history $\mathcal F_0$. With
$S(v)=\P(\tau_1>v\mid\mathcal F_0)$, the martingale property of
$N_{v\wedge\tau_1}-\int_0^{v\wedge\tau_1}\ell$ gives $1-S(v)=\int_0^v\ell S$, hence
$S(v)=\exp(-\int_0^v\ell)$: the law of $\tau_1$ is that of the first jump of the Markov process from
$X_0$, and the mark is drawn as prescribed given the strict past. Repeating the argument at the
successive event times gives the claim; there are finitely many events in bounded time because
$\E N(0,t]=\Lambda t$.

(ii) Pathwise, $G(X_t)-G(X_0)=\int_0^t\mathfrak XG(X_v)\,dv+\sum_{0<t_i\le t}[G(X_{t_i})-G(X_{t_i-})]$.
The sum is dominated by $2\|G\|_\infty N(0,t]$, which is integrable, and its expectation is
$\E\int_0^t\lambda(X_v)\,\E_x[G(X_v+\Delta_x)-G(X_v)]\,dv$ by the definition of the intensity and of
the mark law. Taking expectations and using stationarity and Fubini's theorem, $0=t\,\pi(\cL G)$.
\end{proof}

\begin{lemma}[Reachability]\label{lem:reach}
Let Assumptions~\ref{ass:signs} and~\ref{ass:exp} hold and $\nH>0$. Every invariant probability of
$(Z,H)$ charges every set $\{\tilde H>K,\ |u-u_c|<\epsilon_0\}$ with $u_c\in\R$, $\epsilon_0>0$,
$K<\infty$. For $\nH=0$ it charges $\{Z<-K\}$ and $\{Z>K\}$.
\end{lemma}

\begin{proof}
From a state $(Z,H)$, $n$ events in a short time $t$ with $n_+$ up-moves lead, as $t\downarrow0$, to
$(Z+a_Z(n_+-n_-),H+nh)$. Choose $n$ with $\linf+nh>K$ and large enough that some $n_+-n_-$ has
$|Z+a_Z(n_+-n_-)-u_c\sqrt{\tilde H+nh}|\le a_Z$ and that $a_Z/\sqrt{\linf+nh}<\epsilon_0/2$. The event
of exactly $n$ events in $(0,t]$ with a prescribed sign sequence has probability at least
$2^{-n}(\linf t)^ne^{-\bar\lambda t}/n!>0$, with $\bar\lambda$ a bound for the rate on the states
reachable with at most $n$ events. So $P_t((Z,H),O)>0$ for the set $O$ in question and small $t$, and
$\pi(O)=\int\pi(dy)P_t(y,O)>0$, a countable family of pairs $(t,n)$ sufficing for $\pi$-almost every
starting point. The case $\nH=0$ is the same with $Z$ alone.
\end{proof}

\subsection{Necessity of $\bmax<1$ (Propositions~\ref{prop:necessary}
and~\ref{prop:nh0})}\label{app:nh0}

The ``if'' part is Proposition~\ref{prop:suff} and the ``only if'' part is
Proposition~\ref{prop:necessary}. The proof of the latter applies the
stationarity identity to the test function $\pn{Z}^2$, shifted and cut off; it needs no restriction
on $\omega$. As an illustration, $(\beta_+,\beta_-)=(\gAillBetaPlus,\gAillBetaMinus)$ with $\nH=0$ has average coefficient
$\gAillAvgCoef<1$ and no finite-mean stationary version. The mean identity alone does not show this: it only
forces $a_+\ge\linf/\gAillOneMinusBp$. The proposition is specific to a single-exponential $\kappa$: for a trend
kernel with weights of mixed sign it fails (Proposition~\ref{prop:mixed}).

Let Assumptions~\ref{ass:signs} and~\ref{ass:exp} hold, $b=0$, $\nH\ge0$ and $\beta_-\ge1$, and suppose
a finite-mean stationary version exists, with state law $\pi$. By Proposition~\ref{prop:mean},
$\rho:=\tilde H+Z^2$ has $\pi(\rho)<\infty$.

\emph{Step 1 (a sub-solution).} Let $\Psi=\pn{Z}^2$ and $K\ge a_Z^2$. On $\{\Psi>K\}$ we have $Z<-a_Z$,
both post-jump values of $Z$ are negative, and exactly, with no remainder,
\[
\cL\Psi=-2\omega Z^2+\lambda\bigl[\tfrac12(Z+a_Z)^2+\tfrac12(Z-a_Z)^2-Z^2\bigr]
=2\omega\bigl(\linf+H+(\beta_--1)Z^2\bigr)\ \ge\ 2\omega\linf .
\]
Let $G=(\Psi-K)_+$. On $\{\Psi>K\}$ a jump changes $G$ by at least as much as it changes $\Psi$ and
the flow derivatives agree; where $\Psi\le K$, $G=0$, its jump part is non-negative, and its flow
derivative vanishes for almost every time, being that of the positive part of an absolutely
continuous function. Hence $\cL G\ge2\omega\linf\mathbf 1_{\{\Psi>K\}}$ everywhere. The convex
truncation is essential: the stationarity identity for $\Psi$ itself, were it available, would give
only a bound on $\pi(\Psi)$ and no contradiction.

\emph{Step 2 (cut-off in $\rho$).} Let $\chi$ be smooth and non-increasing on $[0,\infty)$ with
$\chi=1$ on $[0,1]$ and $\chi=0$ on $[2,\infty)$, $\chi_n=\chi(\rho/n)$ and $G_n=G\chi_n$, which is
bounded since $G\le\rho$. The product rule for $\cL$ is exact:
\[
\cL(G\chi_n)=\chi_n\cL G+G\,\cL\chi_n+\lambda\,\E_\epsilon\bigl[(G(X^\epsilon)-G(X))(\chi_n(X^\epsilon)-\chi_n(X))\bigr],
\]
with $X^\pm$ the two post-jump states. Along the flow $\rho$ decreases, so $\mathfrak X\chi_n\ge0$.
One jump changes $\rho$ by $h+a_Z^2\pm2a_ZZ$. By Taylor's formula to second order in $\chi$, the
first-order term in $\pm2a_ZZ$ averaging out over the two signs,
\begin{multline*}
\bigl|\lambda\,\E_\epsilon[\chi_n(X^\epsilon)-\chi_n(X)]\bigr|\\
\le(1+\bmax)\rho\Bigl[\frac{\|\chi'\|(h+a_Z^2)}{n}
+\frac{\|\chi''\|((h+a_Z^2)^2+4a_Z^2\rho)}{n^2}\Bigr]\mathbf 1_{\{n/2\le\rho\le3n\}}
\le C_4\mathbf 1_{\{n/2\le\rho\le3n\}}
\end{multline*}
for large $n$, using $\lambda\le(1+\bmax)\rho$ and the fact that the difference vanishes unless the
segment between $\rho$ and its post-jump value meets $[n,2n]$. One jump changes $G$ by at most
$a_Z^2+2a_Z|Z|\le L(1+\sqrt\rho)$, so the cross term is at most
$(1+\bmax)\rho\,L(1+\sqrt\rho)\,\|\chi'\|(h+a_Z^2+2a_Z\sqrt\rho)\,n^{-1}\mathbf 1_{\{n/2\le\rho\le3n\}}
\le C_5\,\rho\,\mathbf 1_{\{n/2\le\rho\le3n\}}$. Together, with $C_6=C_4+C_5$,
\begin{equation}\label{eq:cutoff}
\cL G_n\ \ge\ \chi_n\,\cL G-C_6\,\rho\,\mathbf 1_{\{\rho\ge n/2\}} .
\end{equation}

\emph{Step 3 (conclusion).} $G_n$ is bounded and locally Lipschitz along the flow with bounded flow
derivative, so $\pi(\cL G_n)=0$ by Lemma~\ref{lem:stat}(ii). Therefore
$2\omega\linf\,\pi(\chi_n;\Psi>K)\le C_6\,\pi(\rho;\rho\ge n/2)\to0$, because $\pi(\rho)<\infty$, and
$\pi(Z<-\sqrt K)=0$ by monotone convergence. This contradicts Lemma~\ref{lem:reach}. \qed

The argument uses no small $\omega$ and includes $\beta_-=1$. The shift by $K$ removes the strip
$-a_Z\le Z<0$, where an up-move leaves the support of $\pn{z}^2$, from the region in which a lower
bound on $\cL$ is needed. Steps~2 and~3 use of $\Psi$ only that $0\le\Psi\le C\rho$ and that one jump
changes it by at most $L(1+\sqrt\rho)$; they are used again in this form in
Appendix~\ref{app:sharp}. For $\nH=0$ the ``if'' part of Proposition~\ref{prop:nh0} follows from
$\cL(\linf+Z^2)=2\omega(\linf-(1-\beta(Z))Z^2)$, exactly, and Appendix~\ref{app:lyap}. The tail
exponent can also be read from the point process directly: for large $|Z|$ on the side with
coefficient $\beta$, $\ln|Z|$ has drift $-\omega(1+\beta)$ and variance rate $2\omega\beta$, which
gives $\P(|Z|>x)\sim x^{-(1+1/\beta)}$ at every $\omega$; this last remark is heuristic.

\section{The principal eigenvalue: proofs}\label{app:g}

This appendix proves Propositions~\ref{prop:g} and~\ref{prop:symg}, Lemmas~\ref{lem:A}
and~\ref{lem:B}, and part~(i) of Proposition~\ref{prop:bracket}. The argument is variational and uses
ordinary differential equations only: the Arzel\`a--Ascoli theorem, weak compactness in $L^2$ of a
bounded interval, and existence, uniqueness and continuous dependence for linear equations with
continuous coefficients. No result from spectral theory is quoted.

\subsection{Generator, scaling and notation}\label{app:gen}

For $F(Z,H)=Hf(u)$, $u=Z/\sqrt H$: $F_Z=\sqrt H f'$, $F_{ZZ}=f''$, $F_H=f-uf'/2$. Applying the
generator $-\omega ZF_Z+\omega\lambda F_{ZZ}+\theta(\nH\lambda-H)F_H$ of the large-scale diffusion with
$\lambda=H(1+\beta(u)u^2)$ gives $H\cdot\cA f$ with $\cA$ as in \eqref{eq:A}. Dividing by $\omega$,
$\cA=\omega\cA^{(\vartheta)}$, where $\vartheta=\theta/\omega$ and $\cA^{(\vartheta)}$ is the same
operator with $(\theta,\omega)$ replaced by $(\vartheta,1)$; the weights and function classes below are
built from the coefficients of $\cA/\omega$. Hence $\mu$ is an eigenvalue of $\cA$ with eigenfunction
$f$ if and only if $\mu/\omega$ is one of $\cA^{(\vartheta)}$ with the same $f$, which is
the scaling statement of Proposition~\ref{prop:g}(iv) once $g$ is identified.

\emph{From here to the end of this appendix $\omega=1$}, so that $\theta=\vartheta$; to return to
general $\omega$, replace $g$ and $\mu$ by $g/\omega$ and $\mu/\omega$. Write
\[
s(u)=1+\beta(u)u^2,\quad V=\vartheta(\nH s-1),\quad q_H=\vartheta(1-\nH)>0,\quad c_H=1-\tfrac12q_H,
\quad \nu=\tfrac14\vartheta\nH ,
\]
$r=|u|$, and $\cD f:=f-\tfrac12uf'$. The functions $s$ and $V$ are continuously differentiable with
Lipschitz derivative; their second derivatives jump at $0$ when $\beta_+\ne\beta_-$. The two
half-lines are called \emph{sides}. Two exact rewritings of \eqref{eq:A} are used:
\begin{equation}\label{eq:AGamma}
\cA f=sf''-uf'+V\,\cD f ,\qquad\qquad \cA f=\frac1w\,(pf')'+Vf ,
\end{equation}
with $p$ and $w=p/s$ the weights of \eqref{eq:SL}; $p=\exp\int_0^u(-(1+V/2)v/s)\,dv$. In the variables
$(Z,H)$, $\cD f=\partial_HF$ and $f''=\partial_{ZZ}F$. Since $c_H$ depends on $(\vartheta,\nH)$ only,
$c_H\le0$ if and only if $\theta(1-\nH)\ge2\omega$; on a side with $\beta=0$ the weight
$p=w=e^{-c_Hu^2/2}$ then does not decay.

Let $\mathcal T$ be the set of absolutely continuous functions on $\R$ with compact support and
square-integrable derivative, $L^2(w)=L^2(\R,w\,du)$ with norm $\|\cdot\|$, and
\[
Q(\phi)=-\int p\,\phi'^2\,du+\int V\phi^2\,w\,du\quad(\phi\in\mathcal T),\qquad
\Sigma=\sup_{\phi\in\mathcal T\setminus\{0\}}\frac{Q(\phi)}{\|\phi\|^2}\in(-\infty,+\infty].
\]
A function is \emph{piecewise $C^2$} if it is continuous and $C^2$ on each of finitely many closed
intervals covering $\R$; $[\psi'](u_k)=\psi'(u_k^+)-\psi'(u_k^-)$ at a breakpoint, and a kink is
\emph{convex} if $[\psi']\ge0$ and \emph{concave} if $[\psi']\le0$. For such $\psi$, an inequality
$\cA\psi\ge\mu\psi$ is meant pointwise on each closed piece, with one-sided second derivatives at the
breakpoints and at $u=0$.

\begin{lemma}[Two identities]\label{lem:G}
\begin{enumerate}
\item[(i)] (Green.) For $h_1,h_2\in C^2[x_1,x_2]$,
\[
\int_{x_1}^{x_2}(h_2\cA h_1-h_1\cA h_2)\,w\,du=\bigl[p(h_1'h_2-h_1h_2')\bigr]_{x_1}^{x_2}.
\]
\item[(ii)] (Jacobi.) For $\psi$ piecewise $C^2$ and $\eta$ absolutely continuous with compact support
and $\eta'\in L^2$,
\begin{equation}\label{eq:jacobi}
Q(\psi\eta)=-\int p\,\psi^2\eta'^2\,du+\int\eta^2\,\psi\,(\cA\psi)\,w\,du
+\sum_kp(u_k)\,[\psi'](u_k)\,\psi(u_k)\,\eta(u_k)^2 ,
\end{equation}
the sum running over the breakpoints $u_k$ of $\psi$.
\end{enumerate}
\end{lemma}

\begin{proof}
(i) is the second form in \eqref{eq:AGamma} and an integration by parts. (ii) Since
$(\psi\eta)'^2=\psi^2\eta'^2+\psi'(\psi\eta^2)'$, integrate $p\psi'(\psi\eta^2)'$ by parts on each
piece:
\[
\int p\psi'(\psi\eta^2)'=-\int(p\psi')'\psi\eta^2-\sum_kp[\psi']\psi\eta^2(u_k),\qquad
(p\psi')'=w(\cA\psi-V\psi).
\]
\end{proof}

\subsection{Recessive solutions on a half-line}

For real $\mu$ let $(E_\mu)$ be the equation $\cA f=\mu f$, that is $sf''-(1+V/2)uf'+(V-\mu)f=0$. Its
coefficients are continuous and $s\ge1$, so solutions are $C^2$ on $\R$, form a two-dimensional space
and depend continuously on $\mu$ and on the initial data.

\begin{lemma}[Recessive solutions]\label{lem:A0}
Fix a side, with coefficient $\beta$.
\begin{enumerate}
\item[(a)] Let $\beta>0$. For every real $\mu$ there is a solution $\Phi(\cdot;\mu)$ of $(E_\mu)$ on
that side with
\begin{equation}\label{eq:Phi}
\Phi=r^2+b_0(\mu)+r_\Phi(r),\qquad b_0(\mu)=\frac{\mu+2(1-\beta)}{\vartheta\nH\beta},\qquad
\frac{d^kr_\Phi}{dr^k}=O(r^{-2-k}),\quad k=0,1,2,3 .
\end{equation}
The bounds are uniform for $\mu$ in compact sets, $\mu\mapsto(\Phi,\Phi')(r;\mu)$ is continuous
locally uniformly in $r$, and for each $M$ there is $U(M)$ with $\Phi(r;\mu)\ge\tfrac12r^2$ for
$r\ge U(M)$, $|\mu|\le M$. Every solution not proportional to $\Phi$ is bounded below in modulus by a
positive multiple of $r^{-3}/p(r)$ for large $r$; it is therefore not $O(r^N)$ for any $N$ and not in
$L^2(w)$ near infinity.
\item[(b)] Let $\beta=0$, so that $(E_\mu)$ reads $f''-c_H\,rf'-(q_H+\mu)f=0$ in the variable $r$, and
let $\mu>\max(-q_H,-2)$. With
$h_{\sigma,k_0}(r)=\int_0^\infty t^{\sigma-1}e^{-t^2/2-\sqrt{k_0}\,rt}\,dt$ for $\sigma,k_0>0$, put
\[
\Phi=\begin{cases}
h_{\sigma,c_H},\quad \sigma=\dfrac{q_H+\mu}{c_H}=\dfrac{2+\mu}{c_H}-2, & c_H>0,\\[8pt]
e^{-\sqrt{2+\mu}\,r}, & c_H=0,\\[4pt]
e^{-|c_H|r^2/2}\,h_{\sigma',|c_H|},\quad \sigma'=1+\dfrac{q_H+\mu}{|c_H|}=3+\dfrac{2+\mu}{|c_H|}, & c_H<0 .
\end{cases}
\]
Then $\Phi>0$ solves $(E_\mu)$ on the side, is strictly decreasing in $r$ and continuous in $\mu$
with its derivatives, and for every $k\ge0$, as $r\to\infty$,
\begin{equation}\label{eq:hasym}
\frac{d^k}{dr^k}h_{\sigma,k_0}(r)=(-1)^k\,\Gamma(\sigma+k)\,k_0^{-\sigma/2}\,r^{-\sigma-k}\bigl(1+O(r^{-2})\bigr).
\end{equation}
Every solution not proportional to $\Phi$ is, for large $r$, bounded below in modulus by a positive
multiple of $r^{\sigma-1}e^{c_Hr^2/2}$ if $c_H>0$, of $e^{\sqrt{2+\mu}\,r}$ if $c_H=0$, and of
$r^{\sigma'-1}$ if $c_H<0$, where $\sigma'-1>2$. In each case it is neither in $L^2(w)$ near infinity nor
$O(1+r^2)$.
\item[(c)] In both cases $\Phi\in L^2(w)$ near infinity, $p\,\Phi^2\to0$, $p\,\Phi\,\Phi'\to0$, and
$\int^\infty dr/(p\Phi^2)=\infty$.
\end{enumerate}
\end{lemma}

\begin{proof}
(a) Take the side $u>0$ and put $f=u^2y$. A direct computation, using $V=-q_H+2\nu_\beta u^2$ with
$\nu_\beta=\tfrac12\vartheta\nH\beta$ and $2c_H+q_H=2$, turns $(E_\mu)$ into
\begin{equation}\label{eq:yeq}
y''=P\,y'+Q_0\,y,\qquad P=-\frac4u+\frac{c_Hu+\nu_\beta u^3}{s},\qquad
Q_0=\frac{\mu+2-2\beta}{s}-\frac{2}{u^2s}.
\end{equation}
Since $P=-4/u+(1+V/2)u/s$, $\exp\int_U^uP=E(u):=(U/u)^4p(U)/p(u)$. For $u>\beta^{-1/2}$ the function
$1/s$ is a convergent power series in $u^{-2}$, so $P=2\nu u+\sum_{i\ge1}P_iu^{-(2i-1)}$ and
$Q_0=\sum_{i\ge1}Q_iu^{-2i}$, both convergent and termwise differentiable, with
$Q_1=(\mu+2-2\beta)/\beta$. There are $U_1$ and $C_Q$, locally uniform in $\mu$, with $P(u)\ge\nu u$ and
$|Q_0(u)|\le C_Qu^{-2}$ for $u\ge U_1$.

\emph{Formal series.} Insert $y=\sum_jc_ju^{-2j}$ with $c_0=1$. The coefficient of $u^{-2j}$ in
$y''-Py'-Q_0y$ is $4\nu j\,c_j$ plus a linear combination of $c_0,\dots,c_{j-1}$ whose coefficients are
polynomials in $\mu$. Because $\nu>0$ this determines every $c_j$, and $c_1=Q_1/(4\nu)=b_0(\mu)$. For the
partial sum $y_N=\sum_{j\le N}c_ju^{-2j}$ the residual $\varrho_N:=y_N''-Py_N'-Q_0y_N$ is a convergent
series in $u^{-2}$ starting at order $u^{-2N-2}$, so $|\varrho_N|\le C_ru^{-2N-2}$ and
$|\varrho_N'|\le C_ru^{-2N-3}$ for $u\ge U_1$.

\emph{Exact solution.} Seek $y=y_N+e$, that is $e''-Pe'-Q_0e=-\varrho_N$. On the space $X$ of continuous
functions on $[U,\infty)$ with $\|e\|_X:=\sup u^{2N+2}|e(u)|<\infty$ define
\[
(Te)(u)=\int_u^\infty\!\!\int_v^\infty\frac{E(v)}{E(t)}\,\bigl(Q_0e-\varrho_N\bigr)(t)\,dt\,dv .
\]
For $t\ge v\ge U\ge U_1$, $E(v)/E(t)=\exp(-\int_v^tP)\le e^{-\nu v(t-v)}$, so
$\int_v^\infty(E(v)/E(t))\,|\phi(t)|\,dt\le\sup_{t\ge v}|\phi|/(\nu v)$. With
$|Q_0e-\varrho_N|(t)\le(C_Q\|e\|_Xt^{-2}+C_r)\,t^{-2N-2}$ this gives
\[
\|Te\|_X\le\frac{C_Q}{\nu(2N+4)U^2}\,\|e\|_X+\frac{C_r}{\nu(2N+2)} .
\]
$T$ is affine, so it is a contraction on $X$ once $U^2>C_Q/\nu$. Its fixed point satisfies
$e'(u)=-\int_u^\infty(E(u)/E(t))(Q_0e-\varrho_N)\,dt=O(u^{-2N-3})$, then
$e''=Pe'+Q_0e-\varrho_N=O(u^{-2N-2})$ and
$e'''=P'e'+Pe''+Q_0'e+Q_0e'-\varrho_N'=O(u^{-2N-1})$. So $y=y_N+e$ solves \eqref{eq:yeq}. The constants are
locally uniform in $\mu$, the $c_j$ are polynomials in $\mu$, and the fixed point of a uniform
contraction depends continuously on the parameter; this gives the continuity in $\mu$ and the bound
$y\ge\tfrac12$ for $u\ge U(M)$.

\emph{The other solutions.} Let $y_1\ge\tfrac12$ on $[U,\infty)$ be the solution just built and $y_2$
any solution of \eqref{eq:yeq}. The Wronskian $W=y_1y_2'-y_1'y_2$ satisfies $W'=PW$, so
$W=W(U)E(u)$ and $y_2=y_1\bigl(\alpha+W(U)\int_U^uE/y_1^2\bigr)$. Since $E(u)=Cu^{-4}/p(u)$ and
$(1/p)'=(2\nu u+O(1/u))/p$, $\int_U^uE\sim Cu^{-5}/(2\nu p(u))$. Hence if $W(U)\ne0$ then
$|u^2y_2|\ge c\,u^{-3}/p(u)$ for large $u$, which grows like $e^{\nu u^2}$ times a power. In
particular the solution $u^2y$ does not depend on $N$. Taking $N=3$,
$r_\Phi=c_2u^{-2}+c_3u^{-4}+u^2e$ with $(u^2e)^{(k)}=O(u^{-5})$ for $k\le3$, which is \eqref{eq:Phi}.

(b) For $k_0,\sigma>0$ put $h=h_{\sigma,k_0}$ and
$J_k(r)=\int_0^\infty t^{\sigma+k-1}e^{-t^2/2-\sqrt{k_0}rt}\,dt$. Differentiating under the integral,
$h^{(k)}=(-\sqrt{k_0})^kJ_k$, and integrating
$\tfrac{d}{dt}\bigl(t^{\sigma}e^{-t^2/2-\sqrt{k_0}rt}\bigr)$ over $(0,\infty)$ gives
$h''-k_0\,r\,h'-k_0\sigma\,h=0$. With $k_0=c_H>0$ and $k_0\sigma=q_H+\mu$ this is $(E_\mu)$. For
$c_H<0$ put $f=e^{-|c_H|r^2/2}h$: then
\[
f''+|c_H|rf'-(q_H+\mu)f=e^{-|c_H|r^2/2}\bigl[h''-|c_H|rh'-(|c_H|+q_H+\mu)h\bigr],
\]
which vanishes for $h=h_{\sigma',|c_H|}$ with $|c_H|\sigma'=|c_H|+q_H+\mu$. For $c_H=0$ the equation
is $f''=(2+\mu)f$. The two expressions for $\sigma$ and for $\sigma'$ agree because $q_H=2-2c_H$. The
asymptotics \eqref{eq:hasym} follow from $1-\tfrac12t^2\le e^{-t^2/2}\le1$, which gives
\[
\Gamma(\sigma+k)(\sqrt{k_0}r)^{-\sigma-k}-\tfrac12\Gamma(\sigma+k+2)(\sqrt{k_0}r)^{-\sigma-k-2}
\le J_k(r)\le\Gamma(\sigma+k)(\sqrt{k_0}r)^{-\sigma-k},
\]
and from $h^{(k)}=(-\sqrt{k_0})^kJ_k$: the factor $k_0^{k/2}$ cancels against $k_0^{-(\sigma+k)/2}$ and
leaves $k_0^{-\sigma/2}$ for every $k$.
Monotonicity: $h'<0$, and $e^{-|c_H|r^2/2}$ is non-increasing. A second solution is
\[
\Phi_2=\Phi\int_0^r\frac{dv}{p\,\Phi^2},
\]
and every solution is a combination of $\Phi$ and $\Phi_2$. For $c_H>0$,
$1/(p\Phi^2)\sim Ce^{c_Hr^2/2}r^{2\sigma}$ and $\Phi_2\sim C'r^{\sigma-1}e^{c_Hr^2/2}$. For
$c_H<0$, $p\Phi^2\sim Ce^{-|c_H|r^2/2}r^{-2\sigma'}$, so that the integral behaves like
$C'r^{2\sigma'-1}e^{|c_H|r^2/2}$ and $\Phi_2\sim C''r^{\sigma'-1}$, which is $O(r^2)$ if and only if $\sigma'\le3$, that is $\mu\le-2$;
moreover $\Phi_2^2w\sim r^{2\sigma'-2}e^{|c_H|r^2/2}$ is not integrable. For $c_H=0$,
$\Phi_2\sim Ce^{\sqrt{2+\mu}\,r}$.

(c) is read off: on a side with $\beta>0$, $p$ decays like a Gaussian and $\Phi,\Phi'$ are polynomially
bounded; on a side with $\beta=0$, $p\Phi^2$ behaves like $r^{-2\sigma}e^{-c_Hr^2/2}$, $e^{-2\sqrt{2+\mu}r}$
or $r^{-2\sigma'}e^{-|c_H|r^2/2}$ in the three cases, and $p\Phi\Phi'$ like the same with one more power
of $r$.
\end{proof}

\subsection{Comparison and the principal eigenvalue}

Let $g_{\mathrm{sym}}(\beta)$ denote the larger eigenvalue of
$M_\beta=\begin{pmatrix}-q_H&2\\ \vartheta\nH\beta&2(\beta-1)\end{pmatrix}$, the matrix of
Proposition~\ref{prop:symg} at $\omega=1$.

\begin{lemma}[Comparison]\label{lem:B}
\begin{enumerate}
\item[(a)] (Super-solutions.) If $\psi>0$ on $\R$ is piecewise $C^2$ with only concave kinks and
$\cA\psi\le\mu\psi$, then $\Sigma\le\mu$. No growth condition on $\psi$ is needed.
\item[(b)] (Sub-solutions in $L^2(w)$.) If $\psi\ge0$, $\psi\not\equiv0$, is piecewise $C^2$ with only
convex kinks, $\psi\in L^2(w)$ and $\cA\psi\ge\mu\psi$, then
$\Sigma\ge\mu+\|\psi\|^{-2}\int\psi(\cA\psi-\mu\psi)\,w\,du$. In particular $\Sigma\ge\mu$, and
$\Sigma>\mu$ if $\cA\psi>\mu\psi$ on a set of positive measure on which $\psi>0$.
\item[(c)] (Sub-solutions of quadratic growth.) Let $\bmax>0$. If $\psi\ge0$, $\psi\not\equiv0$, is
piecewise $C^2$ with only convex kinks, $\psi=O(1+u^2)$ and $\cA\psi\ge\mu\psi$, then $\Sigma\ge\mu$.
\end{enumerate}
\end{lemma}

Part (c) uses the bound $\Sigma>-2$ of Step~1 of the next proof, which itself uses parts (a) and (b)
only; the order of proof is (a), (b), Step~1, (c).

\begin{proof}[Proof of (a) and (b)]
(a) For $\phi\in\mathcal T$ put $\eta=\phi/\psi$, which is absolutely continuous with compact support
and $\eta'\in L^2$. By \eqref{eq:jacobi} with $[\psi']\le0$,
$Q(\phi)\le\int\eta^2\psi\,\cA\psi\,w\le\mu\|\phi\|^2$.

(b) Let $\chi_n(u)=1$ for $|u|\le n$, $\chi_n=2-\ln|u|/\ln n$ for $n\le|u|\le n^2$ and $\chi_n=0$
beyond. Then $\chi_n\psi\in\mathcal T$ and by \eqref{eq:jacobi} with $[\psi']\ge0$,
\[
Q(\chi_n\psi)\ \ge\ \mu\|\chi_n\psi\|^2+\int\chi_n^2\,\psi\,(\cA\psi-\mu\psi)\,w-\int p\,\chi_n'^2\psi^2 .
\]
Since $p=sw$ and $|\chi_n'|\le1/(|u|\ln n)$ on $n<|u|<n^2$,
\[
\int p\chi_n'^2\psi^2\le(\ln n)^{-2}\sup_{|u|\ge n}\frac{s}{u^2}\int\psi^2w\le\frac{1+\bmax}{(\ln n)^{2}}\|\psi\|^2\to0,
\]
while $\|\chi_n\psi\|\to\|\psi\|>0$ and the middle integral increases to
$\int\psi(\cA\psi-\mu\psi)w\in[0,\infty]$.
\end{proof}

\begin{proof}[Proof of Proposition~\ref{prop:g}]
\emph{Step 1 (bounds).} The matrix $M_{\bmax}$ has positive off-diagonal entries, so its top
eigenvalue is real and simple with an eigenvector $(A,B)$, $A,B>0$ (Perron--Frobenius). For
$\psi=A+Bu^2$, \eqref{eq:AGamma} gives
\[
\cA\psi=-q_HA+2B+\bigl[\vartheta\nH\beta(u)A+2B(\beta(u)-1)\bigr]u^2 ,
\]
which is non-decreasing in $\beta(u)$; hence $\cA\psi\le g_{\mathrm{sym}}(\bmax)\psi$ and
$\Sigma\le g_{\mathrm{sym}}(\bmax)<\infty$ by Lemma~\ref{lem:B}(a). For the lower bounds, let $\psi=u^2$
on the side with $\beta=\bmax$ and $\psi=0$ on the other side. This $\psi$ is $C^1$, piecewise $C^2$
and in $L^2(w)$, and $\cA\psi=2s-2u^2=2+2(\bmax-1)\psi$ on its side, so by Lemma~\ref{lem:B}(b)
$\Sigma\ge-2(1-\bmax)+2\|\psi\|^{-2}\int\psi w>-2(1-\bmax)$. If $c_H>0$ then $1\in L^2(w)$ and
$\cA1=V=-q_H+\vartheta\nH\beta(u)u^2$, so $\Sigma>-q_H$ by Lemma~\ref{lem:B}(b); if $c_H\le0$ then
$-q_H\le-2<\Sigma$. So
\begin{equation}\label{eq:gbounds}
\max\{-q_H,\,-2(1-\bmax)\}<\Sigma\le g_{\mathrm{sym}}(\bmax),\qquad\text{in particular }\Sigma>-2 .
\end{equation}
For $\bmin>0$ the Perron vector of $M_{\bmin}$ gives $\psi=A+Bu^2\in L^2(w)$ with
$\cA\psi\ge g_{\mathrm{sym}}(\bmin)\psi$, so $\Sigma\ge g_{\mathrm{sym}}(\bmin)$, with strict
inequality when $\beta_+\ne\beta_-$ by the strictness clause of Lemma~\ref{lem:B}(b). For $\bmin=0$ the
matrix $M_0$ is triangular and $g_{\mathrm{sym}}(0)=\max(-q_H,-2)<\Sigma$.

\emph{Step 2 (Dirichlet problems).} For $R>0$ let $\mathcal T_R$ be the set of $\phi\in\mathcal T$
vanishing outside $(-R,R)$ and $\Sigma_R=\sup_{\mathcal T_R}Q/\|\cdot\|^2$. On $[-R,R]$ the weights are
bounded above and below by positive constants and $V$ is bounded. A maximising sequence with
$\|\phi_n\|=1$ has $\int p\phi_n'^2$ bounded, so it is bounded and equi-H\"older; by the
Arzel\`a--Ascoli theorem a subsequence converges uniformly, and weakly in the Sobolev sense, to some
$\phi\in\mathcal T_R$ with $\|\phi\|=1$ and, by weak lower semicontinuity of $\int p\phi'^2$,
$Q(\phi)\ge\Sigma_R$. So the supremum is attained, and $|\phi|$ attains it too. The Euler--Lagrange
equation $\int p\phi'\eta'=\int(V-\Sigma_R)w\phi\eta$ for all $\eta\in\mathcal T_R$ shows that
$p\phi'$ is absolutely continuous with $(p\phi')'=-(V-\Sigma_R)w\phi$, so $\phi$ is a $C^2$ solution of
$(E_{\Sigma_R})$ on $(-R,R)$. Applied to $|\phi|\ge0$: a non-negative solution that vanishes at an
interior point has zero derivative there and vanishes identically. Hence there is $f_R>0$ on
$(-R,R)$ with $f_R(\pm R)=0$ and $\cA f_R=\Sigma_Rf_R$. $\Sigma_R$ is non-decreasing in $R$ and
$\sup_R\Sigma_R=\Sigma$.

\emph{Step 3 (limit).} Normalise $f_R(0)^2+f_R'(0)^2=1$. Along a sequence $R_k\to\infty$ the initial
data converge; since $\Sigma_{R_k}\to\Sigma$, which is finite by Step~1, continuous dependence gives
$f_{R_k}\to f$ locally in $C^1$, where $f\ge0$ solves $(E_\Sigma)$ with non-zero data at $0$; as in
Step~2, $f>0$ on $\R$.

\emph{Step 4 ($f$ is recessive on each side).} Fix a side and let $\Phi(\cdot;\mu)$ be as in
Lemma~\ref{lem:A0}. By \eqref{eq:gbounds}, $\Sigma>\max(-q_H,-2)$, so for large $k$ the numbers
$\Sigma_{R_k}$ lie in a compact subset of the range of $\mu$ allowed in the lemma, and there is $U$,
independent of $k$, with $\Phi(r;\Sigma_{R_k})>0$ for $r\ge U$. By Lemma~\ref{lem:G}(i),
$v_R:=f_R/\Phi(\cdot;\Sigma_R)$ satisfies $p\Phi^2v_R'=-\gamma_R$, a constant, on $[U,R]$. As
$v_R(U)>0=v_R(R)$, $\gamma_R>0$ and $v_R$ is decreasing. Letting $k\to\infty$ and using the continuity
of $\Phi$ in $\mu$, $v:=f/\Phi(\cdot;\Sigma)$ is non-increasing on $[U,\infty)$. But
$v=\alpha-\gamma\int_U^rdv'/(p\Phi^2)$ for constants $\alpha$ and $\gamma\ge0$, and the integral
diverges (Lemma~\ref{lem:A0}(c)); $\gamma>0$ would make $f$ negative far out. Hence $\gamma=0$ and $f$
is a positive multiple of $\Phi(\cdot;\Sigma)$ on that side.

\emph{Step 5 (Rayleigh formula).} By Lemma~\ref{lem:A0}, $f\in L^2(w)$, $f=O(1+u^2)$ and $pff'\to0$ at
$\pm\infty$. Multiplying $\cA f=\Sigma f$ by $fw$ and integrating by parts over $[-R,R]$,
$R\to\infty$, gives $-\int pf'^2+\int Vf^2w=\Sigma\int f^2w$, all three integrals being convergent.
The supremum defining $\Sigma$ does not change if $\mathcal T$ is enlarged to all locally absolutely
continuous $\phi\in L^2(w)$ with $\int p\phi'^2<\infty$: for such $\phi$ and the cut-offs $\chi_n$
above, $Q(\chi_n\phi)\le\Sigma\|\chi_n\phi\|^2$, $\int p(\chi_n\phi)'^2\to\int p\phi'^2$ because the
cross terms are bounded through $\int p\chi_n'^2\phi^2\to0$, and $\int V\chi_n^2\phi^2w\to\int V\phi^2w$ by
monotone convergence, $V$ being bounded below. This is \eqref{eq:rayleigh} with $g:=\Sigma$, and
part~(i) except uniqueness.

\emph{Step 6 (uniqueness, part (ii)).} A solution of $(E_g)$ in $L^2(w)$ is recessive on each side by
Lemma~\ref{lem:A0}, so it equals $\alpha_\pm f$ on $\pm u>0$, and continuity of the function and its
derivative at $0$, where $(f(0),f'(0))\ne0$, forces $\alpha_+=\alpha_-$. The same holds for a solution
that is $O(1+u^2)$, since by Lemma~\ref{lem:A0} a non-recessive solution at $\mu=g$ is not
$O(1+u^2)$; on a side with $\beta=0$ and $c_H\le0$ this uses $g>-2$. If $h>0$ solves $\cA h=\mu h$ on
$\R$ then $\mu\ge g$ by Lemma~\ref{lem:B}(a). If $h\in L^2(w)$, $h\not\equiv0$, solves $\cA h=\mu h$,
then \eqref{eq:jacobi} with $\psi=h$, which has no kinks and for which no sign is needed, and
$\eta=\chi_n$ gives $Q(\chi_nh)=\mu\|\chi_nh\|^2-\int p\chi_n'^2h^2$, whose last term tends to zero; so
$g\ge\mu$. Thus $g$ is the largest eigenvalue in $L^2(w)$ and the only one with a positive
eigenfunction.

\emph{Strict upper bound in (iii).} Suppose $\Sigma=g_{\mathrm{sym}}(\bmax)$ with $\beta_+\ne\beta_-$,
and apply Lemma~\ref{lem:G}(i) to $f$ and $\psi=A+Bu^2$ on $[-R,R]$. The boundary terms vanish as
$R\to\infty$: on a side with $\beta>0$ or with $\beta=0$, $c_H>0$ because $p$ decays against bounded
or polynomially bounded factors; on a side with $\beta=0$, $c_H=0$ because $f$ and $f'$ decay
exponentially; on a side with $\beta=0$, $c_H<0$ because $p(f'\psi-f\psi')=O(r^{3-\sigma'})$ and
$\sigma'>3$. Hence
$\int f(\cA\psi-g_{\mathrm{sym}}(\bmax)\psi)\,w=(\Sigma-g_{\mathrm{sym}}(\bmax))\int f\psi w=0$, although
the integrand is non-positive, and negative on the side with the smaller coefficient: a contradiction.

Parts (iii) and (iv) are completed by Lemmas~\ref{lem:A} and~\ref{lem:P} and the two paragraphs that
follow them.
\end{proof}

\begin{proof}[Proof of Lemma~\ref{lem:B}(c)]
If no side has $\beta=0$ and $c_H\le0$, every $O(1+u^2)$ function is in $L^2(w)$ and (b) applies.
Otherwise $c_H\le0$, so $q_H\ge2$. If $\mu\le-2$ the claim holds because $\Sigma>-2$ by
\eqref{eq:gbounds}. Let $\mu>-2$ and take a side with $\beta=0$, with variable $r$. Let $\Phi$ be the
recessive solution of $(E_\mu)$ on that side and $\Phi_2=\Phi\int_0^rdv/(p\Phi^2)\ge0$; by
Lemma~\ref{lem:A0}(b), $\Phi_2(r)/r^2\to\infty$ because $\mu>-2$ and $c_H\le0$. Put
$M=\psi(0)/\Phi(0)$ and, for $\varepsilon>0$, $v=\psi-M\Phi-\varepsilon\Phi_2$ on $[0,\infty)$. Then
$v(0)=0$, $v\to-\infty$, and on each piece $v''-c_Hrv'-(q_H+\mu)v=(\cA-\mu)\psi\ge0$ with
$q_H+\mu>0$. If $\max v>0$ it is attained at some $r_*>0$, where $v'(r_*^-)\ge0\ge v'(r_*^+)$ and
$[v']=[\psi']\ge0$; so $v'(r_*)=0$ and both one-sided second derivatives are non-positive, whence
$v''-c_Hrv'-(q_H+\mu)v<0$ at $r_*$, a contradiction. Hence $\psi\le M\Phi+\varepsilon\Phi_2$, and
letting $\varepsilon\to0$, $\psi\le M\Phi$ on that side. So $\psi\in L^2(w)$ and (b) applies.
\end{proof}

The definition is made in $L^2(w)$ and not in the class of functions of quadratic growth. The two
classes select the same $g$ and the same eigenfunction, but when $\bmin=0$ and $c_H\le0$ every
$\mu\le-2\omega$ is also an eigenvalue of $\cA$ with an eigenfunction that is $O(1+u^2)$, so that in
that class $g$ is not an isolated eigenvalue (Remark~\ref{rem:class}). The positive eigenfunction is
three times continuously differentiable at $u=0$, and its fourth derivative jumps there when
$\beta_+\ne\beta_-$. It grows like $u^2$ on a side with $\beta>0$ and decays on a side with
$\beta=0$: like a power of $|u|$ if $c_H>0$, exponentially if $c_H=0$, and like a Gaussian if $c_H<0$
(Lemma~\ref{lem:A}).

\begin{remark}[The class $O(1+u^2)$]\label{rem:class}
By Step~6 and Lemma~\ref{lem:B}, $g$ is also the largest eigenvalue of $\cA$ with an eigenfunction that
is $O(1+u^2)$, and the corresponding eigenfunction is the same: if $h=O(1+u^2)$ solves $\cA h=\mu h$
with $\mu>-2$ then $h$ is recessive on a side with $\beta=0$ and $c_H\le0$, hence $h\in L^2(w)$ and
$\mu\le g$; and if $\mu\le-2$ then $\mu<g$ by \eqref{eq:gbounds}. But $O(1+u^2)$ is not a class in
which $g$ can be \emph{defined} as an isolated top eigenvalue. Let $\bmin=0$ and $c_H\le0$. On the side
with $\beta=0$ every solution of $(E_\mu)$ with $\mu\le-2$ is $O(1+r^2)$: for $c_H=0$ the equation is
$f''=(2+\mu)f$ with $2+\mu\le0$, whose solutions are bounded or linear; for $c_H<0$ the solution that
does not decay like a Gaussian behaves like $r^{(q_H+\mu)/|c_H|}$, and
$(q_H+\mu)/|c_H|\le2$ exactly when $\mu\le-2$. The solution that is recessive on the side with
$\beta>0$, continued across $0$, is then an eigenfunction of quadratic growth. So every
$\mu\le-2\omega$ is an eigenvalue on $O(1+u^2)$; none of these eigenfunctions is positive or in
$L^2(w)$. Definition~\ref{def:g} is therefore stated in $L^2(w)$. The
min--max formulas $g=\min_\psi\sup_u\cA\psi/\psi=\max_\psi\inf_u\cA\psi/\psi$ hold, by Lemma~\ref{lem:B}
with equality at $\psi=f$, over positive piecewise $C^2$ functions with concave kinks only in the
first and with convex kinks only and quadratic growth in the second; the restrictions on the kinks
cannot be dropped, since gluing two solutions at a kink of the wrong sign gives functions that
violate either bound.
\end{remark}

\subsection{Asymptotics, positivity and monotonicity}

\begin{lemma}[Eigenfunction asymptotics]\label{lem:A}
Let $\nH\in(0,1)$, $\beta_\pm\ge0$, $\bmax>0$, and let $f>0$ be the principal eigenfunction with
eigenvalue $g$. In original units, with $c_H=1-\theta(1-\nH)/(2\omega)$:
\begin{enumerate}
\item[(i)] $f\in C^3(\R)$, $f$ is real-analytic on each closed half-line, and
\[
f^{(4)}(0^+)-f^{(4)}(0^-)=-2(\beta_+-\beta_-)\Bigl(f''(0)+\frac{\theta}{\omega}\nH f(0)\Bigr)
=-\frac{2(\beta_+-\beta_-)(g+\theta)}{\omega}\,f(0),
\]
which is not zero when $\beta_+\ne\beta_-$.
\item[(ii)] On a side with $\beta>0$: $f=A\,(u^2+b_0)+r_f(u)$ with $A>0$,
$b_0=\dfrac{g+2\omega(1-\beta)}{\theta\nH\beta}>0$ and $r_f^{(k)}(u)=O(|u|^{-2-k})$ for $k=0,1,2,3$.
In particular $f\ge c_0(1+u^2)$ there, $f''\to2A$ and $\cD f\to Ab_0>0$.
\item[(iii)] On a side with $\beta=0$, $f$ is strictly decreasing in $|u|$, and
\begin{itemize}
\item if $c_H>0$: $f\sim C|u|^{m}$ and $f^{(k)}(u)=O(|u|^{m-k})$ for all $k\ge0$, with
$m=-(\theta(1-\nH)+g)/(\omega-\frac12\theta(1-\nH))<0$; and $m\ge-2$ if and only if
$\theta(1-\nH)+g/2\le\omega$;
\item if $c_H=0$: $f=Ce^{-\sqrt{2+g/\omega}\,|u|}$ on that side;
\item if $c_H<0$: $f^{(k)}(u)=O\bigl(|u|^{k-\sigma'}e^{-|c_H|u^2/2}\bigr)$ with
$\sigma'=3+\dfrac{2\omega+g}{\omega|c_H|}>3$.
\end{itemize}
In each case $f,f',f'',f'''$ are bounded and $\cD f\to0$.
\end{enumerate}
\end{lemma}

\begin{proof}
(ii) and (iii) are Lemma~\ref{lem:A0} at $\mu=g$ with Step~4 of the previous proof; $b_0>0$ because
$g>-2(1-\bmax)\ge-2(1-\beta)$, $m<0$ because $g>-q_H$, and $\sigma'>3$ because $g>-2$, all by
\eqref{eq:gbounds}; $A>0$ because $f>0$. For the equivalence in (iii), in units $\omega=1$:
$-m\le2$ if and only if $q_H+g\le2c_H=2-q_H$, and $q_H+g/2\le1$ with $g>-2$ forces $q_H<2$, that is
$c_H>0$. (i) From $sf''=(1+V/2)uf'-(V-g)f$, with coefficients that are $C^1$ with Lipschitz
derivative and $s\ge1$, $f''\in C^1$ and
$sf'''=-(s'-(1+V/2)u)f''+((1+V/2)u)'f'-(V-g)f'-V'f$. Differentiating once more on each side and letting
$u\to0^\pm$, where $s=1$ and $s'=V'=0$, every term is continuous across $0$ except those containing
$s''(0^\pm)=2\beta_\pm$ and $V''(0^\pm)=2\vartheta\nH\beta_\pm$, which enter as
$-s''f''-V''f$. The jump is therefore $-2(\beta_+-\beta_-)(f''(0)+\vartheta\nH f(0))$. The second form
follows from the equation at $u=0$, $f''(0)=(g+q_H)f(0)$, and $q_H+\vartheta\nH=\vartheta$; it is not
zero because $f(0)>0$ and $g>-q_H>-\vartheta$. Analyticity on each closed side holds because the
coefficients are polynomials there.
\end{proof}

For a general solution of $\cA f=\mu f$ the same computation gives the jump
$-2(\beta_+-\beta_-)(\mu+\theta)f(0)/\omega$, which vanishes if $f(0)=0$ or $\mu=-\theta$; the statement
that the fourth derivative jumps is therefore one about the positive eigenfunction.

\begin{lemma}[Positivity]\label{lem:P}
Under the hypotheses of Lemma~\ref{lem:A}, $\cD f=f-\tfrac12uf'>0$ on $\R$, and on a side with
$\beta>0$, $\omega f''+\theta\nH\,\cD f>0$.
\end{lemma}

\begin{proof}
Work on one side in the variable $r$, with $\omega=1$, and write $G=\cD f$ and $\varrho=G/f$. By
\eqref{eq:AGamma} the equation is $sf''-rf'+VG=gf$. From $rf'=2(f-G)$ and $G'=\tfrac12f'-\tfrac12rf''$,
$r^2f''=2(f-G)-2rG'$; inserting,
\begin{equation}\label{eq:Riccati}
sf''=(2+g)f-(2+V)G,\qquad
r\varrho'=(2\varrho-1)(\varrho-1)+\frac{r^2}{2s}\bigl[(2+V)\varrho-(2+g)\bigr],\qquad\varrho(0)=1 .
\end{equation}
The first relation and $V-\vartheta\nH s=-\vartheta$ give
$s\,(f''+\vartheta\nH G)=f\,[(2+g)-(2-\vartheta)\varrho]$.

On a side with $\beta=0$, $f$ is decreasing in $r$, so $\varrho=1-rf'/(2f)\ge1$. On a side with
$\beta>0$ write the second relation in \eqref{eq:Riccati} as $r\varrho'=\phi_0(r)+r\,m_0(r)\varrho$
with $\phi_0(r)=1-(2+g)r^2/(2s)=(2-(2+g-2\beta)r^2)/(2s)$ and $m_0$ continuous. Since
$2+g-2\beta>0$, $\phi_0>0$ on $[0,r_c)$ and $\phi_0<0$ on $(r_c,\infty)$, with
$r_c^2=2/(2+g-2\beta)$. Suppose $\varrho$ has a zero, and let $r_1>0$ be the first. Then
$\varrho'(r_1)\le0$, so $\phi_0(r_1)\le0$ and $r_1\ge r_c$. For $r>r_1$, variation of constants gives
$\varrho(r)=\int_{r_1}^r\exp(\int_t^rm_0)\,\phi_0(t)\,dt/t<0$. But $\varrho\sim b_0/r^2>0$ as
$r\to\infty$ by Lemma~\ref{lem:A}(ii): a contradiction. Hence $G>0$.

For the second claim, if $\vartheta\ge2$ it follows from $\varrho>0$ and $g>-2$. Let $\vartheta<2$.
Then $q_H<2$ and $g>-q_H>-\vartheta$, so $\bar\varrho:=(2+g)/(2-\vartheta)>1=\varrho(0)$. At a point
where $\varrho=\bar\varrho$, \eqref{eq:Riccati} gives
$r\varrho'=(2\bar\varrho-1)(\bar\varrho-1)+\tfrac12r^2\bar\varrho\,\vartheta\nH>0$, because
$(2+V)\bar\varrho-(2+g)=\bar\varrho(V+\vartheta)=\bar\varrho\,\vartheta\nH s$. So if $\varrho$ reaches
$\bar\varrho$ it stays above it, contradicting $\varrho\to0$. Hence $\varrho<\bar\varrho$ on the
side, which is the claim.
\end{proof}

\emph{Strict monotonicity (Proposition~\ref{prop:g}(iv)).} Let $n<\tilde n$ be two values of $\nH$
with eigenpairs $(g,f)$, $(\tilde g,\tilde f)$, operators $\cA$, $\tilde\cA$ and weights
$\tilde p,\tilde w$ of $\tilde\cA$. By \eqref{eq:AGamma},
$\tilde\cA f=\cA f+\vartheta(\tilde n-n)\,s\,\cD f=gf+\vartheta(\tilde n-n)\,s\,\cD f$, and
Lemma~\ref{lem:G}(i) for $\tilde\cA$ on $[-R,R]$ gives
\[
(\tilde g-g)\int_{-R}^Rf\tilde f\,\tilde w=\vartheta(\tilde n-n)\int_{-R}^R\tilde f\,s\,\cD f\,\tilde w
+\bigl[\tilde p\,(\tilde f'f-\tilde ff')\bigr]_{-R}^R .
\]
The boundary term tends to zero and both integrals converge. On a side with $\beta>0$, $\tilde p$ is
Gaussian-small and the other factors are polynomially bounded. On a side with $\beta=0$,
$\tilde p=e^{-\tilde c_Hr^2/2}$ with $\tilde c_H>c_H$: if $\tilde c_H>0$ then $\tilde p\to0$ against
bounded factors; if $\tilde c_H\le0$ then $c_H<0$, $\tilde p\tilde f$ and $\tilde p\tilde f'$ grow at
most polynomially, and $f,f'$ decay like $e^{-|c_H|r^2/2}$ times a power. Since $\cD f>0$
(Lemma~\ref{lem:P}), $\tilde g>g$.

Let now $0\le\beta<\tilde\beta$ be two values of $\beta_+$, with eigenpairs $(g,f)$,
$(\tilde g,\tilde f)$, and let $p,w$ be the weights of $\cA=\cA_\beta$. By \eqref{eq:AGamma},
$\cA_\beta\tilde f=\tilde g\tilde f-(\tilde\beta-\beta)\,u^2\,\tilde D\,\mathbf 1_{\{u>0\}}$ with
$\tilde D=\tilde f''+\vartheta\nH\,\cD\tilde f>0$ on $u>0$ by Lemma~\ref{lem:P}, applied to $\tilde f$ on
the side where its coefficient $\tilde\beta$ is positive. Lemma~\ref{lem:G}(i) for $\cA_\beta$ gives
\[
(g-\tilde g)\int_{-R}^Rf\tilde f\,w=-(\tilde\beta-\beta)\int_0^Rf\,u^2\tilde D\,w
+\bigl[p\,(f'\tilde f-f\tilde f')\bigr]_{-R}^R .
\]
At $-R$ the two functions are recessive for the same weight and the term vanishes in the limit in
each of the four cases ($\beta_->0$; $\beta_-=0$ with $c_H>0$, $=0$, $<0$). At $+R$,
$\tilde f\sim\tilde Au^2$: if $\beta>0$, $p$ is Gaussian-small; if $\beta=0$ and $c_H>0$, $p\to0$ and
$f,f'$ are bounded; if $\beta=0$ and $c_H=0$, $p=1$ and $f,f'$ decay exponentially; if $\beta=0$ and
$c_H<0$, $p(f'\tilde f-f\tilde f')=O(u^{3-\sigma'})\to0$ and $f\tilde fw$, $fu^2\tilde Dw$ are
$O(u^{2-\sigma'})$, integrable, because $\sigma'>3$. Hence $g<\tilde g$. The case of $\beta_-$ is
symmetric.

\emph{Joint continuity (Proposition~\ref{prop:g}(iv)).} For fixed $\phi\in\mathcal T$ the quotient
$Q(\phi)/\|\phi\|^2$ is continuous in $(\nH,\beta_+,\beta_-,\vartheta)$, including at $\beta=0$, where
$s^{-(1-\vartheta/2)/(2\beta)}\to e^{-(1-\vartheta/2)u^2/2}$; so $g=\Sigma$, a supremum of continuous
functions, is lower semicontinuous. For upper semicontinuity fix a parameter point with eigenpair
$(g_0,f_0)$ and $\varepsilon'>0$, and let the parameters move by at most $\delta$. By
\eqref{eq:AGamma}, $\cA f_0-g_0f_0=(s-s_0)f_0''+(V-V_0)\,\cD f_0$, with
$|s-s_0|+|V-V_0|\le C\delta(1+u^2)$. On a side whose coefficient was positive take $\psi=f_0$: there
$f_0''$ and $\cD f_0$ are bounded and $f_0\ge c_0(1+u^2)$, so $\cA f_0\le(g_0+C'\delta)f_0$. On a side
whose coefficient was zero take $\psi=f_0+\eta u^2$ with $\eta>0$. There
$|f_0''|+\cD f_0\le C(1+u^2)f_0$ by Lemma~\ref{lem:A}(iii), and $\cA u^2=2+2(\epsilon-1)u^2$ with
$\epsilon\in[0,\delta]$ the new coefficient. With $g_*=\tfrac12(2+g_0)>0$ and $2\delta\le g_*$,
\[
\cA\psi-(g_0+\varepsilon')\psi\le\bigl[C\delta(1+u^2)^2-\varepsilon'\bigr]f_0+\eta\,\bigl[2-g_*u^2\bigr].
\]
Let $u_1=2/\sqrt{g_*}$ and $\eta=\tfrac18\varepsilon'\min_{|u|\le u_1}f_0$. For $|u|\le u_1$ the right
side is negative once $C\delta(1+u_1^2)^2\le\tfrac12\varepsilon'$. For $|u|\ge u_1$,
$2-g_*u^2\le-\tfrac12g_*u^2$ and the right side is non-positive once
$C\delta\sup_{|u|\ge u_1}(1+u^2)^2f_0/u^2\le\tfrac12\eta g_*$; the supremum is finite when $f_0$ decays
exponentially or faster, and when $c_H>0$ the factor $(1+u^2)^2$ may be replaced by $(1+u^2)$,
$f_0$ being bounded. The function $\psi$ so defined is positive, $C^1$ at $0$ and piecewise $C^2$, so
Lemma~\ref{lem:B}(a) gives $g\le g_0+\max(\varepsilon',C'\delta)$ for small $\delta$.

\emph{Symmetric case (Proposition~\ref{prop:symg}).} For $\beta_+=\beta_-=\beta>0$,
$\cA1=V=\theta(\nH-1)+\theta\nH\beta u^2$ and $\cA u^2=2\omega+2\omega(\beta-1)u^2$, so
$\mathrm{span}\{1,u^2\}$ is invariant with the stated matrix, whose off-diagonal entries are positive.
Its Perron vector $(A,B)$ gives a positive eigenfunction $A+Bu^2$, which is in $L^2(w)$; by
Proposition~\ref{prop:g}(ii) its eigenvalue is $g$. The determinant is $2\omega\theta(1-\nH-\beta)$
and the trace is negative for $\beta<1$; for $\beta\ge1$ the determinant is negative and the top
eigenvalue positive. For the point process the same computation is exact, since $A\tilde H+BZ^2$ has
zero remainder in \eqref{eq:star}. \qed

\emph{Proof of Proposition~\ref{prop:bracket}(i).} By Proposition~\ref{prop:g}(iv), $\nH\mapsto g$ is
continuous and strictly increasing on $(0,1)$. For $\nH\le1-\bmax$,
$g\le g_{\mathrm{sym}}(\bmax)\le0$, because $\det M_{\bmax}\ge0$ and the trace is negative; the first
inequality is strict when $\beta_+\ne\beta_-$, so $g<0$ at $\nH=1-\bmax$. If $\bmin>0$ and
$\nH\ge1-\bmin$ then $g\ge g_{\mathrm{sym}}(\bmin)\ge0$, strictly when $\beta_+\ne\beta_-$. If $\bmin=0$,
then for $\nH$ near $1$, $c_H>0$, the constant $1$ is in $L^2(w)$, and \eqref{eq:rayleigh} with
$\phi\equiv1$ gives $g\ge\int Vw/\int w=\vartheta\bigl(\nH\int p/\!\int w-1\bigr)$, where
$\int p/\!\int w=1+\bmax\int_{\text{side}}u^2w/\!\int w$ has a limit greater than one as $\nH\to1$ by
dominated convergence; so $g>0$ near $\nH=1$. The intermediate value theorem and strict monotonicity
give existence and uniqueness of $\nH^*$, and its position. Monotonicity of $\nH^*$ in $\beta_\pm$
follows from that of $g$, and a strictly monotone continuous family has a continuous root. If
$\bmax\ge1$, $g>-2\omega(1-\bmax)\ge0$ by \eqref{eq:gbounds}. \qed

\section{The sharp criterion: proofs}\label{app:sharp}

Assumptions~\ref{ass:signs} and~\ref{ass:exp} hold throughout this appendix, with $b=0$; notation is
that of Section~\ref{app:setting}: $a_Z=\sqrt{2\omega}$, $h=\nH\theta$, $\tilde H=H+\linf$,
$u=Z/\sqrt{\tilde H}$, $s=1+\beta(u)u^2$, $\rho=\tilde H+Z^2$, $\cD\psi=\psi-\tfrac12u\psi'$, and
$X^\pm=(Z\pm a_Z,H+h)$.

\subsection{Exact decomposition}

\begin{lemma}[Decomposition and remainder]\label{lem:R}
Let $\psi\in C^2(\R)$ with $\psi''$ locally Lipschitz and $F=\tilde H\,\psi(u)$. Then
\begin{equation}\label{eq:star}
\cL F=\tilde H\,(\cA\psi)(u)+\theta\linf\,(\cD\psi)(u)+R,\qquad R=\lambda\,(T_1+T_2+T_3),
\end{equation}
where $T_1=\int_0^h(h-v)F_{HH}(Z,\tilde H+v)\,dv$, $T_3=\tfrac12a_Z^2[\psi''(u_h)-\psi''(u)]$ with
$u_h=Z/\sqrt{\tilde H+h}$, and
$T_2=\tfrac12\int_0^{a_Z}(a_Z-v)[F_{ZZ}(Z+v,\tilde H+h)+F_{ZZ}(Z-v,\tilde H+h)-2F_{ZZ}(Z,\tilde H+h)]\,dv$;
here $F_{ZZ}=\psi''(u)$ and $F_{HH}=-u(\psi'-u\psi'')/(4\tilde H)$. Let
$\kappa_0^2=\linf/(\linf+h)$ and $c_1=2\kappa_0^{-2}(1+\bmax a_Z^2/\linf)$. For a set $I\subset\R$ let
$I^*$ be the set of points within $a_Z/\sqrt{\linf}$ of a point between $\kappa_0u'$ and $u'$ for some
$u'\in I$, and let $M_1=\sup_{I^*}s|v||\psi'-v\psi''|$, $N_3=\operatorname{ess\,sup}_{I^*}s|\psi'''|$,
$N_3'=\operatorname{ess\,sup}_{I^*}s|v||\psi'''|$ and, when $\psi'''$ is locally Lipschitz on $I^*$,
$N_4=\operatorname{ess\,sup}_{I^*}s|\psi''''|$ ($N_4=\infty$ otherwise). Then for all states with
$u\in I$,
\begin{equation}\label{eq:Rbound}
|R|\le\frac{h^2}{8\kappa_0^{2}}M_1+\frac{a_Z^2h}{4\kappa_0^{3}}N_3'
+\min\Bigl\{\frac{a_Z^3}{6}c_1N_3\sqrt{\tilde H},\ \frac{a_Z^4}{\gAcFactFour}c_1N_4\Bigr\}.
\end{equation}
$R\equiv0$ for $\psi\in\mathrm{span}\{1,u^2\}$.
\end{lemma}

\begin{proof}
$F_Z=\sqrt{\tilde H}\psi'$, $F_{ZZ}=\psi''$, $F_H=\cD\psi$, and
$-\omega ZF_Z+\omega\lambda F_{ZZ}+\theta(\nH\lambda-\tilde H)F_H=\tilde H\cA\psi$ with
$\lambda=\tilde Hs$ (Appendix~\ref{app:gen}); the flow part of $\cL F$ is
$-\omega ZF_Z-\theta(\tilde H-\linf)F_H$. Hence
$\cL F-\tilde H\cA\psi-\theta\linf F_H=\lambda[\tfrac12F(X^+)+\tfrac12F(X^-)-F-hF_H-\tfrac12a_Z^2F_{ZZ}]$.
Taylor's formula with integral remainder in $H$ gives $T_1$; in $Z$ the first-order terms cancel on
averaging over the sign (Assumption~\ref{ass:signs}) and the second-order terms give $T_2$; the rest
is $T_3$. For $T_1$, the ratio at $(Z,\tilde H+v)$ lies between $\kappa_0u$ and $u$, so
$s(u)\le\kappa_0^{-2}s(u_v)$ and $\lambda|F_{HH}|\le\kappa_0^{-2}s(u_v)|u_v||\psi'-u_v\psi''|/4$. For
$T_3$, $|u-u_h|\le|u|h/(2\tilde H)$ and $s(u)|u|\le\kappa_0^{-3}s(v)|v|$ for $v$ between $u_h$ and
$u$. For $T_2$ the arguments are $v=(Z\pm v')/\sqrt{\tilde H+h}$ with $|v-u_h|\le a_Z/\sqrt{\linf}$,
and in either position of $v$ relative to $u$ one checks $s(u)\le c_1s(v)$; a first difference of
$F_{ZZ}$ is at most $v'\sup|\psi'''|/\sqrt{\tilde H+h}$ and a symmetric second difference at most
$v'^2\sup|\psi''''|/(\tilde H+h)$, which give the two branches.
\end{proof}

The identity \eqref{eq:star} for every $\psi\in C^2(\R)$, the formulas for $F_{ZZ}$ and $F_{HH}$, the
vanishing of $R$ on $\mathrm{span}\{1,u^2\}$, and the three comparisons of $s$ used above (for $T_1$,
$T_3$ and $T_2$) are also proved in the proof assistant Lean~4 with the Mathlib library; the bound
\eqref{eq:Rbound} itself is not part of that check. The files are available on request.

For the principal eigenfunction $f$ with $\beta_\pm>0$, Lemma~\ref{lem:A}(ii) makes $M_1$, $N_3$ and
$N_3'$ finite on $\R$, and differentiating the equation twice gives $s\,r_f''''=O(u^{-2})$, so
$N_4<\infty$ as well: \emph{the remainder $R$ of $F=\tilde Hf(u)$ is bounded} when $\beta_\pm>0$; it
is not merely of lower order than $F$.

\subsection{Super-solutions give existence, sub-solutions exclude it}

\begin{lemma}[Super-solution]\label{lem:super}
Let $\nH\ge0$, and let $\tilde f\in C^2(\R)$ with $\tilde f''$ locally Lipschitz and constants
$c,\gamma>0$ satisfy: $\tilde f\ge c(1+u^2)$; $\cA\tilde f\le-\gamma\tilde f$ almost everywhere;
$\sup|\cD\tilde f|<\infty$ and $M_1,N_3,N_3'<\infty$ for $I=\R$. Then
$\hat F=\tilde H\tilde f(u)$ satisfies $\cL\hat F\le-\tfrac\gamma2\hat F+C'$ and
$\hat F\ge c\,\rho\ge c\lambda/(1+\bmax)$; a finite-mean stationary version exists, and the law of its
state is the unique invariant law of $(Z,H)$.
\end{lemma}

\begin{proof}
By \eqref{eq:star} and \eqref{eq:Rbound} with the first branch,
$\cL\hat F\le-\gamma\hat F+C_0+R_1\sqrt{\tilde H}$ with $R_1=\tfrac16a_Z^3c_1N_3$, and
$R_1\sqrt{\tilde H}\le\tfrac12\gamma c\tilde H+R_1^2/(2\gamma c)\le\tfrac\gamma2\hat F+R_1^2/(2\gamma c)$.
No additive constant multiplies $\tilde H$, because the hypothesis on $\cA\tilde f$ has none.
Lemma~\ref{lem:drift} and the uniqueness argument of Appendix~\ref{app:lyap} apply to $\hat F$.
\end{proof}

\begin{lemma}[Sub-solution]\label{lem:sub}
Let $\nH>0$. Suppose there are $\mu>0$, an open interval $J=(u_L,u_R)$, possibly unbounded, and
$\psi_0\in C^2(\R)$ with $\psi_0''$ locally Lipschitz such that:
\begin{enumerate}
\item[(i)] $\psi_0>0$ on $J$; at each finite endpoint $e$ of $J$, $\psi_0(e)=0$, and for some $d>0$,
$\psi_0\le0$ on the part of $[e-d,e+d]$ outside $J$ and $\psi_0\in C^4([e-d,e+d])$;
\item[(ii)] $\cA\psi_0\ge\mu\psi_0$ almost everywhere on $J$;
\item[(iii)] on $J$: $\psi_0\le C(1+u^2)$, $|\psi_0'|\le C(1+|u|)$, $|\cD\psi_0|\le C$, and
$M_1,N_3,N_3'<\infty$ for $I=J$;
\item[(iv)] for every $d'>0$, $\psi_0/s$ is bounded below by a positive constant on the points of $J$
at distance at least $d'$ from its finite endpoints.
\end{enumerate}
Then no finite-mean stationary version exists.
\end{lemma}

\begin{proof}
Put $\psi=\psi_0\mathbf 1_J$, which is continuous with convex kinks at the finite endpoints, and
$\Psi=\tilde H\psi(u)$. By (iii), $0\le\Psi\le C\rho$, and one jump changes $\Psi$ by at most
$h\sup|\cD\psi|+a_Z\sup\sqrt{\tilde H+h}\,|\psi'|\le L(1+\sqrt\rho)$.

\emph{Step 1: $\cL\Psi\ge\tfrac\mu2\Psi$ on $\{\Psi>K\}$ for large $K$.} Let $\Psi>K$, so $u\in J$, and
let $u^\pm$ be the value of $u$ after the jump; $|u^\pm-u_h|\le a_Z/\sqrt{\tilde H}$ and $u_h$ lies
between $\kappa_0u$ and $u$ with $|u-u_h|\le|u|h/(2\tilde H)$. We first control the landing points.
If $\psi(u^\pm)<\psi_0(u^\pm)$ for one sign, then $u^\pm\notin J$ and, by (i), $u^\pm$ is farther than
$d$ beyond a finite endpoint $e$. Then either $a_Z/\sqrt{\tilde H}\ge d/2$, so that
$\tilde H\le4a_Z^2/d^2$ and $|u|\le(|e|+2a_Z/\sqrt{\linf})/\kappa_0$; or $u_h$ is beyond $e$ by more
than $d/2$, so that $e$ lies between $\kappa_0u$ and $u$, $|u|\le|e|/\kappa_0$ and
$\tilde H\le|e|h/(\kappa_0d)$. In both cases $\tilde H\le H_0$ and $|u|\le U_0$, hence
$\Psi\le K_0:=H_0\sup_{|u|\le U_0}|\psi_0|$. So for $K\ge K_0$, on $\{\Psi>K\}$ both
$\Psi(X^\pm)\ge(\tilde H+h)\psi_0(u^\pm)$ and $\cL\Psi\ge\cL(\tilde H\psi_0)$. Fix $d'\le d/2$. If $u$
is at distance at least $d'$ from the endpoints, (iv) gives $\Psi\ge c'\tilde H$, and
\eqref{eq:star}, \eqref{eq:Rbound} with the first branch and (ii) give
$\cL\Psi\ge\mu\Psi-C_2-R_1\sqrt{\Psi/c'}\ge\tfrac\mu2\Psi$ for large $K$. If $u$ is within $d'$ of an
endpoint $e$, then $\psi_0$ is bounded there, so $\tilde H>K/C_e$ is large, all arguments occurring in
$T_1,T_2,T_3$ stay in $[e-d,e+d]$, where $\psi_0\in C^4$, and the second branch of
\eqref{eq:Rbound} gives $|R|\le C_3$; so $\cL\Psi\ge\mu\Psi-C\ge\tfrac\mu2\Psi$ for large $K$. In this
second region $\lambda$ is not bounded by a multiple of $\Psi$; this is not needed.

\emph{Step 2.} As in Step~1 of Appendix~\ref{app:nh0}, $G=(\Psi-K)_+$ satisfies
$\cL G\ge\tfrac\mu2G$ everywhere. Steps~2 and~3 there, which use only $\Psi\le C\rho$ and the jump
bound, give \eqref{eq:cutoff} and then $\tfrac\mu2\pi(\chi_nG)\le C_6\,\pi(\rho;\rho\ge n/2)\to0$ for
the state law $\pi$ of a finite-mean stationary version. Hence $\pi(\Psi>K)=0$. But $\{\Psi>K\}$
contains a set $\{\tilde H>K',|u-u_c|<\epsilon_0\}$ with $u_c\in J$, which $\pi$ charges
(Lemmas~\ref{lem:stat} and~\ref{lem:reach}). Contradiction.
\end{proof}

The truncation acts on $\rho=\tilde H+Z^2$, whose integrability is exactly the finite-mean hypothesis,
and not on $\Psi$. No bound of $\lambda$ by $\Psi$ is needed, which is what allows a test function
that is cut to zero at a finite point.

\subsection{Proof of Theorem~\ref{thm:sharp}}

For (a), the large-scale eigenfunction yields a Lyapunov function for the full point process, with
$\linf>0$ and finite jumps: with $\tilde H=H+\linf$, $u=Z/\sqrt{\tilde H}$ and $f$ the positive
eigenfunction, $\hat F=\tilde H\,\tilde f(u)$ with $\tilde f=f\chi+\delta+\eta u^2$ satisfies a drift
inequality $\cL\hat F\le-c\hat F+C$ with explicit constants (Lemma~\ref{lem:super}); $\chi$ is a
cut-off needed only on a side with $\beta=0$. For (b), instability of the large-scale limit is not by
itself enough, since a positive first-moment growth rate is compatible with a stationary law. The
finite-mean hypothesis enters through $\E[\tilde H+Z^2]<\infty$: a sub-solution
$\Psi=\tilde H\psi(u)$ of the generator is shifted to $(\Psi-K)_+$ and multiplied by a cut-off in
$\tilde H+Z^2$, and the stationarity identity for this bounded function forces $\P(\Psi>K)=0$, which
is impossible because every such set is reached with positive probability. On a side with $\beta=0$
the eigenfunction decays and is cut to zero at a finite point, at a cost paid by $g>0$; no condition
on its rate of decay is needed. For (c) the same argument is applied to
$\tilde Hf-(\tilde Hf)^{\alpha}v(u)$ with $\alpha<1$ close to one: at $g=0$ the function
$(\tilde Hf)^\alpha$ is a strict super-solution of the degree-$\alpha$ operator wherever $f'\ne0$, and
a bounded corrector $v$ deals with the zeros of $f'$.

\emph{(a) $g<0$.} Let $c_f=\inf f/s$ over the sides with $\beta>0$, which is positive by
Lemma~\ref{lem:A}(ii), $k_1=\omega-\theta(1-\nH)/2$, and
\[
\delta=\min\Bigl\{c_f,\frac{|g|c_f}{4\theta\nH}\Bigr\},\qquad
\eta=\min\Bigl\{\frac{|g|c_f}{8\omega},\frac{\delta\theta(1-\nH)}{8\omega}\Bigr\},\qquad
\gamma=\min\Bigl\{\frac{|g|}{4},\frac{\theta(1-\nH)}{2},2\omega\Bigr\}.
\]
If $\beta_\pm>0$ put $\chi\equiv1$. Otherwise let $\chi_0\in C^3$ be non-increasing with $\chi_0=1$ on
$(-\infty,0]$ and $\chi_0=0$ on $[1,\infty)$, and let $\chi=1$ except on the side with $\beta=0$ for
$|u|>1$, where $\chi(u)=\chi_0(\ell^{-1}\ln|u|)$ with $\ell\ge1$ so large that
$e_\ell:=\ell^{-1}[(\omega(\|\chi_0''\|+\|\chi_0'\|)+|k_1|\|\chi_0'\|)\sup f+2\omega\|\chi_0'\|\sup|f'|]
\le\tfrac14\delta\theta(1-\nH)$, the suprema being over that side and finite by
Lemma~\ref{lem:A}(iii). Set $\tilde f=f\chi+\delta+\eta u^2$. On a side with $\beta>0$,
$\cA1=V\le\theta\nH s$ and $\cA u^2=2\omega s-2\omega u^2$, so, using $c_fs\le f$,
\[
\cA\tilde f\le gf+\delta\theta\nH s+2\omega\eta s-2\omega\eta u^2\le-\tfrac{|g|}2f-2\omega\eta u^2
\le-\gamma(f+\delta+\eta u^2),
\]
the last step because $(\tfrac{|g|}2-\gamma)f\ge\tfrac{|g|}4c_f\ge\gamma\delta$ and $2\omega\ge\gamma$. On
a side with $\beta=0$, $\cA=\omega\partial^2-k_1u\partial-\theta(1-\nH)$, so
$\cA(f\chi)=gf\chi+f(\omega\chi''-k_1u\chi')+2\omega f'\chi'\le gf\chi+e_\ell$ and
\[
\cA\tilde f\le gf\chi+e_\ell-\delta\theta(1-\nH)+2\omega\eta-2\omega\eta u^2
\le gf\chi-\tfrac12\delta\theta(1-\nH)-2\omega\eta u^2\le-\gamma\tilde f .
\]
There is no additive constant, and $\nH<1$ is used. The remaining hypotheses of
Lemma~\ref{lem:super} hold: $\tilde f\ge\delta+\eta u^2$; on a side with $\beta>0$,
$\cD\tilde f=Ab_0+\delta+r_f-\tfrac12ur_f'$, $\tilde f'-u\tilde f''=r_f'-ur_f''=O(|u|^{-3})$ and
$\tilde f'''=r_f'''=O(|u|^{-5})$; on a side with $\beta=0$, $f\chi$ has compact support. \qed

\emph{(b) $g>0$.} If $\beta_\pm>0$, Lemma~\ref{lem:sub} applies with $J=\R$, $\psi_0=f$ and $\mu=g$:
(i) is void, (ii) is the eigen-equation, and (iii), (iv) follow from Lemma~\ref{lem:A}(ii), $f/s$
being continuous and positive with positive limits. Let now $\beta_-=0<\beta_+$; the other case is
symmetric. With $\inf f/s=0$ the interval $J=\R$ cannot be used, and the eigenfunction is cut at a
finite point. On $u<0$ write $y_0=-u$; by Lemma~\ref{lem:A}(iii), $f$ is positive, strictly
decreasing in $y_0$ and tends to zero. Let $\varrho_0$ be smooth and non-decreasing with
$\varrho_0=0$ on $(-\infty,0]$ and $\varrho_0=1$ on $[1,\infty)$,
$W_0(y)=\int_0^y\!\int_0^{v}2\varrho_0$, so that $W_0=0$ for $y\le0$, $W_0'\ge0$, and $W_0$ is a
quadratic polynomial with leading coefficient one for $y\ge1$. Fix $u_0>0$, $\mu=g/2$ and
$w_0(u)=W_0(-u-u_0)$. On $u<0$, with $y=-u-u_0$,
\[
\cA w_0-\mu w_0=\omega W_0''-k_1(u_0+y)W_0'-(\theta(1-\nH)+\mu)W_0 ,
\]
which for $y\ge1$ is a quadratic polynomial in $y$ with leading coefficient
$-(2k_1+\theta(1-\nH)+\mu)=-(2\omega+\mu)<0$, whatever the sign of $k_1$. Hence
$C_w:=\sup(\cA w_0-\mu w_0)_+<\infty$ and $(\cA w_0-\mu w_0)_+=0$ for $y\ge y^*$. Let
\[
\varepsilon=\min\Bigl\{\frac{(g-\mu)\min_{[-u_0-y^*,-u_0]}f}{C_w},\ \frac{f(-u_0-1)}{2W_0(1)}\Bigr\},\qquad
\psi_0=f-\varepsilon w_0 .
\]
Then $\psi_0=f>0$ on $u\ge-u_0$; on $u<-u_0$ it is strictly decreasing in $y$, positive at $y=1$ and
tends to $-\infty$, so it has exactly one zero $-u_1$ and is negative beyond: $J=(-u_1,\infty)$, and
$\psi_0\le0$ at every point outside $J$, in particular at every landing point of a jump. $\psi_0$ is
smooth on $(-\infty,0)$, so (i) holds. (ii): on $u\ge-u_0$, $\cA\psi_0=gf\ge\mu\psi_0$; on
$(-u_1,-u_0)$, $\cA\psi_0-\mu\psi_0=(g-\mu)f-\varepsilon(\cA w_0-\mu w_0)
\ge(g-\mu)f-\varepsilon C_w\mathbf 1_{\{y\le y^*\}}\ge0$. (iii) and (iv): Lemma~\ref{lem:A}(ii) on
$u>0$, compactness on the bounded part of $u<0$. Lemma~\ref{lem:sub} applies. The rate at which $f$
decays on the side with $\beta=0$ plays no role, and neither does the sign of $k_1$. \qed

\emph{(c) $g=0$, $\beta_\pm>0$.} If $\bmax\ge1$, Proposition~\ref{prop:necessary} applies; let
$\beta_\pm<1$ and suppose a finite-mean stationary version exists, with state law $\pi$. Let
$F=\tilde Hf(u)$, $\ell_f=f'/f$ and $D=2\omega s\ell_f^2\ge0$. By \eqref{eq:star} and the boundedness of
$R$, $S:=\cL F=\theta\linf\cD f+R$ is bounded, but it has no sign in general, so $F$ alone decides
nothing; a concave correction is added.

\emph{Degree-$\alpha$ decomposition.} For $\alpha\in(0,1]$, $\phi\in C^3$ with $\phi'''$ locally
Lipschitz, $\cA_\alpha\phi:=\omega s\phi''-(\omega+V/2)u\phi'+\alpha V\phi$ and
$G_\phi:=\alpha\phi-\tfrac12u\phi'$, the computation of Lemma~\ref{lem:R} applied to
$F_\alpha=\tilde H^\alpha\phi(u)$ gives
\begin{equation}\label{eq:Ralpha}
\cL F_\alpha=\tilde H^\alpha\cA_\alpha\phi+\theta\linf\tilde H^{\alpha-1}G_\phi+R_\alpha,\qquad
|R_\alpha|\le\tilde H^{\alpha-1}\Bigl[\frac{h^2}{2\kappa_0^{2}}K_1+\frac{a_Z^2h}{2\kappa_0^{2}}K_3
+\frac{a_Z^4}{\gAcFactFour}c_1K_4\Bigr],
\end{equation}
with $K_1=\sup s|(\alpha-1)G_\phi-\tfrac12uG_\phi'|$, $K_3=\sup s|G_\phi''|$ and
$K_4=\operatorname{ess\,sup}s|\phi''''|$: indeed $\partial_HF_\alpha=\tilde H^{\alpha-1}G_\phi$,
$\partial_H^2F_\alpha=\tilde H^{\alpha-2}((\alpha-1)G_\phi-\tfrac12uG_\phi')$,
$\partial_Z^2F_\alpha=\tilde H^{\alpha-1}\phi''$,
$\partial_H\partial_Z^2F_\alpha=\tilde H^{\alpha-2}G_\phi''$ and
$\partial_Z^4F_\alpha=\tilde H^{\alpha-2}\phi''''$, and $T_1,T_2,T_3$ are bounded as before.

\emph{Step 1 (corrector).} $D$ is continuous and bounded with $D\to8\omega\beta_\pm>0$ at
$\pm\infty$, and its zero set, the zero set of $f'$, is finite, $f$ being real-analytic on each closed
half-line, not constant, with $f'\sim2Au$ at infinity. Let
$\mathcal G_1v=\omega sv''+[2\omega s\ell_f-(\omega+V/2)u]v'$. There are a smooth $w_1$ of compact
support and $d_0>0$ with $\tfrac12D-\mathcal G_1w_1\ge2d_0$ on $\R$: take
$w_1=-b_1\varepsilon^2\sum_j\zeta_1((u-u_j)/\varepsilon)$ over the zeros $u_j$ of $f'$, with
$\zeta_1(t)=t^2$ on $[-1,1]$, smooth and vanishing off $[-2,2]$. For $|u-u_j|\le\varepsilon$,
$\mathcal G_1w_1\le-2b_1\omega+2b_1\varepsilon\sup|2\omega s\ell_f-(\omega+V/2)u|\le-b_1\omega$ for
small $\varepsilon$; on the annuli $\varepsilon\le|u-u_j|\le2\varepsilon$, $|\mathcal G_1w_1|\le b_1C_7$
while $D/2$ is bounded below, so a small $b_1$ works; elsewhere $w_1=0$ and $D/2$ is bounded below.

\emph{Step 2 (strict super-solution of degree $\alpha<1$).} Using $\cA f=0$,
$\cA_\alpha(f^\alpha)=-\tfrac12\alpha(1-\alpha)Df^\alpha$, and for
$\phi_\alpha=f^\alpha(1+(1-\alpha)w_1)$,
\[
\cA_\alpha\phi_\alpha=(1-\alpha)f^\alpha\Bigl[\bigl(\mathcal G_1w_1-\tfrac D2\bigr)
+(1-\alpha)\bigl(\tfrac D2-2\omega s\ell_fw_1'-\alpha\tfrac D2w_1\bigr)\Bigr]\le-(1-\alpha)d_0f^\alpha
\le-\gamma_\alpha\phi_\alpha
\]
for $\alpha$ close to one, with $\gamma_\alpha=\tfrac23(1-\alpha)d_0$ and
$\tfrac12\le1+(1-\alpha)w_1\le\tfrac32$. Fix such an $\alpha$.

\emph{Step 3.} The constants in \eqref{eq:Ralpha} are finite for $\phi_\alpha$. Only $\phi=f^\alpha$
at large $|u|$ matters, where $G_\phi=\alpha f^{\alpha-1}\cD f$ and
$(\alpha-1)G_\phi-\tfrac12uG_\phi'=\alpha(\alpha-1)f^{\alpha-2}(\cD f)^2-\tfrac\alpha2f^{\alpha-1}u(\cD f)'$;
with $\cD f=Ab_0+O(u^{-2})$, $(\cD f)'=O(|u|^{-3})$, $(\cD f)''=O(u^{-4})$ and $f''''=O(u^{-4})$ these
three quantities are $O(|u|^{2\alpha-4})$, and $s|u|^{2\alpha-4}$ is bounded. The leading powers
$|u|^{2\alpha}$ and $|u|^{2\alpha-2}$, which a direct application of Lemma~\ref{lem:R} would leave,
cancel. Since $\tilde H^{\alpha-1}\le\linf^{\alpha-1}$,
$\cL(\tilde H^\alpha\phi_\alpha)\le-\gamma_\alpha\tilde H^\alpha\phi_\alpha+C_{\gAcIdxEleven}$.

\emph{Step 4.} Let $\Phi=F-\tilde H^\alpha\phi_\alpha(u)$. Then
$\cL\Phi\ge\gamma_\alpha\tilde H^\alpha\phi_\alpha-\|S\|_\infty-C_{\gAcIdxEleven}$, and on $\{\Phi>K\}$, where
$F>K$ and $\tilde H^\alpha\phi_\alpha\ge\tfrac12F^\alpha$, $\cL\Phi\ge\sigma_K>0$ for large $K$. The
function $G=(\Phi-K)_+$ satisfies $\cL G\ge\sigma_K\mathbf 1_{\{\Phi>K\}}$, $0\le G\le F\le C\rho$, and
one jump changes $\Phi$ by at most $L(1+\sqrt\rho)$. Steps~2 and~3 of Appendix~\ref{app:nh0} give
$\pi(\Phi>K)=0$. But $\Phi\ge F-\tfrac32F^\alpha\to\infty$ as $F\to\infty$, so $\{\Phi>K\}$ contains a
set $\{\tilde H>K',|u|<1\}$, which $\pi$ charges. Contradiction. \qed

On a side with $\beta=0$, $f\to0$, $\cD f\to0$ and $D\to0$ at infinity, the compact corrector of
Step~1 does not give a uniform margin, and the cut of part~(b) has no term $(g-\mu)f$ to pay for it.
This is why $g=0$ with $\bmin=0$ is open.

\section{Directional model: proofs}\label{app:dirproofs}

\subsection{Escape times (Proposition~\ref{prop:Sj}, Theorems~\ref{thm:leading} and~\ref{thm:odds})}\label{app:escape}

Propositions~\ref{prop:dirstat}, \ref{prop:Esd}, \ref{prop:Ic} and~\ref{prop:momentum} are proved in
Section~S3 of the supplement.

\noindent The process is the minimal one, stopped at $\tau$; beyond the threshold the unstopped
process explodes. The same limits hold from any fixed starting point below $Z^*$, not uniformly as
that point approaches $Z^*$. The proof below is self-contained. The exit problem
lives on a bounded interval, on which the rates are bounded, bounded away from zero and Lipschitz, so
the growth of the intensities beyond the escape level plays no role; the exponent is obtained from
exponential test functions $e^{K\Psi}$ with $\Psi'$ close to $p^*$ and optional stopping, and the
exponential law from the fact that the process returns to a fixed negative level by continuous motion,
which gives an exact regeneration point. The exponent is the one-dimensional case of the
quasi-potential of large-deviation theory for jump processes
\citep{FreidlinWentzell2012,FengKurtz2006}; we do not rely on a theorem from that theory.

\emph{Scaling and the inequalities \eqref{eq:order} (Proposition~\ref{prop:Sj}).} With $K=Z^*$ and
$x=z/K$ the rates are $Kr_{\up,\dn}(x)$, the mean field is $F(x)=-qx(1-x)$ on $x\ge0$ and $-qx$ on
$x<0$, and
\[
H(x,p):=\mathcal H(Kx,p)/K=F(x)\,p+r_\Sigma(\cosh p-1)+r_\Delta(\sinh p-p),
\]
with $r_\Sigma=r_\up+r_\dn$ and $r_\Delta=r_\up-r_\dn\ge0$,
which does not depend on $K$; so $\Sj=K\int_0^1p^*\,dx$. For $x\in(0,1)$, $H(x,\cdot)$ is strictly
convex with $H(x,0)=0$ and $\partial_pH(x,0)=F(x)<0$, so the positive root $p^*$ exists and is unique.
For $p>0$, $H(x,p_0)>Fp_0+r_\Sigma p_0^2/2=0$, so $p^*<p_0$ by convexity. At the root,
$p_0=2(\cosh p^*-1)/p^*+2(r_\Delta/r_\Sigma)(\sinh p^*-p^*)/p^*$. In units $q=1$,
$p^*\le p_0\le\varepsilon/2$ and $r_\Delta/r_\Sigma\le\varepsilon$; with
$2(\cosh p-1)/p^2-1\le(p^2/\gBTwelve)\cosh p$ and $(\sinh p-p)/p\le(p^2/6)\cosh p$,
$p_0-p^*\le p_0\cosh(\varepsilon/2)(\varepsilon^2/\gBFortyEight+\varepsilon^2/6)$, which is the lower bound with
the constant $3/\thSixteen$. The same identity gives
$p_0-p^*=[(r_\Delta/r_\Sigma)p_0^2/3+p_0^3/\gBTwelve](1+O(\varepsilon^2))$, and integration with
$p_0=2\varepsilon x(1-x)(1+O(\rho))$ and $r_\Delta/r_\Sigma=\varepsilon x^2(1+O(\rho))$ gives the
coefficient $\thEleven/\thTwoTen$. Finally $\Esd\le\EK$, because $2\mu+cDz^2\ge2\mu$ in \eqref{eq:Esd}. \qed

\emph{Proof of Theorem~\ref{thm:leading}, exponent.} $X_K=Z/K$ is taken as the minimal process stopped
at $\tau$; on $[x_r,x_e]$ for any fixed $x_r<0$ the functions $r_{\up,\dn}$ are bounded, bounded away
from zero and Lipschitz. Write $\cL_K$ for the generator and $\Phi(x)=\int_0^xp^*$. For real $\zeta$,
$\cL_Ke^{K\zeta x}=Ke^{K\zeta x}H(x,\zeta)$ exactly, and for $\Psi\in C^2$,
$\cL_Ke^{K\Psi}=Ke^{K\Psi}[H(x,\Psi')+O(1/K)]$ on bounded intervals. Fix $0<\delta<x_1<1$ and
$\eta\in(0,1)$. Since $H(x,(1-\eta)p^*)<0<H(x,(1+\eta)p^*)$ on $[\delta,x_1]$, for large $K$
$e^{K(1-\eta)\Phi(X)}$ is a supermartingale and $e^{K(1+\eta)\Phi(X)}$ a submartingale until the exit
from $(\delta,x_1)$. Optional stopping gives, for a start in $[2\delta,2\delta+1/K)$,
\begin{equation}\label{eq:updown}
\tfrac12e^{-K(1+\eta)(\Phi(x_1+1/K)-\Phi(2\delta))}\le\P(\text{reach }x_1\text{ before }\delta)
\le e^{-K(1-\eta)(\Phi(x_1)-\Phi(2\delta+1/K))}.
\end{equation}
\emph{Lower bound.} Before reaching $x_e\ge1$ the process must reach $x_1$ during one of its
excursions above $2\delta$. Each excursion succeeds with probability at most the right side of
\eqref{eq:updown}, and each return from $\delta$ to $2\delta$ needs at least $\delta K-1$ up-moves of
rate at most $K\sup_{[0,1]}r_\up$, made at positions in $[0,1]$, hence a time of mean at least
$\delta/(2\sup_{[0,1]}r_\up)$. So
$\liminf K^{-1}\ln\E\tau\ge(1-\eta)(\Phi(x_1)-\Phi(2\delta))$.
\emph{Upper bound.} Let $m=\inf r_{\up,\dn}>0$; then $H(x,\pm\zeta)\ge\pm\zeta F(x)+m\zeta^2$ for
$\zeta\ge0$, because $0\le\sinh\zeta-\zeta\le\cosh\zeta-1$ and therefore
$r_\Sigma(\cosh\zeta-1)\pm r_\Delta(\sinh\zeta-\zeta)\ge(r_\Sigma-|r_\Delta|)(\cosh\zeta-1)
=2\min(r_\up,r_\dn)(\cosh\zeta-1)\ge m\zeta^2$, whatever the sign of $r_\Delta$.
Hence: (a) with $\zeta_1=\max_{[x_1-\gamma_0,1]}p^*$, $e^{K\zeta_1X}$ is a submartingale on
$(x_1-\gamma_0,x_e)$, and from $x_1$ the level $x_e$ is reached before $x_1-\gamma_0$ with probability
at least $\tfrac12e^{-K\zeta_1x_e}$; (b) the same with $\zeta'=\max_{[0,2\delta]}p^*\vee\delta$ on
$(-2b_0,2\delta)$; (c) for small $\zeta$ and $b_0,\gamma_0\le m\zeta/(4q)$, the function
$e^{-K\zeta(x-\hat x)}+e^{K\zeta(x-\hat x)}$ with $\hat x=1-\gamma_0/2$ has generator at least
$Km\zeta^2/4$ on $J_0=(-2b_0,x_e)$, so the exit time from $J_0$ has mean at most
$8e^{K\zeta(x_e+1+2b_0)}/(m\zeta^2K)$ from every start; (d) for $x<0$, $\cL_K\ln(-x)\le-q$, so the
return from $-2b_0$ to $-b_0$ takes a time of bounded mean. By (a), (b) and \eqref{eq:updown}, from
every point of $[-b_0,x_e)$ the process leaves $J_0$ at the top with probability at least
$\pi_K=\tfrac18\exp\{-K[(1+\eta)(\Phi(x_1)-\Phi(2\delta))+\zeta_1x_e+\zeta'(b_0+2\delta)+o(1)]\}$. The
number of rounds (exit from $J_0$, return to $-b_0$) is stochastically at most geometric with
parameter $\pi_K$, and Wald's identity gives
$\E\tau\le C+(8e^{K\zeta(x_e+1+2b_0)}/(m\zeta^2K)+C)/\pi_K$. Let $\zeta,\delta,\eta\to0$ and
$x_1\to1$; then $\zeta_1,\zeta'\to0$ because $p^*$ is continuous with $p^*(0)=p^*(1)=0$. The same
argument works from any fixed starting point below $Z^*$; the convergence is not uniform as the
starting point approaches $Z^*$. Concentration of $K^{-1}\ln\tau$ follows from the exponential law
below. \qed

\emph{Proof of Theorem~\ref{thm:leading}, exponential law.} Fix $\zeta$ and $b_0$ as in (c), so
small that $3\varpi<s(\rho,c)$ with $\varpi=\zeta(x_e+1+2b_0)$, and let $x_r=-b_0$,
$R_K=e^{2K\varpi}$, $\sigma_r$ the first time at which $X=x_r$, $\psi(t)=\P_{x_r}(\tau>t)$, and
$m_k=\sup_{x_r\le x<x_e}\E_x\tau^k$. For given $\epsilon>0$, run the upper-bound
argument with its own parameters $\zeta'\le\zeta$ and $b_0'\le b_0$ so small that its exponent is below
$s+\epsilon$; from a start in $[-b_0,-b_0')$ the process first reaches $[-b_0',\infty)$ in a time of
bounded mean by (d). Hence $m_1\le e^{K(s+\epsilon)}$ for large $K$, uniformly over $[x_r,x_e)$. Constants $C$ do not
depend on $K$.

\emph{Step 1 (regeneration and quick return).} For $x<0$ the motion between jumps is continuous and
upward and the total jump rate is $2mK$ with $m=qc/(2\rho)$. After a down-crossing of $x_r$, which
is made by a jump and lands at some $y\in[x_r-1/K,x_r)$, the flow reaches the point $x_r$ exactly
after the time $q^{-1}\ln(y/x_r)\le1/(qb_0K)$ if no jump intervenes, which has probability at least
$p_b:=e^{-2m/(qb_0)}$: $x_r$ is an exact regeneration point. Start from $x\in[-a_0,x_e)$, for a fixed
$a_0>b_0$ chosen in Step~2, and proceed in rounds: wait until $X\ge x_r$, which by (d) and Dynkin's
formula for $\ln(-X)$ takes a time of mean at most $q^{-1}\ln(a_0/(b_0-1/K))$ the first time and at
most $1$ later, when it starts in $[x_r-1/K,x_r)$; then wait for the exit from $[x_r,x_e)$, which by
(c) takes a time of mean at most $8e^{K\varpi}/(m\zeta^2K)$. The exit is the escape or a down-crossing
of $x_r$, and in the second case $\sigma_r$ occurs before $X$ next returns to $[x_r,\infty)$ with
conditional probability at least $p_b$. Each of the first $K-1$ rounds that ends in a down-crossing
gives such a chance, so neither $\sigma_r$ nor $\tau$ has occurred after $K$ rounds with probability at
most $(1-p_b)^{K-1}$, and $K$ rounds take a time of mean at most $C+K+8e^{K\varpi}/(m\zeta^2)$. By
Markov's inequality, for large $K$,
\begin{equation}\label{eq:quick}
\sup_{-a_0\le x<x_e}\P_x(\sigma_r\wedge\tau>R_K)\le e^{-p_bK}+e^{-K\varpi/2}.
\end{equation}

\emph{Step 2 (confinement).} For $f(x)=e^{-Kx}$, $\cL_Kf=KfH(x,-1)$, and for $x\le0$,
$H(x,-1)=qx+2m(\cosh1-1)$, which is at most $-1$ for $x\le-x_1'$, where
$x_1'=(1+2m(\cosh1-1))/q$. Let
$C_1=\sup_{[-x_1',x_e]}H(x,-1)^+$. Then $(\partial_t+\cL_K)(e^{Kt}f)\le K(C_1+1)e^{K(t+x_1')}$
everywhere below $x_e$, and Dynkin's formula, applied up to the first passage below $-L$ and
extended to $L=\infty$ by Fatou's lemma, gives for $x\ge x_r$ and all $t$
\begin{gather*}
\E_x[f(X_t);\tau>t]\le e^{-Kt}f(x)+(C_1+1)e^{Kx_1'},\\
K\,\E_x\!\int_0^\tau f(X_t)\mathbf 1_{\{X_t\le-x_1'\}}dt\le f(x)+KC_1e^{Kx_1'}\,\E_x\tau .
\end{gather*}
With $a_0=2x_1'+2$ the first bound gives $\P_x(X_t<-a_0,\tau>t)\le(C_1+2)e^{-K}$ for all $t\ge0$ and
$x\ge x_r$. Since $|y|\le\max(x_1'+1,x_e)+e^{-K(y+x_1'+1)}\mathbf 1_{\{y\le-x_1'\}}$ for $y<x_e$, the
second gives
\begin{equation}\label{eq:occup}
\E_x\!\int_0^\tau|X_t|\,dt\le C(1+\E_x\tau),\qquad x_r\le x<x_e .
\end{equation}

\emph{Step 3 (moments; the range of the supremum).} Let $\mathcal M_j(y)=\E_y\tau^j$ (not to be
confused with $M=cK/(2\rho)$). Kac's recursion
$\E_x\tau^k=k\,\E_x\int_0^\tau\mathcal M_{k-1}(X_t)\,dt$ integrates $\mathcal M_{k-1}$ over all states visited before
$\tau$, and these include states $y<x_r$, where $\mathcal M_{k-1}(y)$ is not bounded by $m_{k-1}$: it grows
with $|y|$. For such $y$ let $\varsigma$ be the first time at which $X\ge x_r$; then
$\tau\le\varsigma+\tau\circ\theta_\varsigma$ and $\mathcal M_j(y)\le2^j(\E_y\varsigma^j+m_j)$. For $x<0$,
$\cL_K(-x)=qx$, so $e^{qt/2}(-X_t)$ is a non-negative supermartingale until $\varsigma$, and
$-X_\varsigma\ge b_0-1/K$; hence $\E_ye^{q\varsigma/2}\le|y|/(b_0-1/K)$ and
$\E_y\varsigma^j\le j!\,(2/q)^j|y|/(b_0-1/K)$. So $\mathcal M_j(y)\le C_j(|y|+m_j)$ for every $y<x_e$, linearly
in $|y|$, and by \eqref{eq:occup}
\[
m_k\le kC_{k-1}\sup_{x_r\le x<x_e}\E_x\!\int_0^\tau\bigl(|X_t|+m_{k-1}\bigr)dt
\le kC_{k-1}\,(C+m_{k-1})(1+m_1).
\]
By induction $m_k\le A_k(1+m_1)^k$ with $A_k$ independent of $K$. The supremum is thus over
$[x_r,x_e)$ on both sides, and the excursions below $x_r$ are paid for by \eqref{eq:occup}.

\emph{Step 4 (renewal inequalities).} Start at $x_r$, let $t_1,t_2\ge0$, $R=R_K$, and let $\sigma$ be
the first time after $t_1$ at which $X=x_r$. By the Markov property at $t_1$, Step~2 and
\eqref{eq:quick}, $\P(\tau>t_1,\ \sigma\wedge\tau>t_1+R)\le\delta_K:=(C_1+2)e^{-K}+e^{-p_bK}+e^{-K\varpi/2}
\le e^{-c'K}$, with $c'>0$ depending on $\zeta$ and $b_0$ only. On $\{\sigma<\tau\}$ the strong Markov
property at $\sigma$, where $X=x_r$ exactly, gives $\P(\tau-\sigma>t\mid\mathcal F_\sigma)=\psi(t)$.
Since $\{\tau>t_1+t_2+R\}$ is contained in
$\{\tau>t_1,\sigma\wedge\tau>t_1+R\}\cup\{\sigma<\tau,\ \tau-\sigma>t_2\}$ and contains
$\{\sigma\le t_1+R,\ \sigma<\tau,\ \tau-\sigma>t_2+R\}$, and
$\P(\sigma\le t_1+R,\sigma<\tau)\ge\psi(t_1+R)-\delta_K$,
\begin{equation}\label{eq:renewal}
\psi(t_1+R_K)\psi(t_2+R_K)-\delta_K\le\psi(t_1+t_2+R_K)\le\psi(t_1)\psi(t_2)+\delta_K .
\end{equation}

\emph{Step 5 (the quantile is exponentially large).} $\psi$ is continuous, $\tau$ being a jump time
of a process whose jump rate is bounded before $\tau$; let $\psi(T_K)=e^{-1}$. The first part of the
theorem is about $\E\tau$ and does not by itself bound the quantile $T_K$ from below; the excursion
count of its lower-bound proof does. Let $\epsilon>0$ and choose $\delta,x_1,\eta$ with
$(1-\eta)(\Phi(x_1)-\Phi(2\delta))\ge s-\epsilon/2$. Start below $2\delta$. An excursion begins when $X$
up-crosses $2\delta$, landing in $[2\delta,2\delta+1/K)$, and ends at the exit from $(\delta,x_1)$; it
is successful if that exit is at the top, which by \eqref{eq:updown} has conditional probability at
most $\bar u_K:=e^{-K(1-\eta)(\Phi(x_1)-\Phi(2\delta+1/K))}$, and $\tau$ is preceded by a successful
excursion. Between two excursions the path rises from $\delta$ to $2\delta$ against the flow, which
takes at least $\delta K-1$ up-moves made at positions in $[0,1]$, where their rate is at most
$K\bar r$, $\bar r=\sup_{[0,1]}r_\up$; so the number of
excursions begun by time $t$ is at most $1+P_t/(\delta K-1)$, with $P_t$ dominated by a Poisson
variable of mean $K\bar rt$. With $n=2+\lceil4\bar rt/\delta\rceil$ and $\delta K\ge2$,
$(n-1)(\delta K-1)\ge2K\bar rt$, and Chebyshev's inequality gives
\[
\P(\tau\le t)\le n\,\bar u_K+\P(P_t\ge2K\bar rt)\le\Bigl(3+\frac{4\bar rt}{\delta}\Bigr)\bar u_K
+\frac1{K\bar rt}.
\]
At $t=e^{K(s-\epsilon)}$ the right side tends to zero. (From a fixed start in $[2\delta,x_1)$ the
path up to the first exit from $(\delta,x_1)$ counts as a first excursion, successful with
probability at most $e^{-K(1-\eta)(\Phi(x_1)-\Phi(x_0+1/K))}\to0$.) Hence $\P_{x_0}(\tau\le
e^{K(s-\epsilon)})\to0$ for every fixed start $x_0<1$; in particular $T_K\ge e^{K(s-\epsilon)}$ for
large $K$, and $R_K/T_K\to0$ because $2\varpi<s$.

\emph{Step 6 (limit law and moments from $x_r$).} By \eqref{eq:renewal}, $R_K/T_K\to0$ and
$\delta_K\to0$, every limit point of $t\mapsto\psi(T_Kt)$ along a subsequence (Helly's theorem) is
non-increasing and multiplicative at its continuity points, with values at least $e^{-1}$ before one
and at most $e^{-1}$ after; hence it equals $e^{-t}$, and $\tau/T_K$ converges in distribution to a
standard exponential variable under $\P_{x_r}$. Iterating the right inequality of
\eqref{eq:renewal}, $\psi(n(T_K+R_K))\le e^{-n}+2\delta_K$ for all $n$; and by Step~3 and Markov's
inequality $\psi(t(T_K+R_K))\le A_{k+2}((1+m_1)/T_K)^{k+2}t^{-(k+2)}\le A_{k+2}e^{2(k+2)K\epsilon}t^{-(k+2)}$.
With $N=e^{3(k+2)K\epsilon}$,
\[
\int_A^\infty kt^{k-1}\psi\bigl(t(T_K+R_K)\bigr)dt\le C_k\bigl(e^{-A/2}+\delta_KN^k\bigr)
+C_ke^{2(k+2)K\epsilon}N^{-2},
\]
and for $\epsilon<c'/(3k(k+2))$ the right side tends to $C_ke^{-A/2}$. So $(\tau/T_K)^k$ is uniformly
integrable and $\E_{x_r}\tau^k/T_K^k\to k!$.

\emph{Step 7 (from $x_r$ to the start $Z(0)=0$).} Let $x_0\in[x_r,1)$ be fixed, in particular
$x_0=0$. By \eqref{eq:quick} and Step~5, $\P_{x_0}(\sigma_r\le R_K,\ \sigma_r<\tau)\to1$. On that
event $\tau=\sigma_r+\tau'$, where by the strong Markov property $\tau'$ has the law of $\tau$ under
$\P_{x_r}$, and $\sigma_r/T_K\le R_K/T_K\to0$; so $\tau/T_K$ converges to a standard exponential
variable under $\P_{x_0}$ as well. For the moments, $\tau\le\sigma_r\wedge\tau+\tau'\mathbf
1_{\{\sigma_r<\tau\}}$; $(\tau'/T_K)^k$ is uniformly integrable by Step~6, and by the Cauchy--Schwarz
inequality, Step~3 and \eqref{eq:quick},
$\E_{x_0}(\sigma_r\wedge\tau)^k\le R_K^k+(m_{2k}\,\delta_K)^{1/2}\le R_K^k+C(1+m_1)^ke^{-c'K/2}=o(T_K^k)$
for $\epsilon$ small. Hence $\E_{x_0}\tau^k/T_K^k\to k!$ for every $k$; the case $k=1$ gives
$\E_{x_0}\tau/T_K\to1$, so that $\tau/\E_{x_0}\tau$ converges to a standard exponential variable,
$\E_{x_0}\tau^k/(\E_{x_0}\tau)^k\to k!$, and $K^{-1}\ln\tau\to s$ in probability. These limits hold uniformly for $x_0$ in compact subsets of $[x_r,1)$, which is what is
needed because the position at the time $\varsigma$ of Step~3 depends on $K$. A fixed start
$x_0<x_r$ is reduced to this case at $\varsigma$, which has a moment generating
function bounded independently of $K$. \qed

\emph{What the proof of Theorem~\ref{thm:leading} uses.} Both parts use the rates and the mean field
$F=-qx+r_\up-r_\dn$ only through four properties. (P1) On a neighbourhood of $[-2b_0,x_e]$ the rates
are Lipschitz and bounded below by $m>0$; $F<0$ on $(0,1)$, $F\ge0$ on $[-2b_0,0]$ and on $[1,x_e]$,
and $|F|\le C_F\min(|x|,|x-1|)$ near $0$ and $1$. This gives the root $p^*$, continuous with
$p^*(0)=p^*(1)=0$ since $p^*\le-F/m$, the bound \eqref{eq:updown}, and (a), (b), (c), with $C_F$ in
place of $q$ in the conditions on $b_0$ and $\gamma_0$; in (a) and (b),
$H(x,\zeta)\ge\zeta F(x)\ge0$ where $F\ge0$. (P2) For all $x<0$ the rates are locally bounded and grow
at most linearly, and $F(x)\ge q_0|x|$ with $q_0>0$. Since $\ln(1\mp v)\le\mp v$,
$\cL_K\ln(-x)\le-q-r_\Delta/|x|=-F(x)/|x|\le-q_0$ for $x<-1/K$, which is (d), and
$\cL_K(-x)=-F(x)\le-q_0(-x)$, which is what Step~3 needs, with $q_0$ in place of $q$. (P3) The total
jump rate is at most $2\bar mK$ on $[x_r-1/K,x_r]$; Step~1 then holds with $p_b=e^{-2\bar m/(qb_0)}$.
(P4) There is $x_1'$ with $H(x,-1)\le-1$ for $x\le-x_1'$; this is all that Step~2 uses, the
localisation there needing only local boundedness and linear growth of the rates. For the rates of
Proposition~\ref{prop:Sj}, $C_F=q_0=q$, $\bar m=m=qc/(2\rho)$, and $x_1'$ is as in Step~2.

\emph{Proof of Theorem~\ref{thm:odds}.} All four coefficients are non-negative, so on $x<0$ the
process is the mirror image of a one-sided model, with threshold at $-x_-^*$, $x_-^*=D_+/D_-$; the
rates are bounded below by $m>0$, and the mean field is positive on $(-x_-^*,0)$, negative on
$(0,1)$, with $|F|\le C_F|x|$ near the origin. The bound \eqref{eq:updown} and items (a) and (c)
concern the process inside an interval on one side of the origin, where it coincides with the
one-sided model of that side or its mirror image; they hold on each side, with $\Phi_\pm$. We write
them for the $+$ side.

\emph{Cycles.} Decompose the path into cycles that start in $[-\delta,\delta]$, leave
$[-2\delta,2\delta]$ and end with a return to $[-\delta,\delta]$ or with an escape. Jumps have size
$1/K$, so a passage from one side to the other goes through $[-\delta,\delta]$: a cycle that ends
with an escape on the $+$ side leaves $[-2\delta,2\delta]$ at the top, landing in
$(2\delta,2\delta+1/K]$, and then reaches $x_1$ before $\delta$. Let $p_\pm(y)$ be the probability
that a cycle started at $y$ ends with an escape on the $\pm$ side, and $\ell(y)$ its mean length.
Cycles are not independent; all bounds below are uniform in $y\in[-\delta,\delta]$ and are used
through the strong Markov property at the start of each cycle.

\emph{Escape probabilities.} By \eqref{eq:updown}, $p_+(y)\le\bar u_+:=
e^{-K(1-\eta)(\Phi_+(x_1)-\Phi_+(2\delta+1/K))}$. For a lower bound let
$\zeta'=\max_{[0,2\delta]}p_+^*\vee\delta$. Then $H(x,\zeta')\ge\zeta'F(x)\ge0$ on $(-2\delta,0]$ and
$H(x,\zeta')\ge0$ on $(0,2\delta]$, so $e^{K\zeta'X}$ is a submartingale until the exit from
$(-2\delta,2\delta)$, which is finite by the bound on its mean below, and from $y\ge-\delta$ that
exit is at the top with probability at least
$(e^{-K\zeta'\delta}-e^{-2K\zeta'\delta})e^{-K\zeta'(2\delta+1/K)}\ge\tfrac12e^{-K\zeta'(3\delta+1/K)}$
for large $K$. With the left side of \eqref{eq:updown} and (a),
$p_+(y)\ge l_+:=\tfrac18\exp\{-K[(1+\eta)(\Phi_+(x_1)-\Phi_+(2\delta))+\zeta_1x_e+3\zeta'\delta+o(1)]\}$.
The same holds on the $-$ side. As $K\to\infty$ and then $\delta,\eta,\gamma_0\to0$ and $x_1\to1$,
$K^{-1}\ln l_\pm$ and $K^{-1}\ln\bar u_\pm$ tend to $-S_\pm/K$, the value of $-\Phi_\pm$ at the
threshold, which does not depend on $K$.

\emph{Odds.} Let $a_n$ be the probability that the first $n-1$ cycles end with a return, and $Y_n$
the starting point of the $n$-th cycle. Each cycle ends with an escape with conditional probability
between $l_++l_-$ and $\bar u_++\bar u_-$, so
$(1-\bar u_+-\bar u_-)^{n-1}\le a_n\le(1-l_+-l_-)^{n-1}$ and
\begin{equation}\label{eq:cyclesum}
\frac1{\bar u_++\bar u_-}\le\sum_{n\ge1}a_n\le\frac1{l_++l_-}<\infty .
\end{equation}
In particular an escape occurs almost surely. With $B_n$ the event that the first $n-1$ cycles end
with a return,
\[
\P(\tau_+<\tau_-)=\sum_{n\ge1}\E\bigl[\mathbf 1_{B_n}\,p_+(Y_n)\bigr]
\]
lies between $l_+\sum_na_n$ and $\bar u_+\sum_na_n$; likewise for the $-$ side. Hence
\[
\frac{l_+}{\bar u_-}\le\frac{\P(\tau_+<\tau_-)}{\P(\tau_-<\tau_+)}\le\frac{\bar u_+}{l_-},
\]
which is the second claim.

\emph{Mean.} In the same way
$\E[\tau_+\wedge\tau_-]=\sum_n\E[\mathbf 1_{B_n}\,\ell(Y_n)]$,
so with $\ell_{\min}\le\ell(y)\le\ell_{\max}$ and \eqref{eq:cyclesum},
\[
\frac{\ell_{\min}}{\bar u_++\bar u_-}\le\E[\tau_+\wedge\tau_-]\le\frac{\ell_{\max}}{l_++l_-}.
\]
\emph{Lower bound on the cycle length.} Leaving $[-2\delta,2\delta]$ from $[-\delta,\delta]$ takes at
least $\delta K-1$ jumps, at total rate at most $K\bar r_\Sigma$,
$\bar r_\Sigma=\sup_{[-2\delta,2\delta]}r_\Sigma$; so $\ell_{\min}\ge\delta/(2\bar r_\Sigma)$.
\emph{Upper bound.} The mean cycle length is not bounded in $K$ by this argument, and need not be; an
upper bound $e^{o(K)}$ suffices. A cycle has two phases. Until the exit from $(-2\delta,2\delta)$:
with $\zeta_0=4C_F\delta/m$, $H(x,\pm\zeta_0)\ge\pm\zeta_0F+m\zeta_0^2\ge m\zeta_0^2/2$ on
$[-2\delta,2\delta]$, so $\cL_K(e^{K\zeta_0x}+e^{-K\zeta_0x})\ge Km\zeta_0^2$ there and by Dynkin's
formula this phase has mean at most $2e^{K\zeta_0(2\delta+1/K)}/(Km\zeta_0^2)$. After an exit at the
top the cycle ends at the exit from $(\delta,x_e)$, and until then the process is the one-sided
model of the $+$ side, whose exit time from $J_0\supset(\delta,x_e)$ has mean at most
$8e^{K\zeta(x_e+1+2b_0)}/(m\zeta^2K)$ from every start, by (c); after an exit at the bottom the
mirror image of (c) applies. The test function of (c) is built around one unstable point and is not
used on an interval containing both. So $\ell_{\max}\le e^{Kc_2}$ for large $K$, with
$c_2=c_2(\delta,\zeta)\to0$ as $\delta,\zeta\to0$. Taking logarithms, dividing by $K$, letting
$K\to\infty$ and then $\delta,\eta,\zeta,\gamma_0\to0$ and $x_1\to1$ gives
$K^{-1}\ln\E[\tau_+\wedge\tau_-]\to\min(S_+,S_-)/K$. \qed

\end{document}